\documentclass[11pt]{article}
\pdfoutput=1
\usepackage{jcapmod}
\usepackage{shorthand}
\usepackage[scaled]{helvet}
\usepackage[toc,page]{appendix}
\usepackage{mathtools}
\usepackage{booktabs}
\usepackage[english]{babel}
\usepackage{amsmath,amssymb,amsbsy,amstext, amsthm, simplewick, amsfonts}
\usepackage{hyperref}
\usepackage{graphicx}
\usepackage[small]{caption}
\usepackage{siunitx}
\usepackage{upgreek}
\usepackage{framed}
\usepackage{wrapfig}
\usepackage{multirow}
\usepackage{bbm}
\usepackage[svgnames,dvipsnames,x11names]{xcolor}
\usepackage[utf8]{inputenc}
\usepackage{selinput}
\usepackage{bm}
\usepackage{float}
\usepackage{geometry}
\usepackage{yfonts}
\usepackage{caption}
\usepackage{subcaption}
\usepackage{sidecap}
\usepackage{longtable}
\usepackage{anyfontsize}
\usepackage{dsfont}
\usepackage{tikz}
\usepackage{relsize}
\usepackage{shuffle}
\usetikzlibrary{matrix}
\usepackage{bigstrut}
\usepackage{fnpct}
\usetikzlibrary{arrows.meta}
\usetikzlibrary{decorations.pathreplacing,calligraphy}
\usepackage{tensor}
\usepackage{mleftright}
\usepackage[most]{tcolorbox}
\usepackage{fancybox}

\usepackage{booktabs}
\usepackage{tabularx}
\usepackage{array}
\usepackage{threeparttable}
\usepackage{pdflscape}

\newcolumntype{Y}{>{\raggedright\arraybackslash}X}
\newcolumntype{C}[1]{>{\centering\arraybackslash}p{#1}}

\usetikzlibrary{decorations.markings, decorations.pathmorphing, decorations.pathreplacing, decorations.shapes}

\usepackage{xcolor}
\usepackage{xparse}
\definecolor{mplBlue}{rgb}{0,0,1}   % Matplotlib Blue
\definecolor{mplRed}{rgb}{1,0,0}    % Matplotlib Red
\definecolor{mplGreen}{rgb}{0,0.5,0}   % Matplotlib Green

\usepackage{fontawesome5}

\makeatletter
\newcommand{\github}[1]{%
   \href{#1}{\faGithub}%
}
\makeatother

\NewDocumentCommand{\colornucleus}{omme{_^}}{%
  \begingroup\colorlet{currcolor}{.}%
  \IfValueTF{#1}
   {\textcolor[#1]{#2}}
   {\textcolor{#2}}
    {%
     #3% the nucleus
     \IfValueT{#4}{_{\textcolor{currcolor}{#4}}}% subscript
     \IfValueT{#5}{^{\textcolor{currcolor}{#5}}}% superscript
    }%
  \endgroup
}

\usepackage{array}
\newcolumntype{L}[1]{>{\raggedright\let\newline\\\arraybackslash\hspace{0pt}}m{#1}}
\newcolumntype{C}[1]{>{\centering\let\newline\\\arraybackslash\hspace{0pt}}m{#1}}
\newcolumntype{R}[1]{>{\raggedleft\let\newline\\\arraybackslash\hspace{0pt}}m{#1}}

\usepackage[framemethod=tikz]{mdframed}
\newmdenv[skipabove=7pt,
skipbelow=7pt,
rightline=true,
leftline=true,
topline=true,
bottomline=true,
backgroundcolor=gray!10,
linecolor=black,
innerleftmargin=5pt,
innerrightmargin=5pt,
innertopmargin=5pt,
innerbottommargin=5pt,
leftmargin=0cm,
rightmargin=0cm,
linewidth=1pt]{eBox}
\newmdenv[skipabove=7pt,
skipbelow=7pt,
rightline=true,
leftline=true,
topline=true,
bottomline=true,
backgroundcolor=gray!15,
linecolor=gray,
innerleftmargin=5pt,
innerrightmargin=5pt,
innertopmargin=5pt,
innerbottommargin=5pt,
leftmargin=0cm,
rightmargin=0cm,
linewidth=0.75pt]{eBox3}

\newmdenv[
    skipabove=7pt,
    skipbelow=7pt,
    rightline=true,
    leftline=true,
    topline=true,
    bottomline=true,
    backgroundcolor=gray!15,
    linecolor=gray,
    roundcorner=6pt,
    innerleftmargin=5pt,
    innerrightmargin=5pt,
    innertopmargin=5pt,
    innerbottommargin=5pt,
    leftmargin=0cm,
    rightmargin=0cm,
    linewidth=0.75pt
]{eBox5}

\definecolor{Red}{RGB}{214, 39, 40}
\definecolor{Blue}{RGB} {31, 119, 180}
\definecolor{Orange}{RGB}{255, 153, 51}
\definecolor{Purple}{RGB}{178, 102, 255}
\definecolor{Green}{RGB}{44, 160, 44}
\definecolor{regal}{RGB}{90,0,120}
\definecolor{darkblue}{rgb}{0.15,0.35,0.55}
\definecolor{reddish}{rgb}{0.65, 0.2, 0.2}
\definecolor{darkgreen}{RGB}{50,150,0}
\definecolor{greyish}{rgb}{.90,.90,.90}
\definecolor{greyish2}{rgb}{.96,.96,.96}
\definecolor{greyish3}{rgb}{.37,.37,.37}
\definecolor{darkblue2}{rgb}{0.3,0.4,0.9}
\definecolor{Blue3}{RGB}{31, 119, 180}

\definecolor{blue3}{RGB}{31, 119, 180}
\definecolor{red3}{RGB}{	214, 39, 40}
\definecolor{orange3}{RGB}{255, 127, 14}
\definecolor{green3}{RGB}{44, 160, 44}
\definecolor{repBlue}{RGB}{31, 119, 180}
\definecolor{repRed}{RGB}{	214, 39, 40}
\definecolor{repGreen}{RGB}{44, 160, 44}

\newcommand\diff{\mathrm{d}}

\newcommand{\ysp}{y_{\mathrm{sp}}}

\newcommand{\Tsp}{T_{\mathrm{sp}}}
\newcommand{\largeD}{large-\hspace{-0.1em}$D$ }

\newcommand{\floor}[1]{\left\lfloor #1 \right\rfloor}
\newcommand{\ceiling}[1]{\left\lceil #1 \right\rceil}

\definecolor{vio}{RGB}{19, 130, 164}
\definecolor{vioo}{RGB}{89, 2, 155}
\newcommand{\Comment}[1]{{}}
\usepackage{empheq}

\usepackage[linktocpage=true]{hyperref}
\hypersetup{
colorlinks=true,
citecolor=darkblue,
linkcolor=reddish,
urlcolor=darkblue,
pdfauthor={},
pdftitle={},
pdfsubject={}
}

\usepackage{colortbl}
\definecolor{lightgreen}{cmyk}{0.2, 0, 0.2, 0.2}
\definecolor{lightgray2}{cmyk}{0.1,0.1,0,0.1}
\definecolor{Red2}{RGB}{214, 39, 40}
\definecolor{Blue2}{RGB} {31, 119, 180}
\definecolor{Orange2}{RGB}{255, 127, 14}
\definecolor{Green2}{RGB}{44, 160, 44}

\makeatletter
\newlength{\apb@width}
\newcommand{\autoparbox}[2][c]{\settowidth{\apb@width}{#2}\parbox[#1]{\apb@width}{#2}}

\makeatother


\def\beq{\begin{equation}}
\def\eeq{\end{equation}}
\def\be{\begin{equation}}
\def\ee{\end{equation}}

\newcommand\ve{\varepsilon}

\DeclarePairedDelimiter\abs{\lvert}{\rvert}

\allowdisplaybreaks[1]
\newcommand\sqmatrix[2][c]{%
  \fixTABwidth{T}%
  \setbox0=\hbox{$\tabbedCenterstack{#2}$}%
  \setstackgap{L}{\dimexpr\maxTAB@width+\tabbed@gap}%
  \tabbedCenterstack[#1]{#2}%
}

\usetikzlibrary{shapes.misc}

\tikzset{cross/.style={cross out, draw=black, minimum size=2*(#1-\pgflinewidth), inner sep=0pt, outer sep=0pt},
cross/.default={1pt}}

\usetikzlibrary{calc}

\tcbset{
	mybox/.style={
		colframe=black,
		colback=white,
		boxrule=0.5pt,
		arc=3pt,
		width=\textwidth-25pt,
		boxsep=8pt,
		left=10pt, right=5pt, top=-10pt, bottom=5pt
	}
}

\begin{document}

%TITLE PAGE=============================

\newgeometry{top=2cm, bottom=2cm, left=2cm, right=2cm}

\begin{titlepage}
\setcounter{page}{1} \baselineskip=15.5pt 
\thispagestyle{empty}

\begin{center}
{\fontsize{16}{16} \bf To Infinity and Beyond: The Perfect Fluid Critical Spacetime}
\end{center}

\vskip 30pt
\begin{center}
\noindent
{\fontsize{12}{18}\selectfont 
Craig R. Clark and Guilherme L. Pimentel}
\end{center}

\begin{center}
\vskip 8pt
\textit{Scuola Normale Superiore and INFN, Piazza dei Cavalieri 7, 56126, Pisa, Italy}
\end{center}

\vspace{0.4cm}
\begin{center}{\bf Abstract}\end{center}

At the threshold between dispersion and black hole formation, the collapse of a perfect fluid is governed by a continuously self-similar spacetime containing a naked singularity. Within spherical symmetry, all but one of its physical perturbation modes decay, making it a universal intermediate attractor. We construct this spacetime to leading order in the inverse number of spacetime dimensions, separating it into distinct regions controlled by simpler equations of motion. These regions describe an approximately FLRW core surrounded by expanding fluid shells. The naked singularity can consequently be understood locally as a piece of a cosmological big crunch. The key difficulty in this construction is that the breakdown of analyticity at the sonic point is invisible at any finite order in the perturbative expansion. Using resurgence, we recover this nonperturbative information from the large-order behaviour of the perturbative coefficients. Requiring the associated Stokes jump to vanish selects a discrete family of solutions, ordered by increasing central density. The first corresponds to a homogeneous FLRW cosmology, while the second is the critical spacetime.

\noindent 

\vskip 15 pt

\end{titlepage}
\restoregeometry

\newpage
\setcounter{tocdepth}{2}
\setcounter{page}{2}

\linespread{0.75}
\tableofcontents
\linespread{1.}

%%%%%%%%%%%%%%%%%%%%%%%%%%
This is the second in a series of papers on the critical gravitational collapse of a perfect fluid. The main goal of these papers is to establish techniques that allow us to construct the critical spacetime and analytically compute the scaling exponents associated with critical collapse, thereby giving insight into the origin of universality. In order to give an overview of the results, we briefly summarise the contents of each paper:

\vskip 15pt

In the first paper, ``A Guide to the Critical Collapse of a Perfect Fluid", we review the previous literature connecting astrophysical studies of collapse with the modern picture of critical black hole formation, and set up the Einstein-Euler equations in an arbitrary number of spacetime dimensions. An important role is played by the spacetime that separates dispersion from black hole formation, which contains a naked singularity. This spacetime displays continuous self-similarity, which considerably simplifies and constrains the possible solutions of the equations of motion. We then analyse the conditions for analytic passage through a sonic point. By building numerical solutions in various dimensions, we suggest scalings of the physical quantities of interest with the number of spacetime dimensions $D$, serving as a starting point for the next papers.

\vskip 15pt
In the second paper, ``To Infinity and Beyond: The Perfect Fluid Critical Spacetime", we analytically construct the critical self-similar spacetime from the Einstein-Euler equations in an expansion in $1/D$. An essential part of the construction is to detect, and ultimately forbid, the presence of a Stokes jump that signals an exponentially small nonanalytic contribution at the sonic point. Requiring this jump to vanish selects the central density and restricts the possible spacetimes to be in a discrete family, one of which is the naked singularity that controls critical collapse. This selection condition is extracted from large-order perturbative coefficients, and so we review the necessary asymptotic and resurgence techniques as needed. Interestingly, the collapsing core is well-approximated at leading order by a piece of a crunching FLRW cosmology, relating the local geometry near the naked singularity to that of a big crunch. 

\vskip 15pt

In the third paper, ``Gravitational Collapse, Criticality and Universality In Infinite Dimensions", we study small perturbations of the critical spacetime at leading order in $1/D$. The same sonic analyticity condition that selected the central density in the second paper now selects the allowed Lyapunov exponents. Within the smooth, spherically symmetric sector, we show that all but two perturbations are decaying, and hence irrelevant. One of the growing perturbations is a gauge mode and thus unphysical; the other growing perturbation is physical. This supports the codimension-one interpretation of the critical spacetime and provides a perturbative explanation of the universality in the critical collapse of a perfect fluid. Moreover, the physical growing mode gives a ``mean-field-like'' length-scaling exponent of $1/2$, independent of the equation of state of the fluid at leading order.
\vskip 15pt
\newpage

\section{Introduction}\label{sec:1}

In the past thirty years, a large body of evidence has accumulated demonstrating that, at the brink of black hole formation, gravity encodes universal scaling laws. These scaling laws have been observed in numerical simulations of one-parameter families of initial data across a wide range of matter models, typically with spherical symmetry \cite{Gundlach:2025yje}. Taking as a benchmark model the critical collapse of a perfect fluid, in this paper we will construct the spacetime governing this threshold using an expansion in the inverse number of spacetime dimensions. This spacetime, having ``zero black hole mass", has a naked singularity, instead of a horizon. Thus, critical collapse provides an explicit quantitative window into the study of singularities, and perhaps an avenue for understanding how quantum gravity may modify this classical picture. 

\vspace{1em}

Critical phenomena in gravitational collapse were first observed for a massless scalar field \cite{Choptuik:1992jv}, and then for the collapse of a radiation fluid \cite{Evans:1994pj}. A key observation in the numerical simulations with near-threshold initial data was the emergence of an approximately self-similar region governed by an exactly self-similar critical solution. For the two systems above, this symmetry manifests in different ways. The scalar field critical solution is discretely self-similar (DSS), whereas the perfect fluid with a linear equation of state, $p=w\rho$, admits a continuously self-similar (CSS) critical solution \cite{Maison:1995cc,Neilsen:1998qc}. We focus on the fluid critical solution, commonly referred to as the Evans--Coleman or the General Relativistic Hunter (a) solution \cite{Harada:2001nh,Maeda:2001jh}, which we denote by GRHA.

There are a few surprising facts about this critical solution. The first is that, despite the fine-tuning needed to produce a naked singularity, all but one of its physical spherically symmetric perturbation modes decay relative to this critical background. This property is intimately tied to the universality of the system as it implies that all near-critical evolutions develop a region that approaches the same spacetime, largely ``forgetting'' the details of their initial data. The single physical growing mode is then responsible for eventually driving the evolution away from this common solution, with its growth rate controlling the critical scaling laws \cite{Koike:1995jm,Maison:1995cc}. This common self-similar background appears as a ``fixed point'' under scale transformations and is the object we construct here. With this background in hand, the final paper of this series, ``Gravitational Collapse, Criticality and Universality in Infinite Dimensions'' (hereafter Paper III), will determine its perturbation spectrum in the \largeD limit, derive the critical scaling law for the black hole mass and give a perturbative demonstration of universality.

The second surprise is that, near its regular centre, the critical solution has the same leading radial behaviour as a fluid-filled flat FLRW cosmology approaching a big crunch. The naked singularity within the full inhomogeneous critical spacetime can therefore be viewed locally as the central part of this crunch. This presents a beautiful example of the mantra that falling into the black hole singularity is similar to experiencing a crunching cosmology.

\vspace{1em}

To understand how we build this threshold spacetime, let us first recall its physical and mathematical structure. The spacetime consists of a collapsing central core surrounded by an expanding exterior. A rarefaction wave that decelerates and reverses the infalling fluid propagates towards the centre in a way that is tied to the shrinking self-similar scale. This sets up the fine-tuned balance that is characteristic of a threshold solution. Successive shells turn around and join the expanding exterior, while a progressively smaller central core continues collapsing without becoming trapped~\cite{Evans:1994pj}.

The continuous self-similarity of the perfect fluid critical solution affords a considerable simplification compared with the discrete self-similarity of the scalar field critical solution, reducing the Einstein--Euler equations to a set of coupled nonlinear ordinary differential equations \cite{Cahill:1970ew,Carr:1998at}. In order to describe the observations in the numerics, the solutions that we seek to these equations must be regular at the centre up until the point at which the naked singularity forms. For a fixed spacetime dimension and equation of state parameter, this boundary condition leaves a one-parameter family of candidate profiles \cite{Ori:1989ps}, labelled by the dimensionless central density, $\eta_{0}$ \footnote{The density at the centre behaves as $\rho(t,0)=\eta_{0}/t^{2}$, where $t<0$ is the central proper time and the naked singularity forms at $t=0$.}. Regularity at the centre, albeit essential, is therefore not sufficient to select the required profile. 

If we follow these profiles outwards, we see that they encounter a sonic point, where a similarity hypersurface becomes characteristic for sound propagation and the reduced ordinary differential equations are formally singular. Regularity at this crossing restricts the allowed solutions, but can still leave a continuous family.\footnote{The detailed behaviour of the solutions depends on the eigenvalues of the desingularised flow at the sonic point. For example, at a nodal sonic point, there can be a continuous family of regular profiles whose generic members have only finite differentiability, $C^{k}$ for some $k\geq1$.} It is the further requirement of {\it analyticity} that supplies the additional selection condition, restricting the allowed solutions to a discrete set~\cite{Ori:1989ps,Harada:2001hk}. This set includes the homogeneous crunching FLRW solution, the GRHA solution and a proposed set of higher Hunter solutions. Determining this discrete set is therefore a nonlinear boundary-value problem, from a regular centre to a sonic point, which has traditionally been approached numerically.

\vspace{1em}

In the first paper of this series, ``A Guide to the Critical Collapse of a Perfect Fluid", hereafter Paper I, we followed exactly this approach. We formulated the self-similar Einstein--Euler system in an arbitrary number of spacetime dimensions and analysed its regular-centre and sonic point boundary conditions. We then followed the GRHA branch numerically as the equation of state parameter $w$ and the number of spacetime dimensions $D$ were varied. The local analysis and numerical dependence of this branch on $D$ provide the starting point for the analytic construction developed here.

Developing a controlled analytic approximation to this critical spacetime presents two main difficulties. First, there is no obvious small parameter with which to organise such an expansion. Self-similarity removes the overall length scale without supplying a small ratio of length scales in which to expand. Second, even if a perturbative solution can be constructed, it must still resolve the sonic point selection mechanism, and there is no guarantee that the expansion retains all of the information needed to do so.\footnote{We applied the \largeD expansion to construct CSS solutions to a free scalar field~\cite{Clark:2025tqi}. However, these CSS scalar-field solutions do not describe the generic DSS collapse threshold observed by Choptuik. They correspond to repulsive fixed points rather than to a codimension-one attractor. Furthermore, the particular choice of boundary conditions meant that a ``sonic point''-like nonanalyticity did not need to be resolved in that system.}

These difficulties have made the construction of critical spacetimes less accessible to the perturbative methods typically used in theoretical physics. A controlled analytic expansion would therefore provide a way for this community to engage more directly with critical collapse, complementing the numerical and mathematical approaches that have driven much of its development so far.

In this paper, we bridge this gap by developing such a perturbative approach for the perfect fluid using the inverse number of spacetime dimensions, $1/D$, as a small parameter. We are able to analytically construct the full GRHA background in the \largeD limit and resolve the sonic point selection problem within the same framework. For convenience we define the small parameter as
\begin{equation}
    \ve\equiv \frac{1}{D-2}\to0^{+}\,,\qquad 0<w<1 \quad \text{fixed}\,.
\end{equation}

The construction consists of two parts. First, we use the method of matched asymptotics \cite{BenderOrszag:1999} to construct the solution in up to three distinct regions, each with its own scaling limit and dominant balance between terms in the equations of motion. These regions consist of an FLRW-like core, a connecting region containing the rarefaction wave, and a short dilute outgoing region. 

This perturbative construction, however, leaves the dimensionless central density, $\eta_{0}$, completely undetermined. It therefore seems as though we have lost the information about analyticity --- precisely the difficulty that we anticipated above. In the numerics we saw that this parameter plays the role of a nonlinear eigenvalue, controlling the amplitude of the nonanalytic sonic sector that must vanish for the solution to be analytic. The difficulty is that this sector is exponentially small in the \largeD expansion and hence invisible at every algebraic order in $1/D$. 

Although no fixed-order calculation can resolve this nonanalytic sector, we will demonstrate that the information about it survives in the large-order growth of the perturbative coefficients \cite{Dorigoni:2014hea,Dunne:2026Lectures}. The second part of the construction therefore uses WKB to identify this exponentially small sector and resurgence to extract its amplitude from the late terms of the perturbative series. Requiring the amplitude to vanish turns sonic analyticity into an explicit condition on the perturbative coefficients, selecting a discrete set of allowed central densities, as expected.

\vspace{1em}

At leading order, the resulting eigenvalue condition reduces to finding the roots of a polynomial in $\eta_{00}$, where $\eta_{0}=\eta_{00}+\mathcal{O}(\ve)$. The simplest formulation of this condition is obtained from the leading order connecting region, where the polynomial degree increases with the number of coefficients computed. The roots that stabilise as the polynomial degree is increased approximate the discrete set of leading central densities of analytic profiles within the regular-centre family. \footnote{Although we do not compute them here, the subleading corrections can be determined successively from the corresponding higher-order connecting equations or from the inner region. The branch is already selected at leading order, meaning that each new $\ve$ correction is fixed by a linear condition that involves the previously determined coefficients, rather than a new high-order polynomial.}

In this leading \largeD calculation, the stable root with the smallest central density corresponds to the homogeneous, spatially flat crunching FLRW solution. This solution does not have the collapsing core and expanding exterior expected for the critical solution. The next stable root, corresponding to the second smallest central density, gives the GRHA branch, identified by its global behaviour and the single growing physical mode established in Paper III. The further stable roots give additional analytic branches related to the relativistic Hunter hierarchy \cite{Harada:2001nh,Koike:1999eg}. We have also constructed these profiles, but defer their presentation and detailed analysis to a follow-up paper.

One surprising feature is that, contrary to our working assumption based on the numerical results of Paper I, the transition value between quasi-static and Minkowski asymptotic futures remains at a nonzero value of $w$ as $D\to \infty$. All three possible GRHA asymptotic futures observed at $D=4$ are therefore captured within our fixed $w$ expansion.

With the eigenvalue fixed, our matched asymptotic construction of the GRHA spacetime is complete up to the order considered. It is valid for fixed values of the equation of state parameter, $0<w<1$. The expansion nevertheless loses uniform validity when $w=\mathcal{O}(\ve)$, with this case requiring a separate scaling analysis that is beyond the scope of this paper. This scaling regime includes the conformal fluid with equation of state $w=1/(D-1)$.

\vspace{1em}

Finally, it is interesting to note that this use of $1/D$ as an expansion parameter differs from the more familiar localisation of dynamics near black hole horizons \cite{Emparan:2013moa,Emparan:2020inr}. In those cases, the radial dependence of the gravitational potential produces a separation between near-horizon and far regions as $D$ increases. However, as we saw in Paper I, the maximum compactness of the GRHA solution actually decreases as $D$ increases, moving away from the apparent-horizon condition \footnote{A similar suppression of compactness can be inferred from the recent \largeD DSS scalar field solutions too \cite{Ecker:2026zps}.}. The separation into regions that we observe here instead reflects the different dominant balances and gradient scales of the fluid equations, rather than localisation near a black hole horizon.

\subsection*{Setup}

We will now briefly recall the formulation of Paper I, together with the local analysis and numerical results that motivate the scalings used below. Throughout, we set $c\equiv1$ and choose gravitational units such that the gravitational coupling constant 
\begin{equation}
    \kappa_{D}\equiv \frac{8\pi G_{D}}{c^{4}}=1\,,
\end{equation}
where $G_{D}$ is Newton's constant in $D$ spacetime dimensions.

We use comoving coordinates for a spherically symmetric perfect fluid, with metric
\begin{equation}
    \diff{s}^{2}=-\alpha(t,r)^{2}\diff{t}^{2}+a(t,r)^{2}\diff{r}^{2}+R(t,r)^{2}\diff{\Omega}_{D-2}^{2}\,,
\end{equation}
where $\alpha$ is the lapse, $a$ is the radial metric function, $R$ is the areal radius, and $\diff{\Omega}_{D-2}^{2}$ is the metric on the unit $(D-2)$-sphere. The comoving fluid is represented by the stress tensor and linear equation of state
\begin{equation}
    \begin{aligned}
        T_{\mu\nu}= \left(\rho(t,r)+p(t,r)\right)&u_{\mu} u_{\nu}+ p(t,r)g_{\mu\nu}\,,\qquad u^{\mu}=\alpha^{-1}(1,0,\ldots,0)^{T}\,,\\
        \qquad &p=w\rho\,,\qquad 0<w<1\,.
    \end{aligned}
\end{equation}
To simplify the field equations, we introduce the generalised Misner--Sharp mass \cite{Misner:1964je}, $m(t,r)$,
\begin{equation}
    1-\frac{2m}{R^{D-3}}=g^{\mu\nu}\partial_{\mu}R\partial_{\nu}R\,,
\end{equation}
which provides a quasi-local measure of the gravitating energy enclosed by a sphere of radius $R$.

Continuous self-similarity allows us to factor out the overall scale of the geometry. It can be expressed as a dilation symmetry generated by a proper homothetic vector field $\xi$ satisfying \cite{Cahill:1970ew}
\begin{equation}
    (\mathcal{L}_{\xi}g)_{\mu\nu}=2g_{\mu\nu}\,.
    \label{eqn:homometric}
\end{equation}
In comoving coordinates that are adapted to the homothety, $\xi=t\partial_{t}+r\partial_{r}$, so we introduce 
\begin{equation}
     x \equiv \log\left(\frac{r}{-t}\right)\,,\qquad \tau\equiv -\log\left(\frac{-t}{t_{0}}\right)\,,\qquad t<0\,,
\end{equation}
where $t_{0}>0$ is an arbitrary reference scale. The coordinate $x$ is invariant under the homothety and is the self-similar variable, while $\tau$ is the scaling variable that tracks the shrinking scale as $t\to0^{-}$. Since CSS fixes the dependence of the functions on $\tau$, we write the fields as
\begin{equation}
    \rho=r^{-2}\eta(x)\,,\qquad
    m=r^{D-3}M(x)\,,\qquad
    R=rS(x)\,,\qquad
    \alpha=\alpha(x)\,,\qquad a=a(x)\,.
\end{equation}
The remaining dimensionless functions depend only on $x$, reducing the Einstein--Euler equations to a system of ordinary differential equations and an algebraic constraint.

Two of the differential equations are the fluid conservation equations, which can be integrated directly. Fixing the remaining time and radial gauges as in Paper I then gives
\begin{equation}
    \alpha=\left(\frac{\eta_0 }{\eta}e^{2x}\right)^{\!\frac{w}{1+w}},
    \qquad
    a=\left(\frac{\eta_0}{\eta}\right)^{\!\frac{1}{1+w}}S^{-\frac{1}{\ve}}\,,
    \label{eqn:gaugefixed}
\end{equation}
so that $t$ is the proper time at the centre and
\begin{equation}
    \eta_{0}\equiv\lim_{x\to-\infty}e^{-2x}\eta(x)=t^{2}\rho(t,0)\,,
\end{equation}
is the dimensionless central density.

For the asymptotic analysis, it is convenient to write the remaining equations as an autonomous system in the variables
\begin{equation}
    y(x) \equiv \frac{1-\ve}{\ve^{2}}\,
      \frac{M}{S^{\frac{1+\ve}{\ve}}\eta}\,,\qquad  V_{x}(x)^{2}\equiv\frac{a^{2}}{\alpha^{2}}e^{2x}\,, \qquad T(x)\equiv e^{-2\frac{1-w}{1+w}x}V_{x}^{2}\left(\frac{\eta}{\eta_{0}}\right)^{\frac{1-w}{1+w}}\,.
\end{equation}

The signed quantity $V_{x}=-\sqrt{V_{x}^{2}}$ is the velocity of the constant $x$ hypersurfaces relative to the fluid, while $y$ tracks the areal motion of the comoving shells through
\begin{equation}
    \frac{S'}{S}=\frac{y-1}{1+w}\,.
\end{equation}
Hence we can see that $y<1$ describes collapse, $y>1$ describes expansion and a crossing of $y=1$ marks the collapse--expansion boundary. The auxiliary variable $T$ absorbs the non-integer powers in the equations and closes the autonomous system. The reduced equations then take the form
\begin{equation}
    \begin{aligned}
        \ve \frac{y'}{y} &= \frac{w(1-\ve)}{1+w}\left(\frac{1}{y}-1\right)-\frac{1+\ve}{1+w}(y-1)+\frac{N}{V_{x}^{2}-w}\\
        \ve \frac{T'}{T} &= -\frac{2}{1+w}(y-1)+\frac{1-w}{1+w}\frac{N}{V_{x}^{2}-w}\\
        \ve \frac{(V_{x}^{2})'}{V_{x}^{2}}&= \frac{2\ve(1-w)}{1+w}-\frac{2}{1+w}(y-1)+\frac{2(1-w)}{1+w}\frac{N}{V_{x}^{2}-w}\,.
    \end{aligned}
    \label{eqn:css-final}
\end{equation}
where the common numerator, $N$, is given by
\begin{equation}
    N \equiv 2w\ve +V_{x}^{2}(y-1)-(1+w)^{2}\ve^{2}\eta_{0}T\,.
\end{equation}
Obtaining this system involves differentiating the original algebraic constraint. The undifferentiated relation
\begin{equation}
  \frac{1}{\eta(x)S^2} = \frac{2\ve^{2}}{1-\ve} y+\frac{(w+y)^2-V_{x}^{2}(y-1)^{2}}{(1+w)^{2}\eta_{0}T}\,,
  \label{eqn:constraint}
\end{equation}
must therefore be imposed at one point to remove the extra formal integration constant. It is then automatically preserved by the evolution of the system.

With the constraint and gauge fixed, regularity at the centre gives the common leading behaviour
\begin{equation}
    \begin{aligned}
        y(x) &\sim \frac{1-\ve}{1+\ve}\,,\\
        V_{x}^{2}(x) &\sim \left(\frac{1+w-\ve(1-w)}{(1+w)(1+\ve)}\right)^{\frac{2}{1+\ve}}e^{\frac{2x(1+w-\ve(1-w))}{(1+w)(1+\ve)}}\,, \qquad \text{as}\qquad x\to-\infty\\
        T(x) &\sim \left(\frac{1+w-\ve(1-w)}{(1+w)(1+\ve)}\right)^{\frac{2}{1+\ve}}e^{\frac{2x(1+w-\ve(1-w))}{(1+w)(1+\ve)}}\,.
    \end{aligned}
    \label{eqn:asymptoticlargex}
\end{equation}
This boundary condition leaves a one-parameter family of solutions, labelled by $\eta_{0}$. In this formulation, the parameter appears explicitly in the differential equations rather than in the leading data at the centre. Its allowed values are fixed by requiring analyticity when the solution is continued through the sonic point.

\subsection*{The Sonic Point}

The sonic point is reached when the similarity surfaces of constant $x$ move at the speed of sound relative to the fluid. Since the sound speed is $c_{s}^{2}=w$, the sonic point occurs at $x=x_{\text{sp}}$ with 
\begin{equation}
    V_{x}^{2}(x_{\text{sp}})=w\,.
\end{equation}
At this point, the constant-$x$ surface becomes characteristic for sound propagation, resulting in the CSS-reduced equations becoming degenerate \cite{Harada:2001hk}, as reflected by the denominator in \eqref{eqn:css-final}. In order for the first derivatives to remain finite we therefore require the compatibility condition
\begin{equation}
    N(x_{\text{sp}})=0\,.
    \label{eqn:compatibilitycond}
\end{equation}
However, this does not always determine a unique solution on its own. In particular, when a nodal sonic point is crossed along the \textit{primary} direction, there can be a continuous family of regular profiles whose generic members have only finite differentiability. To understand this case, one may desingularise the differential equations using
\begin{equation}
    \frac{\diff{x}}{\diff{\xi}}=w-V_{x}^{2}\,,
\end{equation}
to turn the sonic point into a regular equilibrium point. Upon linearisation, it is found that this equilibrium point has two transverse eigenvalues, which in the nondegenerate nodal case are ordered $\lambda_{\scriptscriptstyle{-}}<\lambda_{\scriptscriptstyle{+}}<0$, with the \textit{primary} direction associated with the more slowly decaying mode, $\lambda_{\scriptscriptstyle{+}}$. A crossing tangent to this primary direction has the leading local Frobenius form \footnote{Here, the leading nonanalytic correction is a power of the distance from the sonic point, multiplying a regular power series. We use ``Frobenius mode'', ``Frobenius amplitude'', ``Frobenius exponent'' and ``Frobenius vector'' as shorthand for this local nonanalytic correction, coefficient $\sigma_{\scriptscriptstyle{\text{L/R}}}$, its indicial exponent $p$, and its leading coefficient vector $\vec{r}_{\text{sp}}$.} with $\vec{\psi}\equiv (y,T,V_{x}^{2})^{T}$
\begin{equation}
    \vec{\psi}(x)\sim \vec{\psi}_\text{an,+}(x)+
    \begin{cases}
        \sigma_{\scriptscriptstyle{\text{L}}}\,(x_{\text{sp}}-x)^{p}\,\,\vec{r}_{\text{sp}}+\cdots,
        & x<x_{\text{sp}}\\
        \sigma_{\scriptscriptstyle{\text{R}}}\,( x-x_{\text{sp}})^{p}\,\,\vec{r}_{\text{sp}}+\cdots,
        & x>x_{\text{sp}}
    \end{cases}
    \qquad p=\frac{\lambda_{\scriptscriptstyle{-}}}{\lambda_{\scriptscriptstyle{+}}}>1\,,
    \label{eqn:sonicFrob}
\end{equation}
where $\vec{\psi}_{\text{an},+}$ is the analytic local primary branch and $p$ is the indicial, or Frobenius, exponent that we will assume is noninteger throughout. The vector that describes the relative amplitudes, $\vec{r}_{\text{sp}}$, of each of the variables is normalised in the $y$ variable to
\begin{equation}
    \vec{r}_{\text{sp}}=\left(1,\frac{T_{\text{sp}}(1-w)}{\ysp(1+w)},\frac{2w(1-w)}{\ysp(1+w)}\right)^{T}\,,
\end{equation}
where $\ysp$ and $T_{\text{sp}}$ denote the values of the functions at the sonic point.

For noninteger $p$, generic trajectories with nonzero amplitudes are $C^{\floor{p}}$, but not $C^{\ceiling{p}}$ regular, so the number of finite derivatives can be large without the solution being analytic. If only $C^{\floor{p}}$ regularity is required, then the amplitudes $\sigma_{\scriptscriptstyle{\text{L/R}}}$ on the two sides are locally independent, and a given $\eta_{0}$ does not fix a unique supersonic continuation. 

Analyticity, however, removes this freedom as it requires both amplitudes to vanish.

Integrating from the regular centre determines the left nonanalytic amplitude, $\sigma_{\scriptscriptstyle{\text{L}}}$, as a function of $\eta_{0}$. Sonic analyticity therefore selects the values $\eta_{0}=\eta_{*}$ for which
\begin{equation}
    \sigma_{\scriptscriptstyle{\text{L}}}(\eta_{*};w,\ve)=0\,.
\end{equation}
For such a value, requiring $\sigma_{\scriptscriptstyle{\text{R}}}=0$ then fixes the unique analytic continuation on the supersonic side. Generically, this condition selects isolated values of $\eta_{0}$, giving a discrete set of regular-centre CSS solutions. The GRHA member of this set is identified by its global behaviour and its connection to the branch found numerically in Paper I.

Throughout this paper, rather than allowing the independent $C^{\floor{p}}$ matching across the sonic point, we will focus on the \textit{analytic} continuation of the subsonic solution around the sonic point. By requiring the upper and lower continuations to agree and give the same real supersonic solution, analyticity will be imposed and give a selection condition on the allowed values of $\eta_{0}$.

\subsection*{Large-$\boldsymbol{D}$ Scalings and Properties}

We now specialise this boundary-value problem to the \largeD limit at fixed $w$, guided by the local and numerical analysis of Paper I. The properties and scalings suggested by that analysis will serve as our \textit{working assumptions} whose self-consistency will be verified as the construction proceeds.

First, we conjectured that the GRHA solution crosses a nodal sonic point along the primary direction in the \largeD limit. Writing $\ysp\equiv y(x_{\text{sp}})$, the local analysis and numerical results suggested  
\begin{equation}
    \eta_{0}(w,\ve)\sim \eta_{00}(w)+\ve \eta_{01}(w)+\cdots\,,\qquad \ysp(w,\ve) \sim 1+\ve y_{\text{sp},1}(w)+\ve^{2}y_{\text{sp},2}(w)+\cdots\,.
    \label{eqn:scalings}
\end{equation}
With these scalings, the two sonic eigenvalues separate in scale
\begin{equation}
    \lambda_{\scriptscriptstyle{-}} \sim -\frac{w}{\ve}-\frac{2 w}{1+w}\left(w(1+y_{\text{sp},1})-1\right)+\cdots\,,\qquad \lambda_{\scriptscriptstyle{+}} \sim \frac{2 w}{1+w}\left(w(1+y_{\text{sp},1})-1\right)+\cdots\,,
\end{equation}
with one direction becoming fast, with an eigenvalue of order $1/\ve$, while the other remains slow and of order one. This local hierarchy is responsible for the slow--fast description that is developed in the next section. It also gives the Frobenius exponent
\begin{equation}
    \begin{aligned}
        p &\sim \frac{1}{2\ve}\frac{1+w}{1+w-w(y_{\text{sp},1}+2)}+\frac{w(1+w)(y_{\text{sp},2}-4)}{2(1+w-w(y_{\text{sp},1}+2))^{2}}\\
        &\qquad +(y_{\text{sp},1}+2)\frac{(9w^{2}+2w-3)+(y_{\text{sp},1}+2)(1+w-4w^{2})}{2(1+w-w(y_{\text{sp},1}+2))^{2}}+\cdots\,.
    \end{aligned}
    \label{eqn:pscaling}
\end{equation}
At a small fixed distance from the sonic point, $0<\abs{x-x_{\text{sp}}}<1$, the Frobenius factor $\abs{x-x_{\text{sp}}}^{p}$ is therefore exponentially small in $1/\ve$. The nonanalytic sector can consequently be invisible at every algebraic order in the \largeD expansion, while its amplitude still remains essential to the analytic selection condition of the GRHA solution. A beyond-all-orders calculation is therefore needed to recover this missing selection information.

The remaining input from Paper I is with regards to the outgoing exterior of the GRHA solution. At fixed $w$, we conjectured that the GRHA branch is of the asymptotically Minkowski Class A type \cite{Carr:1999xs,Carr:2002me}. In this case, the reduced variables we use approach the following limits 
\begin{equation}
    y\to+\infty\,,\qquad T\to0\,,\qquad V_{x}^{2}\to1\,, \qquad \text{as}\qquad x\to x_{0}^{-}\,.
    \label{eqn:Minkowskiendpoint}
\end{equation}
A local expansion about this endpoint is naturally organised by the independent variable scaling
\begin{equation}
    x_{0}-x = \mathcal{O}(\ve)\,,
    \label{eqn:Minkowskiscaling}
\end{equation}
which anticipates the short similarity-coordinate scale that will be used for this exterior region.

This particular working assumption, which had the weakest numerical evidence, will turn out to be false. We will explicitly see that for sufficiently small, but fixed, $w$, the GRHA solution instead has an asymptotically quasi-static future, with a Minkowski Class B solution separating the types of behaviour. The endpoint balance and short scaling above will only apply to the Class A case.

\subsection*{Outline}

In Section \ref{sec:2}, we find the solution to the differential equations in three different scaling limits using the method of matched asymptotics. We then use WKB analysis to derive the nonperturbative sector needed to impose sonic analyticity. Finally, we interpret the construction in terms of Geometric Singular Perturbation Theory (GSPT).

In Section \ref{sec:3}, we briefly introduce the resurgence techniques needed to evaluate this sector and derive the nonlinear eigenvalue condition selecting the central density $\eta_{0}$. We determine the discrete set of allowed leading eigenvalues, and identify the GRHA branch amongst them. We then use Darboux analysis and Padé approximation to determine the matching constant for the Class A outer region. Finally, we examine the quasi-static and Minkowski Class B futures, showing that the transition between quasi-static and Minkowski behaviour survives at a nonzero value of $w$ in the \largeD limit.

Finally, in Section \ref{sec:4}, we summarise the matched GRHA construction and discuss directions for further investigation.

The appendices are structured as follows. Appendix \ref{app:InnerRecursions} gives the recursion relations for the inner expansion. Appendix \ref{app:WKBDetails} provides further details of the WKB construction of the nonperturbative sector. Appendix \ref{app:RootDetails} discusses the structure and convergence of the leading eigenvalues. Finally, Appendix \ref{app:MinkowskiClassB} derives the additional outer region required for the separating Minkowski Class B solution.

\newpage
\section{Building the Critical Spacetime}\label{sec:2}

In the differential equations \eqref{eqn:css-final}, $\ve$ multiplies the highest derivatives and so setting $\ve=0$ reduces the differential order of the system. The \largeD limit is therefore a singular perturbation problem, typically requiring different scaling limits to be taken and matched together in order to satisfy all of the boundary conditions.

The first step in constructing the critical spacetime is therefore to resolve the different scales that characterise the distinct regions at large-$D$. Each scaling retains a different dominant balance in the Einstein--Euler equations, giving a distinct limiting system of the differential equations. In this section, we derive these scalings from successive losses of uniform validity, starting from the regular centre and working outwards. This gives a formal family of matched backgrounds, with the eigenvalue $\eta_{0}$ still undetermined. We then use WKB analysis to identify the nonanalytic sonic mode and its continuation into the next region. Finally, we use the slow--fast structure of the differential equations to give a more intuitive geometric picture of the construction.

\begin{figure}
	\centering
	\includegraphics[width=0.5\linewidth]{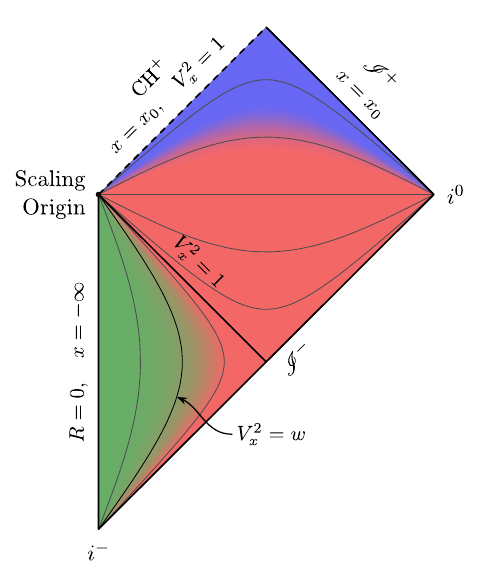}
	\caption{A conformal diagram showing schematically the domains of validity of each of the different scaling regions needed to construct the asymptotically Minkowski Class A GRHA critical solution. The scaling origin is the location of the naked singularity and the sonic point is marked within the inner region as the black hypersurface of constant $x$.}
	\label{fig:ConformalRegions}
\end{figure}

To help navigate this section, the three distinct scaling regions for the GRHA asymptotically Minkowski Class A branch are sketched in the conformal diagram in Figure \ref{fig:ConformalRegions}. Their names indicate their order from the centre outwards, rather than their widths in the similarity coordinate as is typical in boundary layer analysis, to match the critical collapse nomenclature of the ``interior'' and ``exterior'' regions:
\begin{itemize}
	\item {\color{mplGreen} \textit{Inner Region}} --- The fluid is slowly collapsing, with FLRW leading behaviour at the regular centre and inhomogeneous corrections developing outwards. The fixed-$x$ scaling is 
	\begin{equation}
		x=\mathcal{O}(1)\,,\qquad y-(1-2\ve)=\mathcal{O}(\ve^{2})\,,\qquad T=\mathcal{O}(1)\,,\qquad V_{x}^{2}=\mathcal{O}(1)\,.
	\end{equation}
	This region contains the regular centre and the sonic point. The scaling origin, where the naked singularity is, comes from a ``chunk" of the big crunch singularity of the standard FLRW solution.
	\item{\color{mplRed} \textit{Connecting Region}} --- This region contains the rarefaction wave and hence the transition of the shells from collapse to expansion. The crossing of $y=1$ in this region also marks the maximum compactness of the system. The relevant scales are
	\begin{equation}
		\ve e^{2x}=\mathcal{O}(1)\,,\qquad y-1=\mathcal{O}(\ve)\,,\qquad T=\mathcal{O}(1/\ve)\,,\qquad V_{x}^{2}=\mathcal{O}(1/\ve)\,.
	\end{equation}
	\item{\color{mplBlue} \textit{Outer Region}} --- The expanding fluid becomes increasingly dilute, rapidly approaching the Class A asymptotically Minkowski endpoint at $x=x_{0}$. This is a thin region in the similarity coordinate, with
	\begin{equation}
		x-x_{0}=\mathcal{O}(\ve)\,, \qquad y=\mathcal{O}(1)\,,\qquad T=\mathcal{O}\left(\ve^{\frac{1-w}{2w}}\right)\,,\qquad V_{x}^{2}=\mathcal{O}(1)\,.
	\end{equation}
	The density vanishes and the geometry approaches Minkowski spacetime along this similarity limit. However, as discussed in Paper I, these solutions are not asymptotically flat in the usual global sense \cite{Carr:2002me}.
\end{itemize}

The density at the origin behaves similarly to FLRW as
\begin{equation}
	\rho(t,0)=\frac{\eta_{0}}{t^{2}}\,.
\end{equation}
Let us emphasise again the nature of the singularity. The central worldline ends in a curvature singularity as $t\to0^{-}$ at the scaling origin. The FLRW-like interpretation of the inner region therefore gives a local picture of this collapse, where the naked singularity that forms at the centre is the FLRW crunch along $r=0$, modified by the inhomogeneous exterior that removes the rest. It is usually claimed that understanding black hole singularities will help us understand cosmological ones, and this is an example where the relation between them can be made precise.

\subsection{The Matched Perturbative Sector} \label{sec:2.1}

In each of the three regions, we choose scalings that retain the relevant dominant balance and then expand in $\ve$. Any integration constants that arise are constrained by the boundary data and by requiring agreement with adjacent expansions in a common overlap. This is the method of matched asymptotics \cite{BenderOrszag:1999}. The scaling for the next region can be identified from the previous one by looking for when terms that were subleading cease to be uniformly small. Since the regular-centre boundary condition lies at $x\to-\infty$, we begin with the inner region and work outwards from there. 

\subsubsection*{Inner Region}

First, let us do a little housekeeping in order to simplify the expansion. We define
\begin{equation}
	\Gamma_{F}\equiv \frac{1+w-\ve(1-w)}{(1+w)(1+\ve)}\,,\qquad \mathcal{A}_{\ve}\equiv \Gamma_{F}^{\frac{2}{1+\ve}}\,, \qquad X\equiv 2\Gamma_{F}x\,.
\end{equation}
This does not change the scaling in this region, but keeping the dependence on $\ve$ exact resums the regular-centre exponent \eqref{eqn:asymptoticlargex}. This resummation removes secular powers of $x$ that would otherwise arise from expanding that exponent.

We take the inner expansion to have the form
\begin{equation}
	\begin{aligned}
		y(X) &\sim \frac{1-\ve}{1+\ve}+\sum_{n\geq1}\ve^{n}y_{n}(X)\\
		T(X)&\sim t_{0}(X)\left[\mathcal{A}_{\ve}+\sum_{n\geq1}\ve^{n}t_{n}(X)\right]\\
		V_{x}^{2}(X)&\sim v_{0}(X)\left[\mathcal{A}_{\ve}+\sum_{n\geq1}\ve^{n}v_{n}(X)\right]\,.
	\end{aligned}
	\label{eqn:inneransatzae}
\end{equation}
The regular-centre data are then imposed through the boundary conditions
\begin{equation}
	\begin{aligned}
		&n=0:\,\qquad e^{-X}t_{0}(X)\to1\,,\qquad e^{-X}v_{0}(X)\to1\,,\\
		& n\geq1:\,\qquad y_{n}(X)\to0\,,\qquad t_{n}(X)\to0\,,\qquad v_{n}(X)\to0\,,\qquad \text{as} \qquad X\to-\infty\,.
	\end{aligned}
	\label{eqn:innerbcs}
\end{equation}
Keeping both the limiting value of $y$ and $\mathcal{A}_{\ve}$ exact in the ansatz keeps the $n\geq1$ boundary conditions simple.

Substituting our ansatzes \eqref{eqn:inneransatzae}, together with the eigenvalue expansion \eqref{eqn:scalings}, into the differential equations \eqref{eqn:css-final}, we find at leading order
\begin{equation}
	y_{1}=0\,,\qquad \frac{\diff{t_{0}}}{\diff{X}}=t_{0}\,,\qquad \frac{\diff{v_{0}}}{\diff{X}}=v_{0}\,.
\end{equation}
Our boundary conditions then give
\begin{equation}
	t_{0}=e^{X}\,,\qquad v_{0}=e^{X}\,.
\end{equation}
At each subsequent order, there is one algebraic equation and two first-order differential equations. This order reduction is the first indication of the slow--fast structure discussed in Section \ref{sec:2.3}. The higher order coefficients may then be generated recursively by the recursions given in Appendix \ref{app:InnerRecursions}.

Defining
\begin{equation}
	\Lambda_{0}\equiv(1+w)^{2}\eta_{00}-2\,,\qquad \Lambda_{1}\equiv (1+w)^{3}\eta_{01}+2(1+w)
\end{equation}
the first few terms are
\begin{equation}
	\begin{aligned}
		y_{2}(X) &= \frac{\Lambda_{0}}{w}e^{X}\\
		y_{3}(X) &= -\frac{\Lambda_{0}}{2w^{2}(1+w)}\left(\eta_{00}(1+w)^{3}-2(3+7w)\right)e^{2X} +\frac{\Lambda_{1}-(7+5w)\Lambda_{0}}{w(1+w)}e^{X}\\
		t_{1}(X)&= -\frac{\Lambda_{0}}{2w}e^{X}\,,\qquad v_{1}(X)=-\frac{\Lambda_{0}}{1+w}e^{X}\,.
	\end{aligned}
	\label{eqn:innerexplicit}
\end{equation}

Generally, we may see that the coefficients have the polynomial structure
\begin{equation}
	y_{n}(X) = \sum_{j=1}^{n-1}q_{n,j}(w,\eta_{00},\ldots,\eta_{0,n-j-1})e^{jX}\,,\qquad n\geq2\,,
    \label{eqn:InnerForm}
\end{equation}
with analogous expressions for $t_{n}$ and $v_{n}$. Consequently, the highest order exponential has coefficients that depend only on $w$ and $\eta_{00}$, while each successive lower order contains one further coefficient in the eigenvalue expansion.

This inner region \textit{contains the sonic point}. Solving our inner solution for $V_{x}^{2}=w$, and evaluating the remaining fields there gives
\begin{equation}
	\begin{aligned}
		X_{\text{sp}} &\sim \log(w)+ X_{\text{sp},1}\ve +\cdots\,,\\
		\ysp &\sim 1-2\ve +(1+w)^{2}\eta_{00}\ve^{2}+\left[(1+w)^{2}\eta_{01}-\frac{1}{2}\eta_{00}(1-w^{2})\Lambda_{0}\right]\ve^{3}+\cdots\,,\\
		\Tsp &\sim w - \frac{ w(1-w)}{2(1+w)}\Lambda_{0} \ve+\cdots\,,
	\end{aligned}
	\label{eqn:sonicvalues}
\end{equation}
with 
\begin{equation}
	X_{\text{sp},1} \equiv \frac{4+w\Lambda_{0}}{1+w}\,.
\end{equation}
This data satisfies the compatibility condition $N(X_{\text{sp}})=0$ order by order in $\ve$ for arbitrary coefficients in the expansion of the eigenvalue $\eta_{0}$. Furthermore, the inner coefficients reproduce the local analytic Taylor sector $\vec{\psi}_{\text{an}}$ at each algebraic order in $\ve$. Thus it appears as though we have found a family of analytic solutions through the sonic point. However, this does {\it not} establish analyticity of the exact regular-centre solution, as a non-analytic contribution that is beyond all algebraic orders can still be present as previously anticipated. We will identify this contribution in Section \ref{sec:2.2}.

There are two distinct limits to the uniform validity of this expansion. First, the inverse powers of $w$ in \eqref{eqn:innerexplicit} show that the fixed-$w$ assumption breaks down when $w=\mathcal{O}(\ve)$. This is the analytic evidence for the alternative double-scaling limit suggested by the numerics.

Second, the largest order exponentials can become comparable in size between different coefficients as $X$ increases. Factoring out the common $\ve$ in the leading diagonal of $y$, all of the terms 
\begin{equation}
	\ve^{n+1}e^{nX}=\ve\left(\ve e^{X}\right)^{n}\,,
\end{equation}
become of order $\ve$ when $\ve e^{X}=\mathcal{O}(1)$. This loss of ordering indicates a breakdown of uniform validity and identifies the new scale that we must introduce for the connecting region.

\subsubsection*{Connecting Region}

To resum this diagonal and find a uniformly valid description in this region, we introduce the coordinate
\begin{equation}
	u\equiv \ve e^{X}=\mathcal{O}(1)\,, \qquad X=\log(1/\ve)+\log(u)\,.
\end{equation}
At fixed $u$, the connecting scale is therefore displaced logarithmically towards larger $X$. 

Matching to the inner solutions within their common overlap then suggests an expansion of the form
\begin{equation}
	\begin{aligned}
		y(u) &\sim \frac{1-\ve}{1+\ve}+\ve Y_{1}(u)+\ve^{2}Y_{2}(u)+\cdots\\
		T(u) &\sim \frac{u}{\ve}T_{0}(u)\left[1+\ve T_{1}(u)+\cdots\right]\\
		V_{x}^{2}(u) &\sim \frac{u}{\ve}V_{0}(u)\left[1+\ve V_{1}(u)+\cdots\right]\,,
	\end{aligned}
	\label{eqn:ConnectingAnsatzae}
\end{equation}
The leading matching conditions in the overlap as $u\to0^{+}$ give the boundary conditions
\begin{equation}
	\begin{aligned}
		Y_{1}(u)\to0\,,\qquad T_{0}(u)\to1\,,\qquad V_{0}(u)\to1\,, \qquad \text{as} \qquad u\to0^{+}\,.
	\end{aligned}
	\label{eqn:connectingbcs}
\end{equation}
The matching conditions for the subsequent orders follow directly from the corresponding inner coefficients.

Substituting our ansatzes \eqref{eqn:ConnectingAnsatzae} into the differential equations \eqref{eqn:css-final}, using the variable $u$, gives three differential equations this time
\begin{equation}
	\begin{aligned}
		u\frac{\diff{Y_{1}}}{\diff{u}} &=1+\frac{Y_{1}\left(wY_{1}-1-3w\right)}{2(1+w)}+\frac{wY_{1}}{2uV_{0}}-\frac{(1+w)^{2}\eta_{00}T_{0}}{2V_{0}}\\
		u\frac{\diff{T_{0}}}{\diff{u}} &=-\frac{1}{2}Y_{1}T_{0}\\
		u\frac{\diff{V_{0}}}{\diff{u}} &=-\frac{w}{1+w}Y_{1}V_{0}\,.
	\end{aligned}
	\label{eqn:connectingeqnsLO}
\end{equation}
Using the last two, we may integrate to find
\begin{equation}
	V_{0}=T_{0}^{1-\nu}\,, \qquad \nu\equiv \frac{1-w}{1+w}\,,
\end{equation}
where the matching conditions fix the multiplicative constant. This leaves us with two differential equations
\begin{equation}
	\begin{aligned}
		uY_{1}' &=1+\frac{Y_{1}(wY_{1}-1-3w)}{2(1+w)}+\frac{w Y_{1}}{2u\,T_{0}^{1-\nu}}-\frac{(1+w)^{2}\eta_{00}}{2}T_{0}^{\nu}\\
		u\frac{T_{0}'}{T_{0}}&=-\frac{1}{2}Y_{1}\,.
	\end{aligned}
\end{equation}
The differential equations in this region clearly remain complicated despite the \largeD expansion. This is not surprising given that it corresponds to the region in which the most complicated physics occurs with the shells turning around and becoming outgoing. 

A formal expansion about the matching limit $u=0$ nevertheless provides a direct construction that is sufficient for our purposes. 

With all the coefficients depending only on $w$ and $\eta_{00}$, we take the series ansatzes
\begin{equation}
	Y_{1}(u) \sim \sum_{n\geq1}a_{n}u^{n}\,,\qquad T_{0}(u) \sim \sum_{n\geq0}b_{n}u^{n}\,,\qquad V_{0}(u) \sim \sum_{n\geq0}d_{n}u^{n}\,,
\end{equation}
and find the explicit recursions
\begin{equation}
	\begin{aligned}
		a_{n} &=\frac{1}{w}\left[(\Lambda_{0}+2)b_{n-1}-2d_{n-1}+\sum_{j=1}^{n-1}\left(n+j+\frac{2w}{1+w}\right)a_{j}d_{n-1-j}\right] \\
		b_{n} &= -\frac{1}{2n}\sum_{j=1}^{n}a_{j}b_{n-j}\\
		d_{n} &= -\frac{w}{n(1+w)}\sum_{j=1}^{n}a_{j}d_{n-j}\,,
	\end{aligned}
    \label{eqn:connectingrecursions}
\end{equation}
with
\begin{equation}
	a_{0}=0\,,\qquad b_{0}=d_{0}=1\,.
\end{equation}
The first few terms for $Y_{1}$ are
\begin{equation}
	a_{1} = \frac{\Lambda_{0}}{w}\,,\qquad a_{2}=-\frac{\Lambda_{0}\left(\eta_{00}(1+w)^{3}-2(3+7w)\right)}{2w^{2}(1+w)}\,,
\end{equation}
in exact agreement with the highest exponentials in the inner coefficients \eqref{eqn:innerexplicit}.

For now, this remains a formal series. Its exponential corrections will be identified in Section \ref{sec:2.2}, where we will see that there is an essential singularity and a branch cut at $u=0$ for generic choices of $\eta_{00}$. However, as we will also see, the condition that removes the sonic non-analyticity from the inner series will also remove the essential singularity and branch cut of this connecting series too. As a result, this formal series will become convergent, with a finite radius of convergence that can signify the loss of uniform validity of the connecting region in the Class A case.

Therefore, a local endpoint balance can already be performed to determine the scalings for the outer region and the form necessary for matching. Let us assume that, with $\eta_{00}$ chosen appropriately, the real connecting solution approaches a finite endpoint with $u=u_{0}>0$. Balancing \eqref{eqn:connectingeqnsLO} with a pole in $Y_{1}$ gives
\begin{equation}
	\begin{aligned}
		Y_{1}(u)&\sim \frac{1+w}{w}\frac{u_{0}}{u_{0}-u}+\cdots\\
		T_{0}(u) &\sim \left(\frac{w}{u_{0}^{2}}(u_{0}-u)\right)^{\frac{1+w}{2w}}+\cdots\qquad \text{as}\qquad u\to u_{0}^{-}\,.\\
		V_{0}(u)&\sim  \frac{w}{u_{0}^{2}}(u_{0}-u)+\cdots\,
	\end{aligned}
	\label{eqn:connectingend}
\end{equation}
The correction $\ve Y_{1}$ becomes order one when $u_{0}-u=\mathcal{O}(\ve)$. At the same time, we can see that $V_{x}^{2}$ falls back to order one, and $T$ becomes very small at order $\ve^{\frac{1-w}{2w}}$. This pole in $y$ and zero in $T$ are consistent with the behaviour anticipated for the asymptotically Minkowski endpoint \eqref{eqn:Minkowskiendpoint}, and hence identify the presence of the outer region. We will return to determine the matching constant $u_{0}$ in Section \ref{sec:3} once the eigenvalue has been appropriately fixed.

As a final remark, the leading connecting solution is a \textit{resummation} of the dominant diagonal exponentials of the inner expansion, whose terms have the form $\ve^{n+1} e^{nX}=\ve u^{n}$. These terms become successively suppressed as $u\to0$, and re-expanding it at fixed $X$ reproduces the dominant inner terms order by order. Consequently, the connecting expression can represent both regimes in the final leading-order matched profile. The inner and connecting regimes nevertheless still correspond to different dominant balances of the differential equations, and treating them separately can be helpful in understanding the sonic point and geometric structure of the solutions.

\subsubsection*{Outer Region}

It is important to distinguish the exact endpoint $x_{0}(w,\ve)$ from the leading approximation of the connecting endpoint $u_{0}$. Defining
\begin{equation}
	X_{0}\equiv2\Gamma_{F}x_{0}\,,\qquad u_{c}\equiv \ve e^{X_{0}}\,,
\end{equation}
where $u_{c}\to u_{0}$ as $\ve\to0^{+}$ \footnote{At subleading order, $u_{c}=u_{0}+\ve u_{0}\log(\ve)+\ve u_{1}+o(\ve)$, where $u_{1}$ is determined by the NLO connecting solution. Although subleading in $X_{0}$, the $u_{1}$ term produces an $\mathcal{O}(1)$ translation in $Z$, alongside the logarithmic translation from the $\ve\log(\ve)$. These corrections affect the placement of the outer profiles, but do not alter the leading outer equations below. }. We then introduce the outer coordinate
\begin{equation}
	Z\equiv\frac{X_{0}-X}{\ve}\,,\qquad u=u_{c}e^{-\ve Z}\,.
\end{equation}
In order for the subleading endpoint displacement to be negligible compared with $\ve Z$, we have the overlap
\begin{equation}
	\abs{\log(\ve)}\ll Z\ll\ve^{-1}\,,\qquad u_{0}-u\sim u_{0}\ve Z\,.
\end{equation}
The endpoint balance \eqref{eqn:connectingend} then gives the matching conditions
\begin{equation}
	\begin{aligned}
		y(Z) &\sim 1+ \frac{1+w}{wZ}+\cdots\\
		T(Z) &\sim \left(\frac{\ve}{u_{0}}\right)^{\frac{1-w}{2w}}(w Z)^{\frac{1+w}{2w}}+\cdots\\
		V_{x}^{2}(Z) &\sim wZ+\cdots\,.
	\end{aligned}
	\label{eqn:outermatching}
\end{equation}
Accordingly, we take the ansatz
\begin{equation}
	\begin{aligned}
		y(Z) &\sim \tilde{y}_{0}(Z)+\cdots\\
		T(Z) &\sim \left(\frac{\ve}{u_{0}}\right)^{\frac{1-w}{2w}}\tilde{t}_{0}(Z)+\cdots\\
		V_{x}^{2}(Z) &\sim \tilde{v}_{0}(Z)+\cdots\,.
	\end{aligned}
\end{equation}
We restrict the outer construction to leading order for now. At higher orders, the $\ve$-dependence of $T$ in this region can cause different terms to enter at different relative orders as $w$ is varied.

The leading order outer differential equations are
\begin{equation}
	\begin{aligned}
		\frac{\diff{\tilde{y}_{0}}}{\diff{Z}} &= -\frac{w(\tilde{y}_{0}-1)}{2(1+w)(\tilde{v}_{0}-w)} \left[\tilde{v}_{0}(\tilde{y}_{0}-1)+\tilde{y}_{0}+w\right]\\
		\frac{\diff{\tilde{t}_{0}}}{\diff{Z}} &= \frac{\tilde{t}_{0}(\tilde{y}_{0}-1)}{2(1+w)(\tilde{v}_{0}-w)}\left[(1+w)\tilde{v}_{0}-2w\right]\\
		\frac{\diff{\tilde{v}_{0}}}{\diff{Z}} &= \frac{w\tilde{v}_{0}(\tilde{v}_{0}-1)(\tilde{y}_{0}-1)}{(1+w)(\tilde{v}_{0}-w)}\,.
	\end{aligned}
    \label{eqn:outerequationsLO}
\end{equation}
On the nontrivial branch, we may use $\tilde{v}_{0}$ as the independent variable. Dividing the first and second equations by the third gives
\begin{equation}
	\begin{aligned}
		\frac{\diff{\tilde{y}_{0}}}{\diff{\tilde{v}_{0}}} &= \frac{\tilde{v}_{0}-w-(1+\tilde{v}_{0})\tilde{y}_{0}}
		{2\tilde{v}_{0}(\tilde{v}_{0}-1)}\\
		\frac{\diff{\tilde{t}_{0}}}{\diff{\tilde{v}_{0}}} &= \frac{(1+w)\tilde{v}_{0}-2w}{2w\tilde{v}_{0}(\tilde{v}_{0}-1)}\tilde{t}_{0}\,.
	\end{aligned}
\end{equation}
These may be solved to find
\begin{equation}
	\begin{aligned}
		\tilde{y}_{0}(\tilde{v}_{0}) &= \frac{c_{1}\sqrt{\tilde{v}_{0}}-\tilde{v}_{0}-w}{1-\tilde{v}_{0}}\\
		\tilde{t}_{0}(\tilde{v}_{0}) &= c_{2}\tilde{v}_{0}(\tilde{v}_{0}-1)^{\frac{1-w}{2w}}\,.
	\end{aligned}
\end{equation}
Since $\tilde{v}_{0}\sim wZ$ in the overlap
\begin{equation}
	\begin{aligned}
		\tilde{y}_{0}(Z) &\sim 1-c_{1}\sqrt{\frac{1}{wZ}}+\frac{1+w}{wZ}+\cdots\\
		\tilde{t}_{0}(Z) &\sim c_{2}(wZ)^{\frac{1+w}{2w}}+\cdots\,,
	\end{aligned}
\end{equation}
we can impose our matching conditions \eqref{eqn:outermatching} to fix
\begin{equation}
	c_{1}=0\,,\qquad c_{2}=1\,.
\end{equation}
Substituting these solutions back into the equation for $\tilde{v}_{0}$ gives
\begin{equation}
	\frac{\diff{\tilde{v}_{0}}}{\diff{Z}} =
	\frac{w\tilde{v}_{0}}{\tilde{v}_{0}-w}\,,
\end{equation}
which may be solved implicitly using the endpoint condition that $\tilde{v}_{0}(0)=1$ to fix the integration constant
\begin{equation}
	\tilde{v}_{0}-w\log\abs{\tilde{v}_{0}}=1+wZ\,.
\end{equation}
This expression may be solved in terms of the Lambert W function
\begin{equation}
	\tilde{v}_{0}(Z)=-w\,\text{W}_{-1}\left(-\frac{1}{w}e^{-\frac{1}{w}-Z}\right)\,,
\end{equation}
where $\text{W}_{-1}$ selects the branch with $\tilde{v}_{0}\geq1$ for $Z\geq0$. Its large-$Z$ behaviour is
\begin{equation}
	\tilde{v}_{0}(Z) \sim wZ+ w\log(wZ)+1+\cdots\,,
\end{equation}
giving exactly the behaviour needed for matching \footnote{The principal Lambert branch instead approaches the formal Kantowski--Sachs regime as $Z\to+\infty$, with $y\to-w$ and both $T$ and $V_{x}^{2}$ decaying exponentially. For the same matching constants, however, it is non-analytic through the sonic point.}.

Our leading order outer solution may therefore be written compactly as
\begin{equation}
	\begin{aligned}
		y(Z) &\sim \frac{\tilde{v}_{0}(Z)+w}{\tilde{v}_{0}(Z)-1}+\cdots\\
		T(Z) &\sim \left(\frac{\ve}{u_{0}}\right)^{\frac{1-w}{2w}}\tilde{v}_{0}(Z)(\tilde{v}_{0}(Z)-1)^{\frac{1-w}{2w}}+\cdots\\
		V_{x}^{2} &\sim \tilde{v}_{0}(Z)+\cdots\,.
	\end{aligned}
\end{equation}
As $Z\to0^{+}$, we also recover exactly the Minkowski limit \eqref{eqn:Minkowskiendpoint} as expected.

\vspace{2em}

The solutions in each of these three regions now give a matched formal family with the required central and exterior behaviour for the Class A GRHA solution. What remains is to select the member that is analytic at the sonic point. The eigenvalue $\eta_{0}$ supplies this selection, and once this is done, the $u_{0}$ matching parameter may then be computed. 

\subsection{The Nonperturbative Sector} \label{sec:2.2}

The matched expansion that we just constructed leaves $\eta_{0}$ undetermined because it cannot resolve the nonanalytic sonic contribution at any fixed algebraic order in $\ve$. In Paper I, the local Frobenius analysis and numerical trends suggested that this information is carried by a mode that becomes exponentially small in the \largeD limit. Here, we determine its WKB form and follow it into the connecting region. We only explicitly present the main arguments needed for the eigenvalue selection in Section \ref{sec:3}, but a much more detailed account can be found in Appendix \ref{app:WKBDetails}.

\vspace{1em}

Taking a WKB ansatz as a linear correction to the formal inner series, we find that this mode is controlled by the \textit{eikonal function}, or \textit{singulant}
\begin{equation}
    \chi'(X)= \frac{w}{2(w-e^{X})}\,,\qquad \chi_{\scriptscriptstyle{\text{L}}}=-\frac{1}{2}\log\left(w e^{-X}-1\right)\,,
    \label{eqn:innersing}
\end{equation}
through the factor $e^{-\chi_{\scriptscriptstyle{\text{L}}}/\ve}$. The subscript L keeps track of our choice to write the mode as real on the subsonic side. After solving the equations through to finite order in $\ve$, we may express the correction as
\begin{equation}
    \vec{\psi}(X)\sim \vec{\psi}_{\text{in}}(X)+\sigma_{\scriptscriptstyle{\text{I}}}\vec{H}_{L}(X)+\cdots\,,
\end{equation}
where $\vec{\psi}_{\text{in}}(X)$ collects the formal inner power series \eqref{eqn:inneransatzae}, and
\begin{equation}
	\begin{aligned}
		\vec{H}_{\scriptscriptstyle{\text{L}}}(X) &=e^{-\frac{1+\ve}{2\ve}X}(w-e^{X})^{\tilde{p}}\exp\left[-\frac{wX_{\text{sp},1}}{2(e^{X}-w)}\right]\left(\vec{A}_{0}(X)+\mathcal{O}(\ve)\right)\\
        \vec{A}_{0}(X)&= \left(1,e^{X}\left(\frac{2}{1+w}-\frac{e^{X}}{w}\right),\frac{2e^{X}}{1+w}(1-e^{X})\right)^{T}\\
		\tilde{p} &= \frac{1}{2\ve}+\tilde{p}_{0}\,,\qquad \tilde{p}_{0}=\frac{w(\Lambda_{0}-2)}{2(1+w)}\,.
	\end{aligned}
\end{equation}
Our choice of normalisation is such that the leading vector has unit $y$ component and the amplitude $\sigma_{\scriptscriptstyle{\text{I}}}$ measures the nonanalytic amplitude of the regular-centre solution relative to the analytic sonic trajectory. The two trajectories therefore share the same formal inner series $\vec{\psi}_{\text{in}}(X)$.

This is the \largeD representation of the sonic Frobenius mode \eqref{eqn:sonicFrob}. In particular, the Frobenius exponent and leading coefficient vector agree with their WKB counterparts up to the order computed,
\begin{equation}
    p=\tilde{p}+\mathcal{O}(\ve)\,,\qquad \vec{r}_{\text{sp}}=\vec{A}_{0}(\log(w))+\mathcal{O}(\ve)\,,
\end{equation}
while the leading singularity corresponds to the sonic point at leading order $X_{\text{sp}}=\log(w)+\mathcal{O}(\ve)$. Matching the two representations therefore relates their amplitudes, $\sigma_{\scriptscriptstyle{\text{I}}}\propto\sigma_{\scriptscriptstyle{\text{L}}}$. Sonic analyticity consequently requires $\sigma_{\scriptscriptstyle{\text{I}}}=0$. 

For a general local trajectory, the WKB coefficient is an independent homogeneous parameter. However, after imposing the exact regular-centre boundary conditions, it is fixed as a function of the parameters $(\eta_{0};w,\ve)$. Changing $\eta_{0}$ changes the regular-centre trajectory and hence modifies its approach to the sonic point. Imposing analyticity therefore selects the values $\eta_{0}=\eta_{*}$ for which 
\begin{equation}
    \sigma_{\scriptscriptstyle{\text{I}}}(\eta_{*}\,;w,\ve)=0\,,
\end{equation}
so that the regular-centre trajectory coincides with the analytic sonic trajectory. We describe the relation of this condition to the numerical backwards-shooting construction of Paper I in Appendix \ref{app:WKBDetails}.

\begin{figure}[H]
	\centering
	\includegraphics[width=0.5\linewidth]{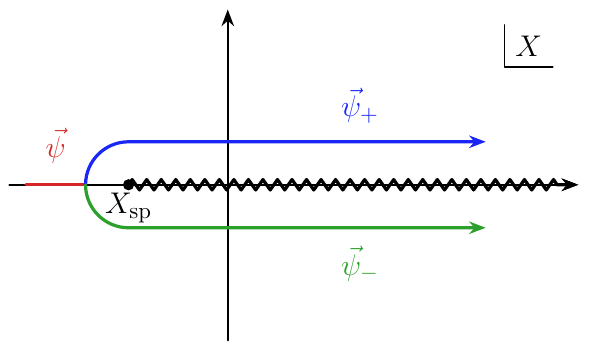}
	\caption{The upper and lower analytic continuations of the same real subsonic solution around the sonic point. The branch cut is placed along $X\geq X_{\text{sp}}$. The two paths give complex-conjugate solutions on the supersonic side.}
	\label{fig:AnalyticContInner}
\end{figure}

For noninteger $p$, a nonzero WKB amplitude produces a branch point at the sonic point. We choose its cut along the real axis, $X\geq X_{\text{sp}}$, to be consistent with the principal logarithm in the singulant whose cut begins at the leading order position $X=\log(w)$. Therefore, for a generic choice of $\eta_{0}$, for which $\sigma_{\scriptscriptstyle{\text{I}}}\neq0$, continuing the inner solution beyond the sonic point requires a choice of path around this cut. Analytically continuing the solution above and below the sonic point, as shown in Figure \ref{fig:AnalyticContInner}, gives two possibilities that are complex conjugates of one another. Denoting the upper and lower analytic continuations of the same subsonic solution by $\vec{\psi}_{\scriptscriptstyle{+}}$ and $\vec{\psi}_{\scriptscriptstyle{-}}$ respectively, we obtain on the supersonic side
\begin{equation}
    \vec{\psi}_{\pm}(X)\sim \vec{\psi}_{\text{in}}(X)+\sigma_{\scriptscriptstyle{\text{I}}}e^{\mp i\pi p}\vec{H}_{\scriptscriptstyle{\text{R}}}(X)+\cdots\,,
    \label{eqn:innerWKBcont}
\end{equation}
where $\vec{H}_{\scriptscriptstyle{\text{R}}}(X)$ is the same WKB mode written to be real on the supersonic side. We have also retained the exact continuation phase $p$ as given by the local Frobenius exponent.

Using the same prescription, we may follow both continuations into the connecting region. In the coordinate $u$, the sonic point lies at
\begin{equation}
	u_{\text{sp}}\equiv \ve e^{X_{\text{sp}}} = \ve w +\mathcal{O}(\ve^{2})\,,
\end{equation}
and therefore collapses onto $u=0$ at leading order. The chosen branch cut maps to $u\geq u_{\text{sp}}$, and so the two upper and lower continuations simply retain their labels and interpretation in this region too.

Defining $\vec{U}\equiv(Y_{1},T_{0},V_{0})^{T}$, with $\vec{U}_{\text{con}}$ denoting the formal small-$u$ series, the two analytically continued functions have the form
\begin{equation}
    \vec{U}_{\pm}(u) \sim \vec{U}_{\text{con}}(u)+\sigma_{\scriptscriptstyle{\text{C}},\pm}\vec{h}_{\scriptscriptstyle{\text{R}}}(u)+\cdots\,,
\end{equation}
where
\begin{equation}
    \begin{aligned}
        \vec{h}_{\scriptscriptstyle{\text{R}}}(u) &=e^{-\frac{\tilde{\chi}}{u}}u^{\kappa}\left(1+\mathcal{O}(u),-\frac{u}{w}+\mathcal{O}(u^{2}),-\frac{2u}{1+w}+\mathcal{O}(u^{2})\right)^{T}\\
        \tilde{\chi}&=\frac{w}{2}\,,\qquad \kappa = \frac{w\Lambda_{0}-1-3w}{2(1+w)}=\tilde{p}_{0}-\frac{1}{2}\,.
        \label{eqn:conWKB}
    \end{aligned}
\end{equation}
In the connecting region, the singulant $\tilde{\chi}$ is a constant. We take the mode $\vec{h}_{\scriptscriptstyle{\text{R}}}$ to be real for $u>0$ so that the inherited continuation phases from \eqref{eqn:innerWKBcont} are carried by the amplitudes $\sigma_{\scriptscriptstyle{\text{C}},\pm}$. 

Matching the inner and connecting WKB modes, as shown in Appendix \ref{app:WKBDetails}, fixes these amplitudes to be 
\begin{equation}
    \sigma_{\scriptscriptstyle{\text{C}},\pm} \sim \sigma_{\scriptscriptstyle{\text{I}}}e^{\mp i\pi p}\ve^{-\tilde{p}_{0}-\frac{1}{2}}\,.
    \label{eqn:coninnerWKBamps}
\end{equation}
Therefore the analyticity condition is once again equivalent to the vanishing of the connecting WKB mode through $\sigma_{\scriptscriptstyle{\text{C}},\pm}=0$. The two WKB modes describe exactly the same nonanalyticity and matching introduces no additional independent amplitude.

Finally, we may isolate the nonanalytic contribution to these solutions from the analytic pieces by taking the difference between the two possible analytic continuations. Their common analytic contribution cancels, leaving only the sonic discontinuity. In the inner region this gives
\begin{equation}
	\begin{aligned}
	    \operatorname{Disc}_{\text{sp}} \left(\vec{\psi}\right) &\equiv \vec{\psi}_{\scriptscriptstyle{+}}-\vec{\psi}_{\scriptscriptstyle{-}}\\
        &\sim-2i\sigma_{\scriptscriptstyle{\text{I}}}\sin(\pi p)\vec{H}_{\scriptscriptstyle{\text{R}}}(X)+\cdots\,,
	\end{aligned}
    \label{eqn:innerdisc}
\end{equation}
while in the connecting region,
\begin{equation}
    \begin{aligned}
        \operatorname{Disc}_{\text{sp}}\left(\vec{U}\right) &\equiv \vec{U}_{\scriptscriptstyle{+}} -\vec{U}_{\scriptscriptstyle{-}}\\
        &\sim -2i\sigma_{\scriptscriptstyle{\text{I}}}\ve^{-\tilde{p}_{0}-\frac{1}{2}}\sin(\pi p)\vec{h}_{\scriptscriptstyle{\text{R}}}(u)+\cdots\,.
    \end{aligned}
\end{equation}

The strength of the discontinuity is therefore proportional to the amplitude of the nonanalytic sector in each case. Removing this sector through $\sigma_{\scriptscriptstyle{\text{I}}}=0$ is equivalent to removing the sonic discontinuity. The WKB computation on its own cannot determine the amplitude and so in Section \ref{sec:3}, we will relate these discontinuities to the Stokes jumps extracted from the respective perturbative series. Requiring that the resummed solutions maintain the same boundary conditions will then give the selection condition for $\eta_{0}$. 

\subsection{A Geometric Interpretation} \label{sec:2.3}

These last few subsections have involved several expansions and changes of scale. It is therefore helpful at this point to bring them all together and return to the dynamical systems picture. Our aim is to understand geometrically why the inner expansion reduces the order of the equations, what the WKB mode describes, and why the connecting and outer regions emerge. The natural language for this is Geometric Singular Perturbation Theory (GSPT) \cite{Wechselberger:2020}. 

Throughout this subsection we will be explicit in distinguishing phase space coordinates from a specific trajectory. Without explicit functional dependence, $(y,T,V_{x}^{2})$ denote coordinates in phase space. With functional dependence, $\vec{\psi}(X)=(y(X),T(X),V_{x}^{2}(X))^{T}$ denotes a specific trajectory.\footnote{Each of these trajectories also depends on the parameters $(\eta_{0},w,\ve)$, but we suppress them for clarity.}

\vspace{1em}

The full autonomous differential equations \eqref{eqn:css-final}, written in the coordinate $X=2\Gamma_{F}x$, may be expressed in the form
\begin{equation}
    \ve \frac{\diff{\vec{\psi}}}{\diff{X}}=\vec{F}(\vec{\psi},\ve)\,.
    \label{eqn:fullorslow}
\end{equation}
It will be important for us to be able to resolve the \textit{fast} scale in this system and so we define $z=X/\ve$ such that the same trajectory $\vec{\Psi}(z)\equiv\vec{\psi}(\ve z)$ obeys 
\begin{equation}
    \frac{\diff{\vec{\Psi}}}{\diff{z}}=\vec{F}(\vec{\Psi},\ve)\,.
    \label{eqn:fast}
\end{equation}
For every finite $\ve>0$, these are two equivalent parametrisations of the same \textit{full system}. We refer to \eqref{eqn:fullorslow} as the \textit{slow system} and to \eqref{eqn:fast} as the \textit{fast system} due to the relative scaling of the independent variables with $\ve$. This distinction may seem arbitrary, but it becomes important in the singular limit $\ve \to0^{+}$, where the two systems retain different dominant balances and give different limiting problems. The associated fast and slow dynamics will allow us to understand the previous expansions geometrically \cite{Fenichel:1979,Wechselberger:2020}.

Setting $\ve=0$ in the fast system gives what is called the \textit{layer problem} 
\begin{equation}
	\begin{aligned}
		\frac{\diff{\vec{\Psi}_{0}}}{\diff{z}}=\vec{F}(\vec{\Psi}_{0},0)\,,
	\end{aligned}
\end{equation}
where $\vec{\Psi}_{0}(z)$ denotes the leading fast trajectory. This recovers the leading fast balance used in the outer expansion \eqref{eqn:outerequationsLO}, with the opposite orientation as the coordinates $Z$ and $z$ differ by a sign. 

Rather than solving this limiting system in general, this time we look for the equilibrium set of these differential equations. This defines what is known as the \textit{critical manifold} of the fast system (where the notion of ``critical'' here is distinct from its meaning in critical collapse). Away from the sonic surface, this is \footnote{Note that this is precisely the trivial solution set that we ignored in the outer region computation.}
\begin{equation}
    \mathcal{C}_{0} = \left\{(y,T,V_{x}^{2}):y=1,\,T>0,\,V_{x}^{2}>0,\,V_{x}^{2}\neq w\right\}\,.
\end{equation}
A trajectory starting on $\mathcal{C}_{0}$ does not move in the layer problem. Crucially, this is a statement about the limiting fast flow, rather than a statement about the solution to the full system at finite $\ve$. To understand how motion near this surface becomes possible at small, nonzero $\ve$, let us return to the inner expansion.

There, the equation for $y(X)$ determined its new coefficient algebraically at each order in $\ve$. We can repeat this calculation while keeping $T(X)$ and $V_{x}^{2}(X)$ unspecified, rather than substituting the particular inner trajectory found earlier. \footnote{At the first two nontrivial orders, these functions may be kept off-shell. Their derivatives eventually appear at third order in $\ve$, where their lower order equations of motion must be used to preserve the graph.} The result gives us the relation 
\begin{equation}
    y(X)\sim 1-2\ve+\ve^{2}\left[2+\frac{(1+w)^{2}\eta_{00}T(X)-2V_{x}^{2}(X)}{w}\right]+\cdots
\end{equation}
However, this relation does not select a particular trajectory. Instead, it determines $y$ in terms of the other two dependent variables. We can therefore read this as the perturbative description of a surface in phase space, written as a graph
\begin{equation}
    y=g(T,V_{x}^{2};\ve)\,.
\end{equation}
Along a trajectory confined to this surface, this relation becomes $y(X)=g(T(X),V_{x}^{2}(X);\ve)$, while the remaining equations determine how $T(X)$ and $V_{x}^{2}(X)$ evolve along it. As in the inner expansion, this evolution takes place on the slow timescale over intervals $\Delta X=\mathcal{O}(1)$, compared with the fast evolution over $\Delta X=\mathcal{O}(\ve)$ resolved by the layer problem. 

The inner expansion therefore gives the perturbative description of a \textit{slow manifold} in the phase space given by
\begin{equation}
    \mathcal{C}_{\ve} \equiv \left\{(y,T,V_{x}^{2}):y=g(T,V_{x}^{2};\ve),\,T>0,V_{x}^{2}>0,\, V_{x}^{2}\neq w\right\}\,.
\end{equation}
This graph is invariant under the finite-$\ve$ fast system, which requires for all trajectories within it
\begin{equation}
    \left.\frac{\diff{}}{\diff{z}}\left[y(z)-g(T(z),V_{x}^{2}(z);\ve)\right]\right\rvert_{y=g}=0\,.
\end{equation}

As before, this expansion alone cannot distinguish trajectories whose separations are beyond all algebraic orders in $\ve$. To understand the separation of such trajectories, we now study the stability of the slow manifold and consequently what the fast motion describes in relation to our previous solutions. For a general trajectory of the full system, let us define its displacement from the slow manifold as
\begin{equation}
    \delta(X)\equiv y(X)-g(T(X),V_{x}^{2}(X);\ve)\,.
\end{equation}

Using the chain rule and differentiating along the full trajectory gives
\begin{equation}
    \ve\frac{\diff{\delta}}{\diff{X}}=F_{y}-\frac{\partial g}{\partial T}F_{T}-\frac{\partial g}{\partial V_{x}^{2}}F_{V_{x}^{2}}\,,
\end{equation}
where the components of $\vec{F}=(F_{y},F_{T},F_{V_{x}^{2}})^{T}$ are evaluated along the chosen trajectory. Expanding the right hand side to linear order about the graph gives
\begin{equation}
    \begin{aligned}
        \ve\frac{\diff{\delta}}{\diff{X}} &= \lambda_{f}(T(X),V_{x}^{2}(X);\ve)\delta+\mathcal{O}(\delta^{2})\,,
    \end{aligned}
\end{equation}
where
\begin{equation}
    \lambda_{f}(T,V_{x}^{2};\ve) \equiv \left.\left(\frac{\partial F_{y}}{\partial y} -\frac{\partial g}{\partial T}\frac{\partial F_{T}}{\partial y}-\frac{\partial g}{\partial V_{x}^{2}}\frac{\partial F_{V_{x}^{2}}}{\partial y}\right)\right\rvert_{y=g}\,.
\end{equation}
Consequently, $\lambda_{f}$ measures how rapidly a small displacement from the slow manifold grows or shrinks in the fast coordinate $z$, with the corresponding rate in $X$ given by $\lambda_{f}/\ve$.

At leading order, away from the sonic surface, we find
\begin{equation}
    \lambda_{f}(T,V_{x}^{2};\ve)= \frac{w}{2(V_{x}^{2}-w)}+\mathcal{O}(\ve)\,.
\end{equation}
We can make the connection to the WKB computation explicit by taking $\delta\sim e^{-\chi/\ve}$. Evaluating this along the leading inner background trajectory gives
\begin{equation}
    \chi'(X)=\frac{w}{2(w-e^{X})}\,,
\end{equation}
which is precisely the singulant equation found during the inner WKB calculation \eqref{eqn:innersing}. The associated leading fast eigendirection also agrees with the WKB vector, $\vec{A}_{0}(X)$. The WKB sector therefore describes the fast motion of a small displacement from the slow manifold.

In the subsonic region, $V_{x}^{2}<w$, the transverse rate is negative, resulting in trajectories being attracted towards the slow manifold on the fast scale as $X$ increases. In the supersonic region, $V_{x}^{2}>w$, the rate is instead positive, resulting in trajectories being transversely repelled away from $\mathcal{C}_{\ve}$ on the fast scale. The slow manifold may therefore be split into attracting and repelling portions, denoted by
\begin{equation}
    \begin{aligned}
        \mathcal{C}_{\ve}^{\text{a}} &= \mathcal{C}_{\ve}\cap \left\{V_{x}^{2}<w\right\}\\
        \mathcal{C}_{\ve}^{\text{r}} &= \mathcal{C}_{\ve}\cap \left\{V_{x}^{2}>w\right\}\,.
    \end{aligned}
\end{equation}
The WKB mode therefore describes transverse attraction towards the slow manifold on the subsonic side, and repulsion from it on the supersonic side.

This also explains the role of the regular-centre boundary condition and the subsequent analyticity condition. For a generic choice of $\eta_{0}$, the attracting subsonic evolution brings the regular centre trajectory exponentially close to the analytic sonic trajectory. Their remaining nonanalytic separation is described by the fast WKB mode.

A real, $C^{\floor{p}}$ piecewise continuation allows an independent outgoing WKB contribution on the supersonic side too. However, the repelling nature of the slow manifold here amplifies this contribution as $X$ increases, causing the trajectory to depart significantly from the slow manifold.

When analyticity is imposed to select the values of $\eta_{0}$ for which $\sigma_{\scriptscriptstyle{\text{I}}}(\eta_{0};w,\ve)=0$, the fast WKB mode is absent from the analytic continuation on the supersonic side too. The analytic trajectory is therefore able to continue along the repelling portion of the slow manifold. For the GRHA solution, this gives a maximal-canard interpretation. It connects an attracting slow manifold to a repelling one, and continues to follow the latter despite its instability \cite{Wechselberger:2020,KrupaSzmolyan:2001}.

An analytic trajectory then follows the repelling inner slow manifold until the slow--fast separation of scales ceases to be uniform. Along the inner solution where $V_{x}^{2}\sim e^{X}$, the leading estimate for the transverse growth rate with respect to $X$ behaves at large $X$ as
\begin{equation}
    \frac{\lambda_{f}}{\ve} \sim \frac{w}{2\ve e^{X}}=\frac{w}{2u}\,.
\end{equation}
As $u=\ve e^{X}$ becomes order one, this estimate no longer gives a scale that is parametrically separated from the slow evolution. This anticipates precisely the change of balance that necessitates the connecting region.

The leading connecting equations then retain the differential evolution of $y(X)$ that was eliminated algebraically in the inner expansion, coupling it to the other variables. The connecting region therefore retains the coupled evolution that replaces the uniform slow--fast separation in the inner region when this distinction breaks down. Importantly, this transition occurs even when the nonanalytic WKB amplitude vanishes as it is caused by a changing balance of the analytic background.

Finally, for the GRHA branch, the connecting solution approaches an endpoint $u=u_{0}$ where its approximation also loses uniform validity. The outer scaling resolves this endpoint, with the fast balance becoming dominant at leading order.

The separation between the sonic point and the exterior endpoint is logarithmically large
\begin{equation}
    X_{0}-X_{\text{sp}}= \log(1/\ve)+\mathcal{O}(1)\,.
\end{equation}
The critical trajectory therefore follows the repelling inner slow manifold for a long interval in the similarity coordinate in \largeD before the connecting and fast dynamics become relevant. A nonzero WKB contribution can instead produce an earlier departure if it becomes large before the change of balance to the connecting region. The exact departure point will depend on its amplitude.

\vspace{1em}

\begin{figure}[H]
    \centering
    \includegraphics[width=0.7\linewidth]{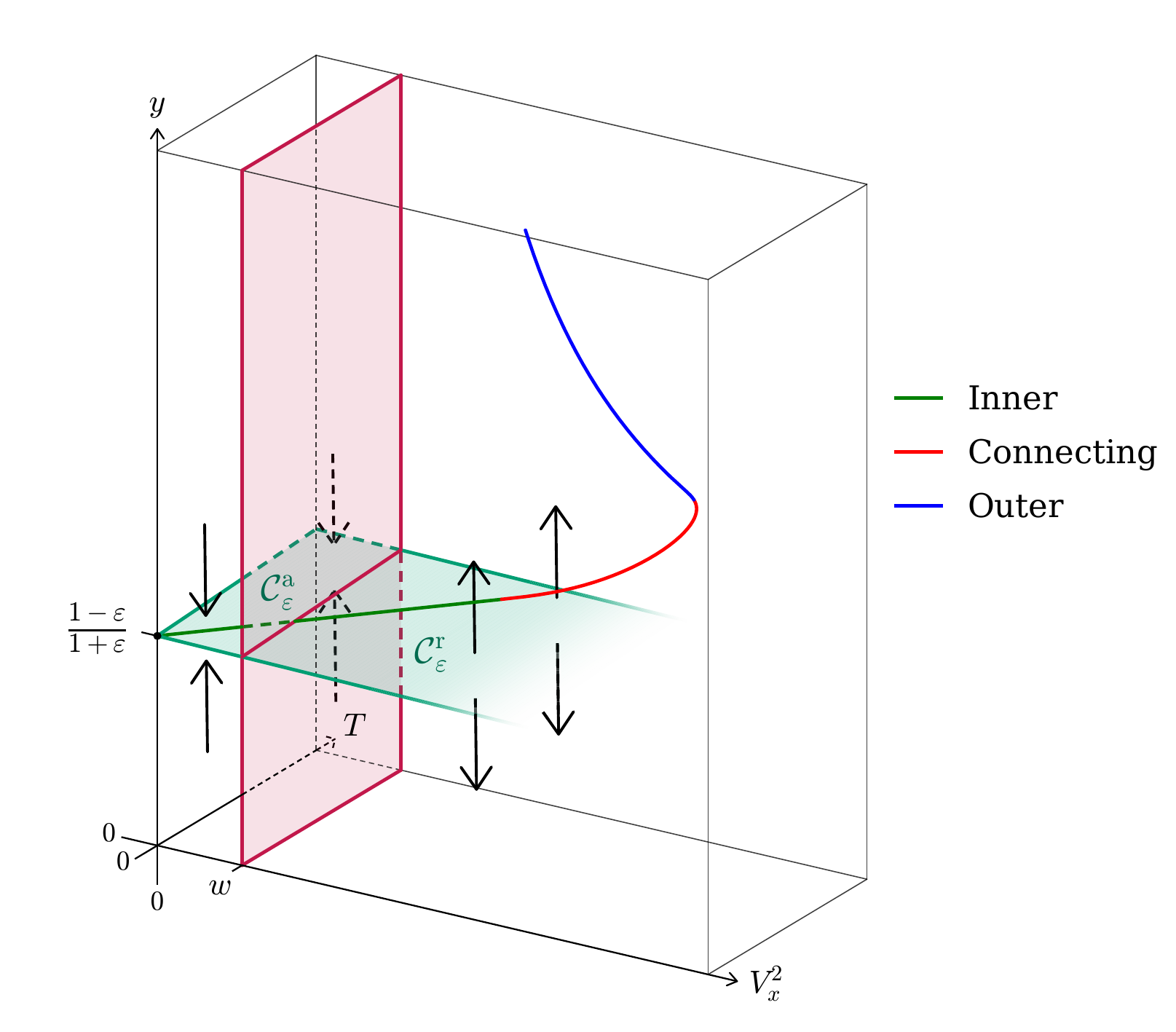}
    \caption{The attracting and repelling portions of the perturbative slow surface, together with the matched analytic GRHA trajectory. The arrows indicate transverse attraction or repulsion from this surface as $X$ increases. The inner, connecting and outer portions of the trajectory are marked in green, red and blue respectively.}
    \label{fig:slowfastgeom}
\end{figure}

\begin{figure}[H]
    \centering
    \includegraphics[width=0.8\linewidth]{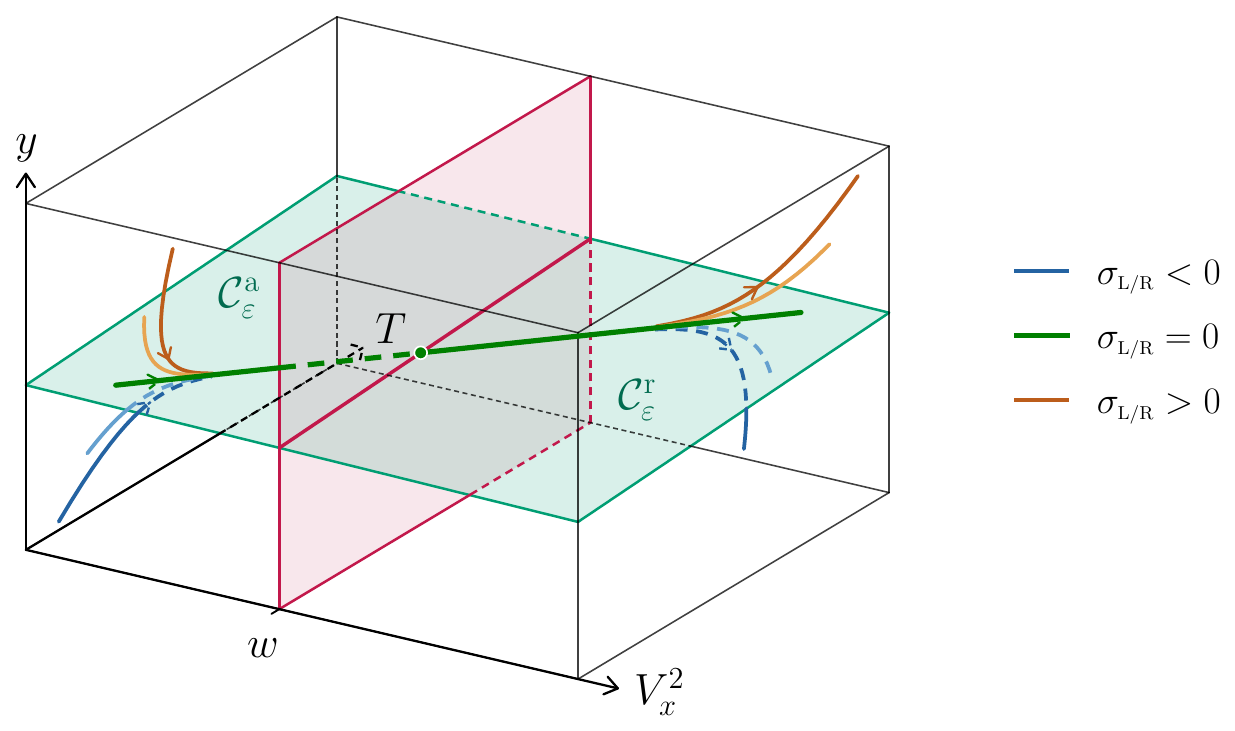}
    \caption{A phase space picture, zoomed in near the sonic point, showing nearby trajectories that differ in the amplitude of their nonanalytic WKB mode, shown relative to the perturbative slow manifold. Their transverse separation decreases on the subsonic side and increases on the supersonic side as $X$ increases. We give the $C^{\floor{p}}$ continuation through the sonic point here rather than its analytic continuation for illustrative purposes.}
    \label{fig:slowfastgeomWKBmodes}
\end{figure}

Figures \ref{fig:slowfastgeom} and \ref{fig:slowfastgeomWKBmodes} bring all of these descriptions together in a phase space diagram. The inner series describes the slow part of the regular-centre evolution, with the fast WKB sector resolving its exponentially small separation from the analytic trajectory. Imposing analyticity removes this separation between the two trajectories by setting the WKB amplitude to zero and allowing the selected analytic trajectory to pass from the attracting slow manifold to the repelling slow manifold. The absence of a WKB mode on the supersonic, repelling side ensures that the inner series continues to describe a trajectory that follows the slow manifold. The connecting region then describes the loss of the inner separation of scales that defined the slow manifold, and the outer region resolves the final fast evolution towards the asymptotically Minkowski similarity endpoint.

\newpage
\section{Eigenvalue Selection and Matching}\label{sec:3}

The previous section identified the nonanalytic WKB mode and followed it from the inner region to the connecting region. This determined its form to the order computed, allowing us to identify it with the nonanalytic Frobenius sonic mode, but left its amplitude undetermined. We saw that imposing the regular-centre boundary conditions removed the free homogeneous contribution, leaving a unique regular-centre trajectory with the sonic nonanalytic amplitude fixed by $\eta_{0}$. We must therefore choose $\eta_{0}$ to set this amplitude to zero if we are to recover an analytic solution.

Although this remaining contribution cannot be determined at any fixed algebraic order, it leaves an imprint in the late terms of the perturbative series. In this section, we extract this information and turn the requirement that this amplitude vanish into an explicit selection condition for $\eta_{0}$.

After a brief introduction to the methods, we develop the argument in the inner region, where its relation to the sonic point is most direct. However, the full inner recursions generate much more information than we need if we only want the leading order eigenvalue in $\ve$, making the practical computation cumbersome. We therefore apply the same procedure to the leading order connecting series at small $u$. Its coefficients depend only on $w$ and $\eta_{00}$, so it provides a much cleaner way to compute the leading eigenvalue.

Finally, we examine the series in the connecting region after imposing the analyticity condition. We study its convergence and use Darboux analysis to identify the endpoint $u_{0}$, fixing the remaining matching constant.

\subsection{Late-Term Behaviour of Series}\label{sec:3.1}

We now briefly explain how the late Taylor coefficients encode the position and local form of the nearest singularity. This gives the basis of the Darboux analysis used in Section \ref{sec:3.3} to find the matching constant $u_{0}$. We will then see how the Borel transform puts a factorially divergent series into the same form, allowing us to recover the exponentially small information needed to state the eigenvalue selection condition in Section \ref{sec:3.2}.

\subsubsection*{Convergent Series --- Darboux Analysis}

Consider a function that is analytic in a neighbourhood of $x=0$, with a Taylor expansion
\begin{equation}
    f(x)= \sum_{n\geq0}f_{n}x^{n}\,.
\end{equation}
Let us now further assume that this function has the form
\begin{equation}
    f(x) = g(x)+ \sigma (x_{1}-x)^{\mu}\,,\qquad x_{1}>0\,,\qquad \mu\notin \mathbb{Z}_{\geq0}\,,
\end{equation}
where $g$ is analytic in a disc about $x=0$ with radius $R>\abs{x_{1}}$. Expanding this function about $x=0$ gives the series coefficients as
\begin{equation}
    \begin{aligned}
        f_{n} &=g_{n}+\frac{\sigma x_{1}^{\mu}}{\Gamma(-\mu)}\frac{\Gamma(n-\mu)}{\Gamma(n+1)}x_{1}^{-n}
    \end{aligned}
\end{equation}
At first, it may appear difficult to separate cleanly the analytic and nonanalytic contributions. However, if we take the large-$n$ limit of this result, using the fact that $g$ is analytic on a circle of radius $x_{1}<x_{2}<R$ inside its disc of analyticity, we find
\begin{equation}
    f_{n}= \frac{\sigma x_{1}^{\mu}}{\Gamma(-\mu)}n^{-1-\mu}x_{1}^{-n}\left(1+\mathcal{O}(n^{-1})\right)+\mathcal{O}(x_{2}^{-n})\,.
    \label{eqn:DarbouxReal}
\end{equation}
In the large-$n$ limit, the contribution of $g$ to the late-term coefficients is therefore exponentially suppressed, while the singularity at $x_{1}$ and its character completely dominate them.

Hence, despite the fact that this expansion is defined locally, its coefficients contain the information about the singularities encountered when the function is analytically continued \cite{Dunne:2026Lectures}. This is precisely the Darboux mechanism: \footnote{More generally, Cauchy's coefficient formula may be used to justify this procedure when only a local behaviour of a function is known.}
\begin{center}
    \textit{The local character of the dominant singularity determines the asymptotic form of the late Taylor coefficients.}
\end{center}
Equation \eqref{eqn:DarbouxReal} contains all of the information that is required to reconstruct the dominant real singularity from the late coefficients. For example, taking the ratio of successive coefficients
\begin{equation}
    \frac{f_{n}}{f_{n-1}}= \frac{1}{x_{1}}\left(1-\frac{1+\mu}{n}+\mathcal{O}(n^{-2})\right)\,,
    \label{eqn:Darbouxratio}
\end{equation}
allows us to extract the singularity location and its local exponent. The amplitude, $\sigma$, may then be approximated by inverting \eqref{eqn:DarbouxReal} \footnote{Including subleading corrections improves the rate of convergence.}
\begin{equation}
    \sigma_{n} \equiv \Gamma(-\mu)n^{1+\mu}x_{1}^{n-\mu}f_{n}\,,\qquad \lim_{n\to\infty}\sigma_{n}=\sigma\,.
    \label{eqn:Darbouxampapprox}
\end{equation}

\subsubsection*{Factorially Divergent Series --- Resurgence}

Now let us turn our attention to series that do not converge because their coefficients diverge factorially. We may express such a series formally as
\begin{equation}
    f(s)\sim \sum_{n\geq0} f_{n}s^{n}\,, \qquad \text{as}\qquad s\to0^{+}\,.
\end{equation}
When $s$ is a separate small parameter, and the coefficients retain dependence on the differential variable, $f_{n}=f_{n}(x)$, this is the setting of \textit{parametric resurgence}. This changes some of the mechanics of the problem, but the majority of the Borel--Laplace argument below applies at fixed $x$ in the same way. We therefore keep this dependence implicit for most of the discussion unless otherwise necessary.

For a single factorial contribution, a standard ansatz for the late-order behaviour of the coefficients is the \textit{factorial-over-power} ansatz \cite{Dorigoni:2014hea,Dunne:2026Lectures}
\begin{equation}
    f_{n}= \mathcal{C}\frac{\Gamma(n-\beta)}{A^{n-\beta}}\left(1+\mathcal{O}(n^{-1})\right)\,,
\end{equation}
where in the parametric case, $A=A(x)$ and $\mathcal{C}=\mathcal{C}(x)$, while $\beta$ is taken to be independent of $x$. 

This factorial growth means that the standard Darboux analysis of the previous subsection must be modified in order to extract the same type of information. This is actually simpler than it first may seem as if we divide out the factorial growth using the Borel transform,
\begin{equation}
    \widehat{f}(\zeta)\equiv \sum_{n\geq0}\frac{f_{n}}{\Gamma(n+1)}\zeta^{n}\,,    
    \label{eqn:BorelTransform}
\end{equation}
we are left with a series that now has a finite radius of convergence, with coefficients that behave as
\begin{equation}
    \widehat{f}_{n}\equiv\frac{f_{n}}{\Gamma(n+1)}= \mathcal{C}A^{\beta}n^{-1-\beta}A^{-n}\left(1+\mathcal{O}(n^{-1})\right)\,.
\end{equation}
This is precisely the coefficient structure that we observed previously in \eqref{eqn:DarbouxReal}, suggesting that in the complex plane of this new variable $\zeta$, referred to as the \textit{Borel plane}, there is an algebraic singularity at $\zeta=A$, with exponent $\beta$ that we assume throughout to be noninteger
\begin{equation}
    \widehat{f}_{\text{sing}}(\zeta)\sim \mathcal{C}\,\Gamma(-\beta)(A-\zeta)^{\beta}+\cdots\,.
\end{equation}

We may therefore extract its location, exponent and strength from the late coefficients in exactly the same way as before. Since 
\begin{equation}
    \frac{\widehat{f}_{n}}{\widehat{f}_{n-1}}=\frac{f_{n}}{nf_{n-1}}\,,
\end{equation}
we may work directly with the original coefficients. Taking their ratio gives the location of the singularity and the exponent
\begin{equation}
    \frac{f_{n}}{f_{n-1}}= \frac{n}{A}-\frac{1+\beta}{A}+\mathcal{O}(n^{-1})\,,
    \label{eqn:Borelratio}
\end{equation}
This time, however, the factorial growth of these coefficients actually allows us to derive the large-order form of this ratio analytically from the recursion relations that define them \footnote{The same is not true for the previous situation where the coefficients grew geometrically rather than factorially as the fixed index shifts are not suppressed by powers of $n$. Crucially, this means that the convolutions do not truncate in that case, and the location of the singularity, $x_{1}$ remains dependent on the whole tower of coefficients.}. There are three useful observations for identifying the large-$n$ behaviour of the recursions:
\begin{itemize}
    \item Negatively shifted indices are suppressed by the corresponding power of $n$
    \begin{equation}
        \frac{f_{n-k}}{f_{n}}\sim \frac{A^{k}}{n^{k}}\,.
    \end{equation}
    \item Convolutions are dominated by their endpoints
    \begin{equation}
        \begin{aligned}
            \frac{1}{f_{n}}\sum_{k=0}^{n}f_{k}f_{n-k} &\sim \frac{1}{f_{n}}\left(2f_{0}f_{n}+2f_{1}f_{n-1}+\cdots\right)\\
            &= 2f_{0}+\mathcal{O}(n^{-1})\,.
        \end{aligned}
    \end{equation}
    \item In the parametric case, derivatives supply an additional power of $n$
    \begin{equation}
        \frac{f'_{n-k}}{f_{n}}= -A'A^{k-1}n^{1-k}\left(1+\mathcal{O}(n^{-1})\right)\,.
    \end{equation}
\end{itemize}

Note that despite this, the large-order balance still does not fix the overall normalisation of $\mathcal{C}$. In the parametric case, it can determine its dependence on $x$, but will leave a multiplicative constant undetermined. We must therefore still estimate it through the equivalent of \eqref{eqn:Darbouxampapprox}
\begin{equation}
    \mathcal{C}_{n}\equiv \frac{A^{n-\beta}}{\Gamma(n-\beta)}f_{n}\,,\qquad \lim_{n\to\infty}\mathcal{C}_{n}= \mathcal{C}\,.
    \label{eqn:AmplitdueApproxBorel}
\end{equation}

This is all well and good, but in the end we care about the behaviour of the original function $f$, not the Borel transform $\widehat{f}$. The remaining step is therefore to understand what this Borel singularity means for the original solution.

To do this, we must reintroduce the $n!$ in a controlled way. Defining the directional Laplace integral
\begin{equation}
    \mathcal{L}^{\theta}\big[\widehat{f}\,\big](s)\equiv \frac{1}{s}\int_{0}^{e^{i\theta}\infty}e^{-\frac{\zeta}{s}}\widehat{f}(\zeta)\diff{\zeta}\,,
\end{equation}
achieves this, as term by term it sends $\zeta^{n}/n!$ back to $s^{n}$, undoing the Borel transformation. The direction $\theta$ is chosen so that the exponential decays along the contour. For real $s>0$, as in our problem, the natural choice is $\theta=0$.

However, there is a clear issue when performing this integration if $A>0$, as the singularity of $\widehat{f}$ lies on the integration contour. In this case, the resummation becomes ambiguous. Passing above or below the singularity defines two different sectorial sums of the same formal series. These are referred to as two different \textit{lateral sums} \cite{Dorigoni:2014hea,Dunne:2026Lectures}, denoted by $\pm$
\begin{equation}
    \mathcal{L}^{\pm}\big[\widehat{f}\,\big](s) \equiv \lim_{\delta\to0^{+}}\frac{1}{s}\int^{(1\pm i\delta)\infty}_{0}e^{-\frac{\zeta}{s}}\widehat{f}(\zeta)\diff{\zeta}\,.
\end{equation}

\begin{figure}
    \centering
    \includegraphics[width=0.9\linewidth]{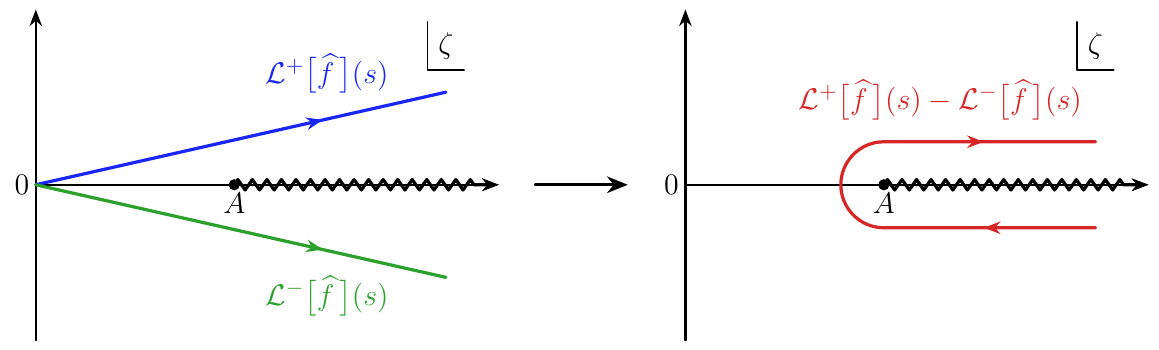}
    \caption{The upper and lower lateral Laplace contours avoid the Borel singularity at $\zeta=A$. Their difference can be deformed into a contour around the cut.}
    \label{fig:BorelCut}
\end{figure}

Individually, each lateral sum contains contributions from both the analytic pieces of $\widehat{f}$ and the nonanalytic pieces. However, by taking their difference the contributions from the singularities between the two contours may be isolated. For the leading contribution at $A$, the contours can be deformed into the upper and lower sides of its cut. Their common portions before $A$ cancel and terms regular across the cut give no discontinuity. This gives one contour around the cut, as shown in Figure \ref{fig:BorelCut}, isolating the contribution of the Borel singularity
\begin{equation}
    \begin{aligned}
        \operatorname{Disc}_{\scriptscriptstyle{\text{B}}}f &\equiv\mathcal{L}^{+}\big[\widehat{f}\,\big](s)-\mathcal{L}^{-}\big[\widehat{f}\,\big](s)\\
        &\sim \lim_{\delta\to0^{+}}\frac{1}{s}\int_{A}^{\infty}e^{-\frac{t}{s}}\left[\widehat{f}(t+i\delta)-\widehat{f}(t-i\delta)\right]\diff{t}\\
        &\sim- 2i\mathcal{C}\,\Gamma(-\beta)\sin(\pi\beta)e^{-\frac{A}{s}}\frac{1}{s}\int_{0}^{\infty}r^{\beta}e^{-\frac{r}{s}}\diff{r}\\
        &\sim 2\pi i \mathcal{C}s^{\beta}e^{-\frac{A}{s}}\,.
    \end{aligned}
\end{equation}
Here we have first shifted the variable so that the branch cut lies off the real axis, $\zeta=t\pm i\delta$, before changing variables to shift the singularity to the centre with $A-(t\pm i\delta)=re^{\mp i\pi}$. Then the final line follows using the reflection identity for the Gamma function.

The difference between the two lateral sums is the \textit{Stokes jump}, with leading amplitude given by $2\pi i \mathcal{C}$. For $A\in\mathbb{R}, A>0$, the associated Stokes ray in the $s$ plane is given by $\arg(s)=0$, while the cut in the Borel plane is chosen along $\zeta\geq A$.

The important point, however, is that this Stokes jump is detecting an exponentially small discontinuity for the full resummed function, with precisely the right structure needed for comparison with the WKB modes seen in the previous section. With this intuition, it is reasonable to expect that setting $\mathcal{C}=0$ removes both the leading Stokes jump and the nonanalyticity associated with the sonic point that generates the discontinuity of the full function.

The next step is to identify the two lateral resummations with the corresponding analytic continuations of the regular-centre solution. Once this connection is established, the vanishing of the Stokes jump will give the sonic analyticity condition and hence through \eqref{eqn:AmplitdueApproxBorel} the eigenvalue selection condition. This is the precise sense in which we will see that ``forbidding a Stokes jump'' will select the analytic solutions.

\subsection{Determining The Eigenvalue}\label{sec:3.2}

We now apply the resurgent procedure just described to the inner and connecting expansions in order to derive and justify the eigenvalue selection condition.

\subsubsection*{The Inner Region}

If we look at the series generated by the recursions in Appendix \ref{app:InnerRecursions}, the differentiated coefficients can supply an additional factor of $n$ at each step. This is a strong suggestion that, without specific cancellation, the series they describe are factorially divergent. Furthermore, we know that the coefficients depend on the inner variable $X$, allowing us to make the late-order ansatz \footnote{Here, we assume that the expansion of $\eta_{0}$ introduces no competing leading factorial contribution. Our numerical checks have indicated that this is true.}
\begin{equation}
    \vec{f}_{n}(X)\sim\mathcal{C}_{\scriptscriptstyle{\text{I}}}\vec{\Phi}(X)\frac{\Gamma(n-\beta_{\scriptscriptstyle{\text{I}}})}{A_{\scriptscriptstyle{\text{I}}}(X)^{n-\beta_{\scriptscriptstyle{\text{I}}}}}\left(1+\mathcal{O}(n^{-1})\right)\,,
\end{equation}
where
\begin{equation}
    \vec{f}_{n}(X)\equiv \begin{pmatrix}
        y_{n}(X)\\
        e^{X}t_{n}(X)\\
        e^{X}v_{n}(X)
    \end{pmatrix}\,,\qquad \vec{\Phi}(X)\equiv \mathcal{P}(X)\begin{pmatrix}
        1\\
        \Phi_{t}(X)\\
        \Phi_{v}(X)
    \end{pmatrix}\,.
    \label{eqn:definitioninnerBorel}
\end{equation}
Here, $\mathcal{P}(X)$ is the common scalar amplitude, while $\Phi_{t}(X)$ and $\Phi_{v}(X)$ are the relative amplitudes. The explicit factors of $e^{X}$ ensure that the coefficients are in the same variables that we used in the WKB analysis. We have also separated the $X$-independent large-order coefficient $\mathcal{C}_{\scriptscriptstyle{\text{I}}}$ from $\vec{\Phi}(X)$.

Using the rules given in Section \ref{sec:3.1}, the $y$-recursion at leading order in $n$, after substituting this ansatz, gives
\begin{equation}
    A_{\scriptscriptstyle{\text{I}}}'=-\frac{w}{2(e^{X}-w)}\,,
\end{equation}
which is precisely the WKB singulant equation \eqref{eqn:innersing}. The other two recursions determine the relative amplitudes
\begin{equation}
    \Phi_{t}=e^{X}\left(\frac{2}{1+w}-\frac{e^{X}}{w}\right)\,,\qquad \Phi_{v}=\frac{2e^{X}}{1+w}\left(1-e^{X}\right)\,,
\end{equation}
which may also be identified with $\vec{A}_{0}$ from the inner WKB calculation in Section \ref{sec:2.2} respectively.

Finally, the transport equation may be derived at the next order to give 
\begin{equation}
    \frac{\mathcal{P}'}{\mathcal{P}}=-\frac{1}{2}+\frac{\tilde{p}_{0}e^{X}}{e^{X}-w}+\frac{wX_{\text{sp},1}e^{X}}{2(e^{X}-w)^{2}}\,,
\end{equation}
which once again matches the WKB computation. Choosing the functions to be real to the right of the sonic point, and using the same normalisation as the WKB matching, we can therefore identify
\begin{equation}
    \begin{aligned}
        A_{\scriptscriptstyle{\text{I}}}(X) &=\chi_{\scriptscriptstyle{\text{R}}}(X)=-\frac{1}{2}\log(1-we^{-X})\\ 
        \mathcal{P}(X) &=\phi_{\scriptscriptstyle{\text{R}}}(X)= e^{-\frac{X}{2}}(e^{X}-w)^{\tilde{p}_{0}} \exp\left[-\frac{wX_{\text{sp},1}}{2(e^{X}-w)}\right]\\ 
        \vec{\Phi}(X) &=\phi_{\scriptscriptstyle{\text{R}}}(X)\vec{A}_{0}(X)\,.
    \end{aligned}
\end{equation}
This leaves the shift $\beta_{\scriptscriptstyle{\text{I}}}$ undetermined, but its value is not needed for the selection condition that we present below.

Applying the Borel transform \eqref{eqn:BorelTransform} to the inner series gives 
\begin{equation}
    \begin{aligned}
        \vec{f}(X;\ve) &\sim \sum_{n\geq1}\ve^{n}\vec{f}_{n}(X)\\
        \widehat{\vec{f}}(X,\zeta) &\equiv \sum_{n\geq1}\frac{\vec{f}_{n}(X)}{\Gamma(n+1)}\zeta^{n}\,.
    \end{aligned}
\end{equation}
The corresponding singular part of the Borel transform to leading order is
\begin{equation}
    \widehat{\vec{f}}_{\text{sing}}(X,\zeta)\sim \mathcal{C}_{\scriptscriptstyle{\text{I}}}\vec{\Phi}(X)\Gamma(-\beta_{\scriptscriptstyle{\text{I}}})(\chi_{\scriptscriptstyle{\text{R}}}(X)-\zeta)^{\beta_{\scriptscriptstyle{I}}}+\cdots\,.
\end{equation}
This singularity at $\zeta=\chi_{\scriptscriptstyle{\text{R}}}(X)$ therefore moves with $X$, as expected in parametric resurgence. We hold $X$ fixed in the next discussion.

Going through the Laplace transform procedure gives
\begin{equation}
    \operatorname{Disc}_{\text{B}}(\vec{f}(X;\ve)) \sim 2\pi i \mathcal{C}_{\scriptscriptstyle{\text{I}}} \ve^{\beta_{\scriptscriptstyle{\text{I}}}} \vec{H}_{\scriptscriptstyle{R}}(X)\,,
\end{equation}
which has precisely the same WKB mode as the sonic discontinuity found in \eqref{eqn:innerdisc}. 

In order to further relate their amplitudes, we assume that the inner expansion admits a Borel--Laplace resummation prescription that preserves the exact regular-centre boundary conditions on the subsonic side. Uniqueness then identifies this resummed object with the regular-centre solution. 

The two lateral sums are then obtained by continuing this same resummed regular-centre solution above and below the sonic point. After restoring the explicitly separated terms when $\vec{f}$ was defined in \eqref{eqn:definitioninnerBorel}, the lateral sums $\mathcal{L}^{\pm}\big[\vec{\widehat{f}}\,\big](X;\ve)$ correspond to the upper and lower sonic analytic continuations $\vec{\psi}_{\scriptscriptstyle{\text{R}},\pm}$ respectively. The two calculations therefore determine the same discontinuity at the order computed. Comparing their amplitudes gives
\begin{equation}
    \sigma_{\scriptscriptstyle{I}}\sim -\frac{\pi\ve^{\beta_{\scriptscriptstyle{\text{I}}}}}{\sin(\pi p)}\mathcal{C}_{\scriptscriptstyle{\text{I}}}\,,
\end{equation}
where $p$ is the exact Frobenius exponent.

With this identification, the analyticity condition therefore becomes that there is no Stokes jump associated with this sonic sector, $\mathcal{C}_{\scriptscriptstyle{\text{I}}}=0$. We can estimate this condition from the late-order coefficient approximants \eqref{eqn:AmplitdueApproxBorel},
\begin{equation}
    \begin{aligned}
        \mathcal{C}^{(y)}_{\scriptscriptstyle{\text{I}},n}(X) &\equiv \frac{\chi_{\scriptscriptstyle{\text{R}}}(X)^{n-\beta_{\scriptscriptstyle{\text{I}}}}}{\Gamma(n-\beta_{\scriptscriptstyle{\text{I}}})\phi_{\scriptscriptstyle{R}}(X)}y_{n}(X)\\
        \mathcal{C}^{(t)}_{\scriptscriptstyle{\text{I}},n}(X) &\equiv \frac{\chi_{\scriptscriptstyle{\text{R}}}(X)^{n-\beta_{\scriptscriptstyle{\text{I}}}}}{\Gamma(n-\beta_{\scriptscriptstyle{\text{I}}})\phi_{\scriptscriptstyle{R}}(X)A_{T,0}(X)}e^{X}t_{n}(X)\\
        \mathcal{C}^{(v)}_{\scriptscriptstyle{\text{I}},n}(X) &\equiv \frac{\chi_{\scriptscriptstyle{\text{R}}}(X)^{n-\beta_{\scriptscriptstyle{\text{I}}}}}{\Gamma(n-\beta_{\scriptscriptstyle{\text{I}}})\phi_{\scriptscriptstyle{R}}(X)A_{V,0}(X)}e^{X}v_{n}(X)
    \end{aligned}
    \label{eqn:inneramparrox}
\end{equation}
The approximation may be made from any of the three series. Where the sonic contribution to this factorial growth dominates, the estimates should all approach the same $X$-independent coefficient as $n$ increases. Any differences at finite order are expected due to the $1/n$ corrections that we have omitted here. Including them would improve the rate of convergence.

We want to find the values of $\eta_{0}$ for which
\begin{equation}
    \lim_{n\to\infty} \mathcal{C}_{\scriptscriptstyle{\text{I}},n}=0\,.
\end{equation}
Clearly this does not require every finite-order approximant to vanish. However, at a chosen large order, $n$, we can use a zero of one of these approximants to estimate this limiting condition. Taking the $y$ component for example, we impose
\begin{equation}
    \mathcal{C}^{(y)}_{\scriptscriptstyle{\text{I}},n}=0\,.
    \label{eqn:finiteorderselectioninner}
\end{equation}
Note that the candidate eigenvalue computed at order $n$, $\eta_{0}^{(n)}$, generally changes as $n$ increases. The condition therefore does not factorise into a simple product of roots that remain invariant with $n$.

With the singulant $\chi_{\scriptscriptstyle{\text{R}}}$ and amplitude $\phi_{\scriptscriptstyle{\text{R}}}(X)$ finite and non-vanishing, we approximate this condition \eqref{eqn:finiteorderselectioninner} at finite order by imposing $y_{n}(X)=0$. Given the structure that we observed for the inner series coefficients in \eqref{eqn:InnerForm}, we know that the coefficients take the schematic form
\begin{equation}
    y_{n}(X) \sim \mathcal{A}_{n}(X)\left[e^{(n-1)X}q_{n,n-1}(w,\eta_{00})+e^{(n-2)X}q_{n,n-2}(w,\eta_{00},\eta_{01})+\cdots\right]\,,
\end{equation}
where we used the notation for the $q$'s following the expansion written in \eqref{eqn:InnerForm}. Requiring this polynomial to vanish identically, and using the linear independence of the exponentials since the condition must hold for all $X$, gives the separate conditions
\begin{equation}
    \begin{aligned}
        q_{n,n-1}(w,\eta_{00}) &=0\\
        q_{n,n-2}(w,\eta_{00},\eta_{01})&=0\\
        q_{n,n-3}(w,\eta_{00},\eta_{01},\eta_{02})&=0\\
        \vdots
    \end{aligned}
\end{equation}
Therefore, one imposes the condition on the highest exponential first to estimate $\eta_{00}$, before using the next to estimate $\eta_{01}$ and so on.

For a generic $w$, the coefficient $q_{n,n-1}$ is a polynomial of degree $n-1$ in $\eta_{00}$, while the coefficients $q_{n,n-1-j}$ for $j\geq1$ are linear in $\eta_{0j}$. The leading eigenvalue calculation therefore reduces to finding roots of these polynomials and following them as $n$ increases, while the subleading coefficients can then be determined successively in a simpler way once a specific branch has been specified by a choice of $\eta_{00}$.

Convergence is of course not guaranteed for every root of $q_{n,n-1}$. We therefore follow the stable branches as $n$ increases, looking for
\begin{equation}
    \eta_{00}^{(n)}\to\eta_{*,0}\ \qquad \text{as} \qquad n\to \infty\,,
\end{equation}
where $\eta_{*}(w,\ve)$ is the selected eigenvalue for analytic crossing, with expansion
\begin{equation}
    \eta_{*}(w,\ve) \sim \eta_{*,0}(w)+ \ve\eta_{*,1}(w)+\cdots\,.
\end{equation}

However, if all we want is the leading order eigenvalue, $\eta_{00}$, this procedure is cumbersome as using the full inner recursions at each step also generates the subleading diagonals. For this reason, a much more efficient method can be constructed using the connecting series, which computes the leading diagonal directly, as we do now.

\subsubsection*{The Connecting Region}

We now repeat the resurgence calculation, but for the small-$u$ series solution that we found for the leading order connecting region. The recursions explicitly contain a factor of $n$ in their numerator \eqref{eqn:connectingrecursions} suggesting factorial growth once again. This time, however, the coefficients depend only on $w$ and $\eta_{00}$, rather than also the differential variable. Substituting a factorial-over-power ansatz into these recursions gives the coefficient ratios
\begin{equation}
    \begin{aligned}
        \frac{a_{n}}{a_{n-1}}\sim \frac{n}{\tilde{\chi}}-\frac{\kappa+1}{\tilde{\chi}}\,,\qquad 
        \frac{b_{n}}{a_{n}}\sim -\frac{1}{2n}\,,\qquad \frac{d_{n}}{a_{n}}\sim -\frac{w}{(1+w)n}\,,
    \end{aligned}
    \label{eqn:connectinggrowthfac}
\end{equation}
with
\begin{equation}
    \tilde{\chi}=\frac{w}{2}\,,\qquad \kappa=\frac{w\Lambda_{0}-1-3w}{2(1+w)}\,,
\end{equation}
exactly as in the WKB connecting calculation \eqref{eqn:conWKB}. The relative factor of $1/n$ in the last two ratios shifts the factorial by one order, corresponding directly to the extra factor of $u$ in those WKB components. The resulting late-order terms take the asymptotic form
\begin{equation}
    \begin{aligned}
        a_{n}= \mathcal{C}_{\scriptscriptstyle{\text{C}}} \frac{\Gamma(n-\kappa)}{\tilde{\chi}^{n-\kappa}}&\left(1+\mathcal{O}(n^{-1})\right)\,,\qquad  b_{n}= -\frac{\mathcal{C}_{\scriptscriptstyle{\text{C}}}}{w} \frac{\Gamma(n-\kappa-1)}{\tilde{\chi}^{n-\kappa-1}}\left(1+\mathcal{O}(n^{-1})\right)\,,\\
        d_{n}&= -\frac{2\mathcal{C}_{\scriptscriptstyle{\text{C}}}}{1+w} \frac{\Gamma(n-\kappa-1)}{\tilde{\chi}^{n-\kappa-1}}\left(1+\mathcal{O}(n^{-1})\right)\,,
    \end{aligned}
    \label{eqn:conlateans}
\end{equation}
where $\mathcal{C}_{\scriptscriptstyle{\text{C}}}=\mathcal{C}_{\scriptscriptstyle{\text{C}}}(w,\eta_{00})$ is the connecting large-order coefficient.

Applying the Borel transform to $Y_{1}$, 
\begin{equation}
    \widehat{Y}_{1}(\zeta) \equiv \sum_{n\geq1}\frac{a_{n}}{\Gamma(n+1)}\zeta^{n}\,,
\end{equation}
then allows us to read off the leading singularity in the Borel plane
\begin{equation}
    \widehat{Y}_{1,\text{sing}}(\zeta) \sim \mathcal{C}_{\scriptscriptstyle{\text{C}}}\Gamma(-\kappa)(\tilde{\chi}-\zeta)^{\kappa}+\cdots\,,
\end{equation}
with corresponding expressions for the other two variables. Unlike in the inner calculation, the Borel singularity is now at a fixed point, $\zeta=\tilde{\chi}$. 

Going through the Laplace transform procedure once again produces a Stokes jump
\begin{equation}
    \operatorname{Disc}_{\text{B}}\begin{pmatrix}
        Y_{1}\\
        T_{0}\\
        V_{0}
    \end{pmatrix}
    \sim 2\pi i \mathcal{C}_{\scriptscriptstyle{\text{C}}}h_{\scriptscriptstyle{\text{R}}}(u) \begin{pmatrix}
        1\\
        -\frac{u}{w}+\mathcal{O}(u^{2})\\
        -\frac{2u}{1+w}+\mathcal{O}(u^{2})
    \end{pmatrix}\,,
\end{equation}
where
\begin{equation}
    h_{\scriptscriptstyle{\text{R}}}(u)=e^{-\frac{\tilde{\chi}}{u}}u^{\kappa}(1+\mathcal{O}(u))\,.
\end{equation}
Hence, this once again recovers the connecting WKB mode and its direction.

Using the same regular-centre prescription for the Borel--Laplace resummation, we can identify the two lateral sums with the two matched WKB analytic continuations. In the same way as before, this then identifies the Stokes jump with the connecting WKB discontinuity. Equating their amplitudes, with $\sigma_{\scriptscriptstyle{\text{C}},\pm}=e^{\mp i\pi p}\sigma_{\scriptscriptstyle{\text{C}}}$, gives
\begin{equation}
    \sigma_{\scriptscriptstyle{\text{C}}}\sim -\frac{\pi}{\sin(\pi p)}\mathcal{C}_{\scriptscriptstyle{\text{C}}}\,.
\end{equation}
Using the inner--connecting amplitude relation \eqref{eqn:coninnerWKBamps}, we then find
\begin{equation}
    \sigma_{\scriptscriptstyle{\text{I}}} \sim\ve^{\tilde{p}_{0}+\frac{1}{2}}\sigma_{\scriptscriptstyle{\text{C}}} \sim -\frac{\pi\ve^{\tilde{p}_{0}+\frac{1}{2}}}{\sin(\pi p)}\mathcal{C}_{\scriptscriptstyle{\text{C}}}\,.
\end{equation}
Setting $\mathcal{C}_{\scriptscriptstyle{\text{C}}}=0$ therefore gives the analyticity condition at this computed order in the connecting region.

Using \eqref{eqn:AmplitdueApproxBorel}, we form approximants of this large-order coefficient from $a_{n}$, for example
\begin{equation}
    \mathcal{C}_{\scriptscriptstyle{\text{C}},n}\equiv \frac{\tilde{\chi}^{n-\kappa}}{\Gamma(n-\kappa)}a_{n}\,, \qquad \lim_{n\to\infty}\mathcal{C}_{\scriptscriptstyle{\text{C}},n}=\mathcal{C}_{\scriptscriptstyle{\text{C}}}\,.
\end{equation}
At a chosen large order $n$, we may estimate the vanishing of this coefficient by setting $a_{n}(w,\eta_{00})=0$ using precisely the same logic as in the inner region. For a generic $w$, $a_{n}$ is a polynomial of degree $n$ in $\eta_{00}$. In fact, $a_{n}=q_{n+1,n}$, and so this computes the leading exponential diagonal of the inner series directly, as expected from the way the connecting series resums the exponentials. This is why this region is much more efficient for computing the leading order eigenvalue. 

\subsubsection*{The Leading Order Result}

We now compute the connecting recursions to a high order and study how the roots change as the truncation order $n$ is increased. We once again note that not all of these roots will be stable, but those whose positions stabilise give candidate values for the leading eigenvalues $\eta_{*,0}$ of solutions that are analytic at the sonic point. The result of this procedure is \textit{much} richer than what is needed for the GRHA construction alone and so there are many exciting things that can be discussed. For now, however, we will focus on what is needed for the critical branch. A few of our more detailed observations about the root structure may be found in Appendix \ref{app:RootDetails}.

\begin{figure}[H]
	\centering
	\includegraphics[width=\linewidth]{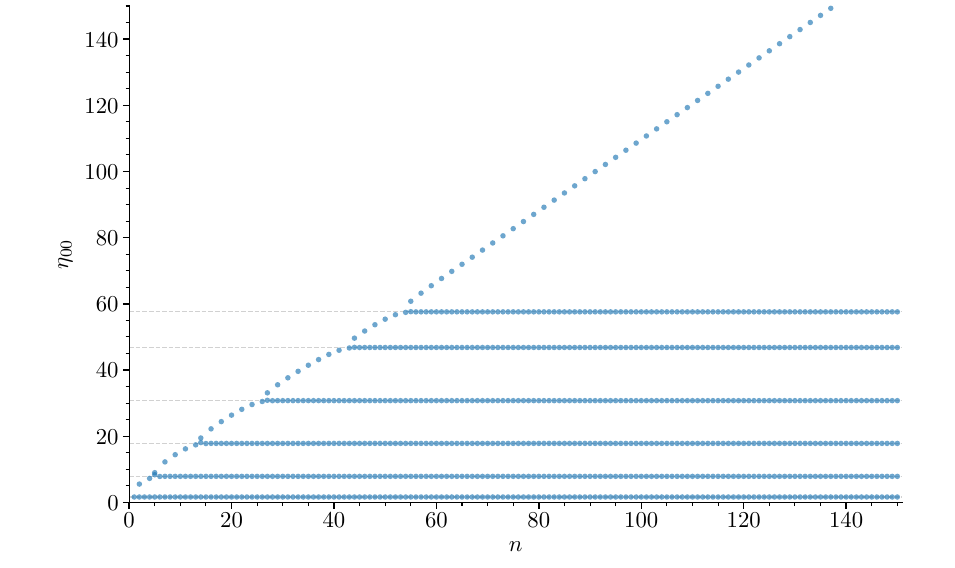}
	\caption{The real positive roots of $a_{n}(w,\eta_{00})=0$ as the truncation order $n$ increases, for $w=0.1$.}
	\label{fig:RealRootsPlot1}
\end{figure}

\begin{figure}[H]
	\centering
	\includegraphics[width=\linewidth]{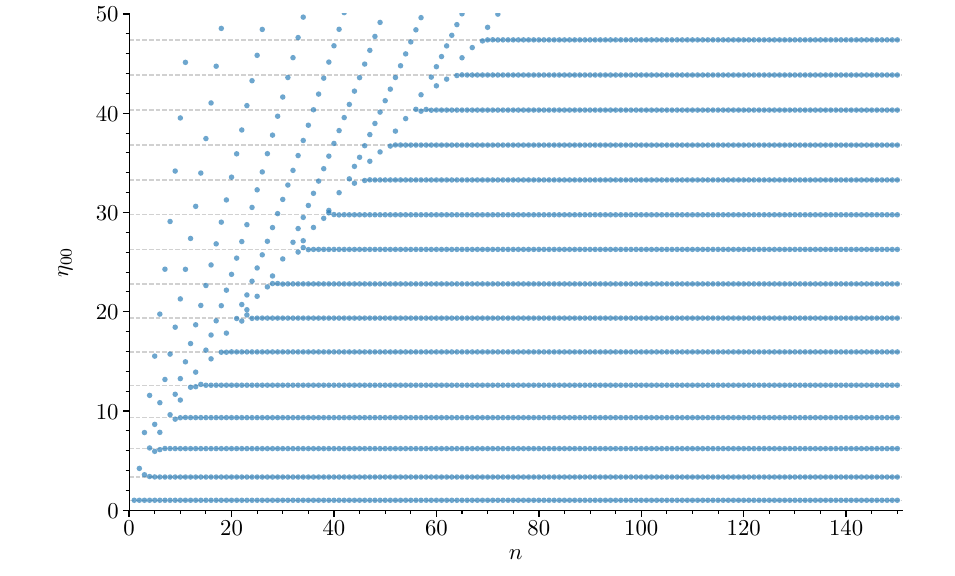}
	\caption{The real positive roots of $a_{n}(w,\eta_{00})=0$ as the truncation order $n$ increases, for $w=0.4$.}
	\label{fig:RealRootsPlot2}
\end{figure}

We generated the coefficients of the connecting region symbolically through to $n=250$ using the recursions \eqref{eqn:connectingrecursions}. This then enabled us to substitute any chosen value of $w$ and compute the roots of the resulting polynomials numerically to an arbitrary precision. Two examples of the result of this procedure are shown in Figures \ref{fig:RealRootsPlot1} and \ref{fig:RealRootsPlot2} for $w=0.1$ and $w=0.4$ respectively.

The number of stable roots that are found increases as $w$ is increased, but there are two roots that remain even at the smallest $w$. The first of these is the lowest root, and it is present right from the beginning at $n=1$. It does not move as the truncation order increases. It can be identified as the leading term of the exact FLRW shooting parameter
\begin{equation}
	\eta^{\scriptscriptstyle{\text{FLRW}}}_{*}=\frac{2}{(1+w)^{2}(1+\ve)}= \frac{2}{(1+w)^{2}}\left(1-\ve+\mathcal{O}(\ve^{2})\right)\,.
\end{equation}
This is simply the root associated with the factor $\Lambda_{0}$ that multiplies every $a_{n}$ for $n\geq1$. Therefore setting $\Lambda_{0}=0$ forces all the nonconstant connecting coefficients to vanish, giving $Y_{1}=0$, $T_{0}=V_{0}=1$, as expected for the leading FLRW solution expanded in $\ve$.

We then identify the second smallest stable positive root with the value of $\eta_{00}$ needed to recover the GRHA branch. It is the smallest root that gives a nontrivial connecting solution that recovers the correct global behaviour characteristic of the GRHA solution. It has a collapsing core surrounded by an expanding exterior. Further confirming its critical character, and hence its identification as the \largeD GRHA solution,  requires an analysis of its CSS-breaking perturbations. In Paper III we will confirm that this branch has a single growing physical spherically symmetric perturbation mode and hence that it is also the critical solution.

Once the GRHA root is resolved, its position stabilises extremely quickly as can be seen in Figures \ref{fig:RealRootsPlot1} and \ref{fig:RealRootsPlot2}. The observed convergence is consistent with an inverse-factorial suppression of the truncation's error. For example, at $w=0.4$, the $n=63$ approximation already agrees with the higher-order estimates to 100 decimal places. We observe similarly rapid stabilisation for the other resolved roots and there is a simple explanation for this convergence that we explain in Appendix \ref{app:RootDetails}. This rate of convergence means that only a few orders are necessary in order to fix the eigenvalue to a very high precision --- far fewer than the 250 that we generated.

\begin{figure}[H]
	\centering
	\includegraphics[width=\linewidth]{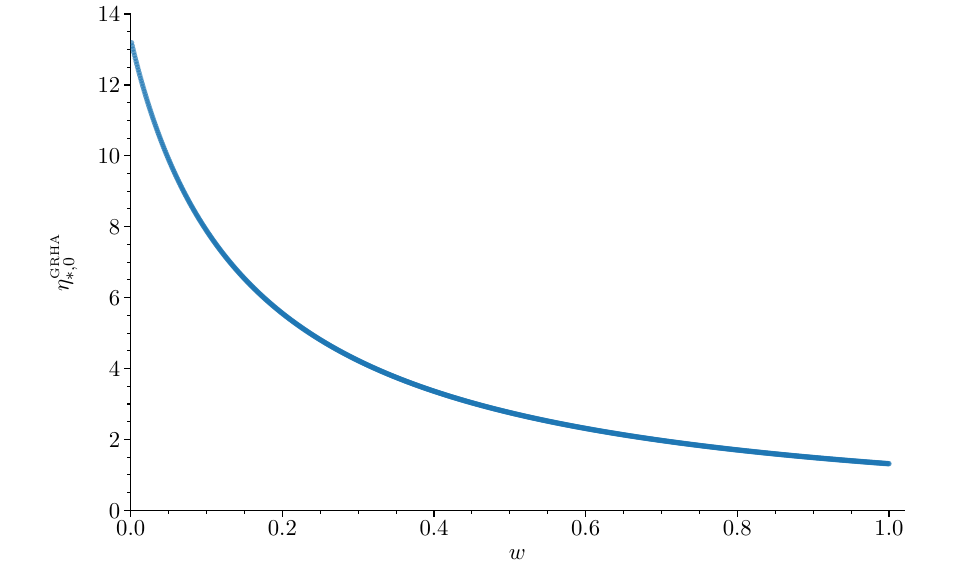}
	\caption{The leading GRHA eigenvalue, $\eta^{\scriptscriptstyle{\text{GRHA}}}_{*,0}$, as a function of $w$.}
	\label{fig:GRHArootfit}
\end{figure}

We have not found a closed-form expression for $\eta^{\scriptscriptstyle{\text{GRHA}}}_{*,0}$, as a function of the equation of state, but it varies smoothly and simply with the equation of state parameter, as shown in Figure \ref{fig:GRHArootfit}.

From this data, an enormous simplification to the solutions can be found for the special value of $w=1/5$. At this value, our numerical estimates of the leading GRHA eigenvalue converge to the rational number \footnote{At $n=250$, the numerical root agrees with this value to over 600 significant figures.}
\begin{equation}
    \eta_{*,0}^{\scriptscriptstyle{\text{GRHA}}}= \frac{50}{9}\,.
\end{equation}
On its own, this is quite remarkable, but what is even more surprising is that the corresponding connecting solutions can then be written exactly in closed form, in terms of only rational functions 
\begin{equation}
    \begin{aligned}
        Y_{1}(u) &=18\left(\frac{1}{3-5u}-\frac{1}{3+10u}\right)\\
        T_{0}(u) &= \left(\frac{3-5u}{3+10u}\right)^{3}\\
        V_{0}(u) &= \frac{3-5u}{3+10u}\,.
    \end{aligned}
    \label{eqn:conexact02}
\end{equation}

The remaining question is of course what the higher roots correspond to. We will discuss this in a little more detail in Section \ref{sec:4}, but for now we simply remark that they are related to the relativistic Hunter hierarchy. We have also constructed these solutions, but will present them in detail in a follow-up paper.

The same selection mechanism extends order by order to the subleading eigenvalue corrections. The inner recursions generate conditions for several corrections within the same calculation, while the NLO connecting equations isolate $\eta_{01}$, the NNLO equations isolate $\eta_{02}$, and so on. At each order, a linear condition derived from the corresponding higher-order result fixes the new coefficient in terms of the previously determined corrections. There is therefore no further nonlinear branching of the solutions. Once a particular root is selected at the leading order $\eta_{00}$, all of its corrections proceed linearly.

The main takeaway for the construction of the GRHA solution is the following:

\begin{center}
	\textit{At leading order in the \largeD expansion, the GRHA eigenvalue is obtained by following the second-smallest stable positive root of $a_{n}(w,\eta_{00})=0$ to its limiting value as $n\to\infty$.}
\end{center}

\subsection{Determining The Matching Constant}\label{sec:3.3}

With the leading eigenvalue fixed, we now turn our focus to determining the matching constant $u_{0}$ required by the outer region. The exact solution at $w=0.2$ provides a useful starting point. It has a positive endpoint at $u_{0}$ and a negative-axis pole closer to the origin
\begin{equation}
    u_{\scriptscriptstyle{-}}(0.2)=-\frac{3}{10}\,,\qquad u_{0}(0.2)=\frac{3}{5}\,.
\end{equation}
This example already shows that the endpoint needed for the matching does not necessarily determine the radius of convergence of the connecting series about $u=0$. To determine $u_{0}$ at values of $w$ for which we do not have an exact solution, we therefore use two complementary methods. The Darboux analysis of Section \ref{sec:3.1} may be used when $u_{0}$ is the unique nearest singularity to the origin, and hence controls the growth of the coefficients. When a nearer singularity such as $u_{\scriptscriptstyle{-}}$ takes over, we instead use Padé approximants to approximate the analytic continuation along the positive real axis and find $u_{0}$. We will once again work with the coefficients $a_{n}$ of $Y_{1}$ \footnote{The other coefficients may once again be used to make independent checks. The fact that $Y_{1}$ allows us to determine $u_{0}$ through a simple pole makes this the simplest series to analyse.}.  

\subsubsection*{Coefficient Growth and Darboux Analysis}

For generic $\eta_{00}$, the coefficients $a_{n}$ grow factorially, with consecutive ratios increasing linearly with $n$ \eqref{eqn:connectinggrowthfac}. Fixing $\eta_{00}= \eta_{*,0}^{\scriptscriptstyle{\text{GRHA}}}$ sets the large-order coefficient $\mathcal{C}_{\scriptscriptstyle{\text{C}}}$ to zero, removing the associated factorial contribution and its Stokes jump. After this tuning, the coefficients only grow geometrically indicating that the series now has a finite radius of convergence. We can use this to investigate the nearest singularity to the origin through the Darboux analysis of Section \ref{sec:3.1}.

In practice, although we know the GRHA eigenvalue to a very high precision, it is still only known approximately and so a small residual factorial contribution will eventually dominate the geometric terms at sufficiently large $n$. Sufficient working precision is also needed to ensure cancellations between large numbers when evaluating the coefficients at a given root. One must therefore analyse a range of orders below the maximum generated order of $n=250$, and check that the inferred singularity positions remain stable.

\begin{figure}[H]
	\centering
	\includegraphics[width=\linewidth]{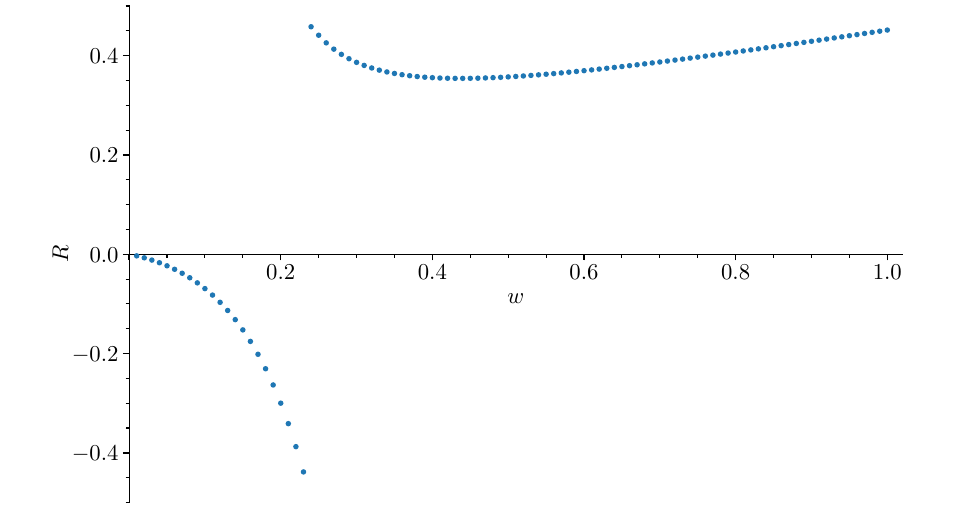}
	\caption{The signed position of the singularity on the real axis, $R$, at representative values of $w$ after setting $\eta_{00}$ to the corresponding GRHA value. These positions are estimated from the large-$n$ coefficient ratio \eqref{eqn:anratio}. A positive value identifies $R=u_{0}$, while a negative value identifies $R=u_{\scriptscriptstyle{-}}$.}
	\label{fig:anratio}
\end{figure}

Guided by the exact solution, suppose that the coefficient growth is dominated by a single real-axis singularity with a leading pole term. To remain agnostic about whether this is the positive endpoint or the negative pole, we write
\begin{equation}
    Y_{1}(u)\sim A_{R}\frac{R}{R-u}+\cdots\,,
\end{equation}
where $R$ denotes the signed position of the pole and hence the radius of convergence is given by $\abs{R}$. 
The leading pole contribution is
\begin{equation}
    a_{n}\sim A_{R}R^{-n}\,,
\end{equation}
and so taking a ratio of successive terms allows us to isolate $R$
\begin{equation}
    \frac{a_{n-1}}{a_{n}}=R\left(1+\mathcal{O}(n^{-2})\right)\,.
    \label{eqn:anratio}
\end{equation}
Figure \ref{fig:anratio} shows that this diagnostic ratio changes behaviour as $w$ is decreased. The positive endpoint $u_{0}$ dominates at larger $w$, but the negative axis singularity $u_{\scriptscriptstyle{-}}$ moves closer to the origin as $w$ is reduced. This change occurs between $w=0.23$ and $w=0.24$.

This method is therefore only effective for determining $u_{0}$ when $w\gtrsim0.24$. To search for a more distant endpoint below this value, we must approximate the analytic continuation of $Y_{1}$ beyond the convergence disc of its Taylor series. Padé approximants provide a direct way to do this using the same coefficients.

\subsubsection*{A Brief Introduction to Padé Approximation}

Consider a function $f$ that is analytic in an open disc around $x=0$, with a Taylor series given by
\begin{equation}
    f(x)=\sum_{j\geq0}c_{j}x^{j}\,.
\end{equation}
Its Padé approximant of order $[m/n]$ is a rational function defined by
\begin{equation}
    [m/n]_{f}(x)\equiv\frac{P_{m}(x)}{Q_{n}(x)}= \frac{\sum_{j=0}^{m}p_{j}x^{j}}{1+\sum_{k=1}^{n}q_{k}x^{k}}\,,
\end{equation}
whose coefficients $p_{j}$ and $q_{k}$ are specifically chosen to satisfy 
\begin{equation}
    Q_{n}(x)f(x)-P_{m}(x) = \mathcal{O}(x^{m+n+1})\,.
\end{equation}
This ensures that the approximant reproduces the original Taylor coefficients $c_{j}$ up to and including the order $m+n$. Although the functions generically differ beyond this order, the rational form of the Padé approximant can approximate the analytic continuation of $f$ beyond the disc in which the original Taylor series converges \cite{BakerGravesMorris:1996}.

A simple example helps to illustrate this. Let us take a function inspired by the exact solution \eqref{eqn:conexact02}
\begin{equation}
    f(x)=\frac{1}{x+1}-\frac{1}{x-2}=\frac{3}{2}-\frac{3}{4}x+\frac{9}{8}x^{2}+\cdots\,, \qquad \abs{x}<1\,.
\end{equation}
The convergence of the series is limited by the singularity at $x=-1$, preventing it from reaching the pole at $x=2$. However, the $[0/2]$ approximant already recovers the exact function
\begin{equation}
    [0/2]_{f}(x)=\frac{\frac{3}{2}}{1+\frac{1}{2}x-\frac{1}{2}x^{2}}=f(x)\,.
\end{equation}
This rational representation extends beyond the convergence disc of the Taylor series along the positive $x$-axis and correctly identifies the more distant pole at $x=2$. This is precisely the type of obstruction that we encountered previously with the coefficient ratio test.

For a more general function, a finite-order Padé approximant will not usually recover $f$ exactly, but it can still approximate its analytic continuation and reveal singularities beyond the nearest one that Darboux tells us about. In particular, uncancelled zeroes of the denominator, $Q_{n}(x)=0$, can approximate poles of the continued function, while uncancelled zeroes of the numerator, $P_{m}(x)=0$, can approximate its zeroes. Strings of alternating poles and zeroes can also approximate branch cuts as the order is increased.

Some of these poles and zeroes, however, may only be artefacts of the approximation. One example is a \textit{Froissart doublet}, which is a very close pole--zero pair whose contributions nearly cancel. To distinguish the real features of the function from these artefacts, we should therefore compare approximants at different orders.

\subsubsection*{Padé and a Surprise}

We now apply this procedure to the connecting series, with the eigenvalue fixed to the GRHA root. We form the diagonal approximants
\begin{equation}
    [m/m]_{Y_{1}}(u)= \frac{{P}_{m}(u)}{Q_{m}(u)}\,,
    \label{eqn:PadeApproxY1}
\end{equation}
using the coefficients $\{a_{0},\ldots,a_{2m}\}$ for $m=\{60,80,100,120\}$.

\begin{figure}[H]
	\centering
	\includegraphics[width=\linewidth]{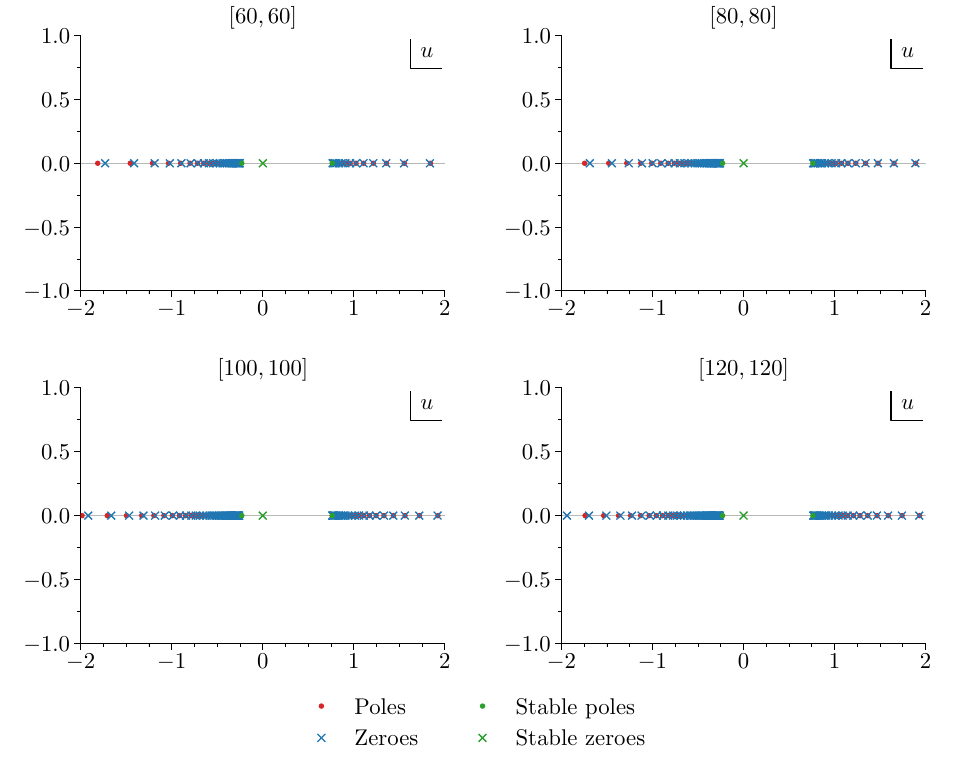}
	\caption{Poles (dots) and zeroes (crosses) of the diagonal Padé approximants at $m=\{60,80,100,120\}$ for $w=0.18$. The zero at $u=0$ and the poles near $u=u_{0}$ and $u=u_{\scriptscriptstyle{-}}$ stabilise as the order increases. The remaining poles and zeroes form strings along the real axis. No poles or zeroes with nonzero imaginary part were resolved.}
	\label{fig:padeexample}
\end{figure}

The poles and zeroes of these approximants are given by the uncancelled roots of
\begin{equation}
    Q_{m}(u)=0\,,\qquad P_{m}(u)=0\,.
\end{equation}
An example is shown in Figure \ref{fig:padeexample} for $w=0.18$. There are three stable points: the zero at $u=0$, and the two poles approaching $u=u_{0}$ and $u=u_{\scriptscriptstyle{-}}$. The strings of alternating poles and zeroes extending beyond the known poles are characteristic of branch cuts, consistent with the subleading corrections to the leading pole behaviour of $Y_{1}$. By comparison, the exact solution at $w=1/5$ was a purely rational solution with the two poles, but no accompanying branch structure.

The endpoint balance \eqref{eqn:connectingend} supplies additional aid in finding this particular pole among those that are given by the approximation. It fixes the coefficient of the leading pole term through
\begin{equation}
    \lim_{u\to u_{0}}(u-u_{0})Y_{1}(u)=-\frac{u_{0}(1+w)}{w}\,.
    \label{eqn:residue}
\end{equation}
This limit remains well-defined despite the weaker branch cut singularities that we see accompanying the pole in Figure \ref{fig:padeexample}.

For a simple uncancelled Padé pole at $u=u_{1}$, the residue is
\begin{equation}
    \text{Res}_{u_{1}}\left([m/m]_{Y_{1}}\right) = \frac{P_{m}(u_{1})}{Q_{m}'(u_{1})}\,.
\end{equation}
We therefore track the positive pole candidates across increasing Padé orders, requiring both a stable location and a residue approaching the value predicted by \eqref{eqn:residue}.

\begin{figure}[H]
	\centering
	\includegraphics[width=\linewidth]{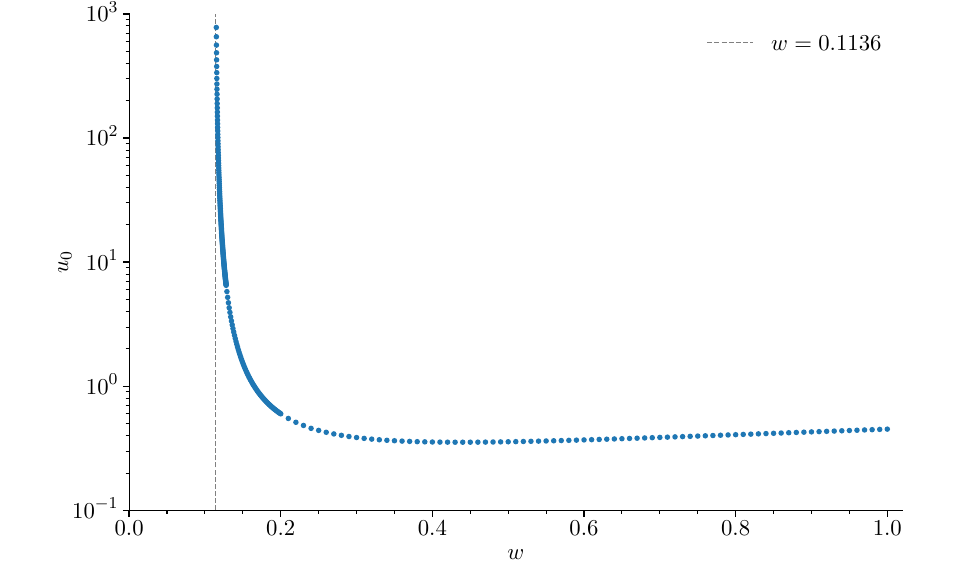}
	\caption{The matching constant $u_{0}(w)$ along the asymptotically Minkowski GRHA branch, obtained by a combination of the Darboux and Padé analysis. The dashed line marks the inferred limiting value $w_{\scriptscriptstyle{\text{QM}},0}$.}
	\label{fig:u0vsw}
\end{figure}

Figure \ref{fig:u0vsw} shows the resulting curve that we find for $u_{0}$, extending it below $w=0.24$ where the coefficient ratios were instead detecting the nearer negative-axis pole. \footnote{Near the divergence of $u_{0}$, reliably resolving the positive endpoint using Padé approximants requires more than the $n=250$ coefficients computed here. Of course, an independent determination of $u_{0}$ that should not suffer from these issues may be performed by integrating the leading order connecting ODEs. The initial data can be supplied by the small-$u$ series.}

The surprising feature is that $u_{0}$ diverges at a finite, positive value of $w$. Fitting the data near this asymptote places its value at
\begin{equation}
    w_{\scriptscriptstyle{\text{QM}},0} \simeq 0.1136\,.
\end{equation}

As this value is approached from above, the location at which the connecting solution matches into the outer Minkowski region is pushed to $u=\infty$ and hence to $X=\infty$. This suggests a change in the future asymptotics, reminiscent of the transition in $D=4$ at $w\simeq0.272$ where the GRHA future is asymptotically quasi-static below this value and asymptotically Minkowski above it. 

This is unexpected, but not inconsistent. In Paper I, we observed that the transition moved towards smaller $w$ as $D$ increased, leading to us conjecturing that it would reach $w=0$ as $D\to\infty$. Under this conjecture, a quasi-static future would survive only in a double-scaling limit with $w=\mathcal{O}(\ve)$, while every $w>0$ would give an asymptotically Minkowski future. However, the limited range of dimensions that we studied and the slow drift made this extrapolated conjecture by far the weakest. A nonzero limiting value was also a consistent behaviour. Nonetheless, the fact that this transition survives in the \largeD limit is surprising.

Apart from this surprise, however, the connecting series has consequently supplied both of the final pieces of information needed to finish the construction of the asymptotically Minkowski GRHA solutions. By forbidding its generic factorial growth we were able to determine the allowed eigenvalues, while its remaining geometric growth, once the eigenvalue has been selected, determined the matching constant $u_{0}$.

The last thing left to do now is to examine the large-$u$ behaviour of the connecting solutions in these cases that do not match to our established outer region in order to check that they correspond to the asymptotically quasi-static solution as we expect.

\subsection{The Quasi-Static and Minkowski Class B Spacetimes} \label{sec:3.4}

Before discussing these cases, let us briefly recall the three asymptotic behaviours in the far future \cite{Carr_2000}. This will help us to identify the futures of the solutions for which the matching onto the Minkowski Class A outer region is no longer possible. Recall that
\begin{equation}
    \nu\equiv \frac{1-w}{1+w}\,.
\end{equation}
\begin{itemize}
    \item \textbf{Asymptotically Minkowski, Class A}: This is the case that we have assumed in the paper up to this point. Along the GRHA branch, it occurs for fixed $w> w_{\scriptscriptstyle{\text{QM},0}}$ at leading order in the \largeD limit. The geometry approaches Minkowski spacetime at a finite value of the self-similarity coordinate $X_{0}$. It is characterised in our variables by a leading simple pole in $y$ at $X_{0}$, where $y\to+\infty$.
    \item \textbf{Asymptotically Minkowski, Class B}: Along the GRHA branch, this is the limiting case separating the quasi-static and Minkowski Class A futures. In $D=4$, it occurs at $w=w_{\scriptscriptstyle{\text{QM}}}\simeq0.272$. The geometry approaches Minkowski spacetime at an infinite value of the self-similarity coordinate. In our variables, $T\to0$, while $y$ and $V_{x}^{2}$ approach constants.
    \item \textbf{Quasi-Static}: As $x\to\infty$, the solution approaches the behaviour of the exact static solution, in the sense that the density scales with the inverse square of the areal radius. However, the dimensionless radial velocity approaches a finite, nonzero value, so the fluid is not actually \textit{static}. The generic asymptotic behaviour in our variables is
    \begin{equation}
        \begin{aligned}
            y(x) &= 1+ C_{y}e^{-\nu x}+\mathcal{O}(e^{-2\nu x})\\
            T(x) &= C_{\scriptscriptstyle{T}}\left(1+ \frac{C_{y}}{\ve\nu}e^{-\nu x}+\mathcal{O}(e^{-2\nu x})\right)\\
            V_{x}^{2}(x) &= C_{\scriptscriptstyle{V}}e^{2\nu x}\left(1+ \frac{(1-\nu)C_{y}}{\ve\nu}e^{-\nu x}+\mathcal{O}(e^{-2\nu x})\right)\,,
        \end{aligned}
        \label{eqn:quasistaticbehav}
    \end{equation}
    where $C_{\scriptscriptstyle{T}},C_{\scriptscriptstyle{V}}>0$ and the constraint \eqref{eqn:constraint} relates the undetermined amplitudes, leaving two independent parameters. 
\end{itemize}

\subsubsection*{The Quasi-Static Solution}

\begin{figure}[H]
	\centering
	\includegraphics[width=\linewidth]{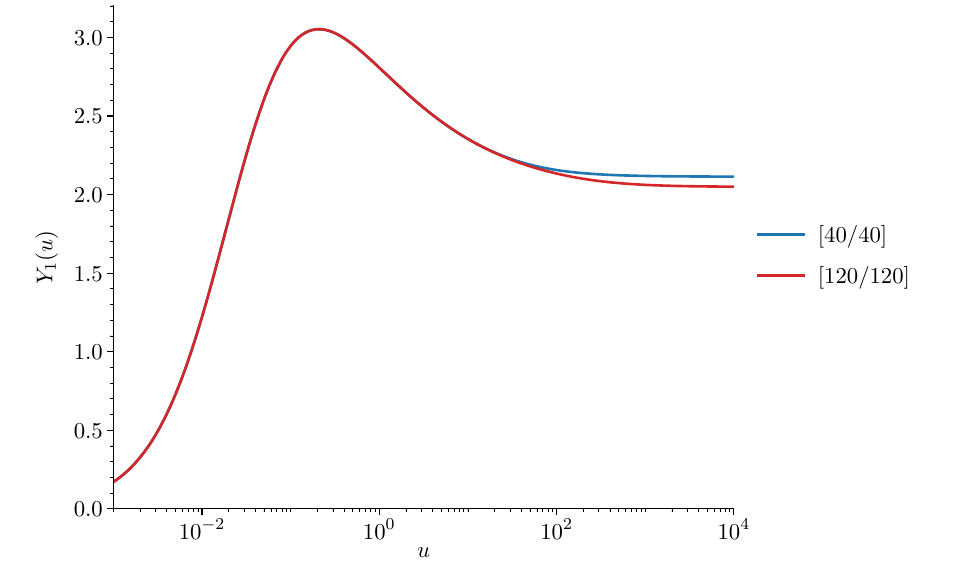}
	\caption{$Y_{1}(u)$ at different Padé orders, $m=40$ and $m=120$. The large-$u$ asymptotes of the approximants move towards $Y_{1}=2$ as the order is increased.}
	\label{fig:Y1qspade}
\end{figure}

Let us now take an example of a solution for which $w<w_{\scriptscriptstyle{\text{QM},0}}$. In Figure \ref{fig:Y1qspade}, we show the result of continuing the connecting series by Padé approximation for $Y_{1}$ at $w=0.05$. Over the range shown, comparison of the different Padé orders suggests that $Y_{1}$ approaches the constant value of $2$. This is already a strong suggestion that we are in the quasi-static regime, but let us see if we can extract it as a limiting behaviour of the connecting equations \eqref{eqn:connectingeqnsLO} in the same way that we did the Minkowski behaviour before.

Expanding about $Y_{1}=2$, as $u\to\infty$ and demanding consistency of the asymptotic expansion leads to the following
\begin{equation}
    \begin{aligned}
        Y_{1}(u)&= 2+c_{y}u^{-\frac{\nu}{2}}+\mathcal{O}(u^{-\nu})\\
        T_{0}(u) &= \frac{c_{\scriptscriptstyle{T}}}{u}\left(1+\frac{c_{y}}{\nu}u^{-\frac{\nu}{2}}+\mathcal{O}(u^{-\nu})\right)\\
        V_{0}(u) &= \left(\frac{c_{\scriptscriptstyle{T}}}{u}\right)^{1-\nu}\left(1+\frac{c_{y}(1-\nu)}{\nu}u^{-\frac{\nu}{2}}+\mathcal{O}(u^{-\nu})\right)\,,
    \end{aligned}
\end{equation}
Here, $c_{\scriptscriptstyle{T}}>0$ and $c_{y}$ are amplitudes whose values are fixed by the global trajectory. As with the Minkowski endpoint balance \eqref{eqn:connectingend}, this local expansion is consistent for every fixed $0<w<1$. Nothing here required $w<w_{\scriptscriptstyle{\text{QM}},0}$. Whether the selected GRHA solution reaches this quasi-static regime is therefore determined by the global nonlinear evolution of the connecting equations.

Substituting this back into our original variables and using $u=\ve e^{X}$, the leading result is hence
\begin{equation}
    \begin{aligned}
        y(X) &\sim 1 +c_{y}\ve^{1-\frac{\nu}{2}}e^{-\frac{\nu}{2}X}+\cdots\\
        T(X)&\sim \frac{c_{\scriptscriptstyle{T}}}{\ve}\left(1+\frac{c_{y}}{\nu}\ve^{-\frac{\nu}{2}}e^{-\frac{\nu}{2}X}+\cdots\right)\\
        V_{x}^{2}(X) &\sim\left(\frac{c_{\scriptscriptstyle{T}}}{\ve}\right)^{1-\nu} e^{\nu X}\left(1+\frac{c_{y}(1-\nu)}{\nu}\ve^{-\frac{\nu}{2}}e^{-\frac{\nu}{2}X}+\cdots\right)\,.
    \end{aligned}
\end{equation}
Since $\Gamma_{F}=1+\mathcal{O}(\ve)$, these expressions agree with the leading large-$x$ expansion expanded in $\ve$ of the quasi-static regime \eqref{eqn:quasistaticbehav}, including the growth and decay exponents. These solutions therefore have precisely the structure needed to identify them with the asymptotically quasi-static class of solutions.

There is also no third region necessary here. For fixed $w$ below the transition, the large-$u$ tail does not force a new dominant balance through a loss of uniform validity.

\begin{figure}[H]
	\centering
	\includegraphics[width=0.5\linewidth]{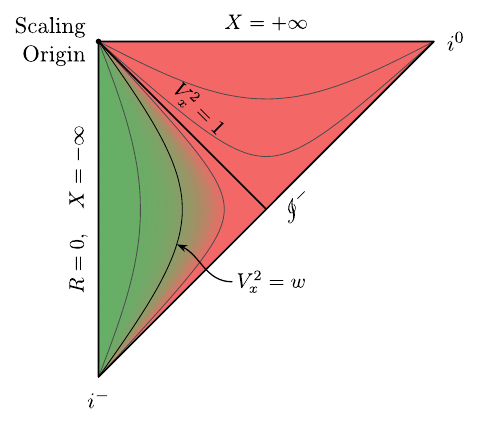}
	\caption{A conformal diagram showing schematically the domains of validity of the inner and connecting regions needed to construct the GRHA critical solution in the quasi-static case. The scaling origin is the location of the naked singularity and the sonic point is marked within the inner region as a black hypersurface of constant $x$.}
	\label{fig:ConformalRegionsqs}
\end{figure}

The conformal diagram in this case is given in Figure \ref{fig:ConformalRegionsqs}. For fixed $w<w_{\scriptscriptstyle{\text{QM},0}}$, the critical GRHA spacetime is asymptotically quasi-static in the \largeD limit and only has two distinct scaling limits, given by the inner and connecting scales.

\subsubsection*{The Minkowski Class B Solution}

This solution forms only a boundary case, as obtaining exact Class B asymptotics requires tuning $w$ to the precise separating value $w=w_{\scriptscriptstyle{\text{QM}}}(\ve)$, whose leading \largeD limit is $w_{\scriptscriptstyle{\text{QM}},0}$. This means that a generic choice of $w$ will fall into either of the other two classes. Nevertheless, we can still describe its \largeD structure. We give the resulting outer solution here, with the details of its derivation in Appendix \ref{app:MinkowskiClassB}.

There is a loss of uniform validity of the connecting expansion when 
\begin{equation}
    \ve \log(u)=\mathcal{O}(1)\,,\qquad X=\mathcal{O}(\ve^{-1})\,.
\end{equation}
We consequently introduce a new outer coordinate 
\begin{equation}
    \xi \equiv\ve \log(u)=\mathcal{O}(1)\,.
\end{equation}
For fixed $\xi>0$, the resulting outer solution is
\begin{equation}
    \begin{aligned}
        y(\xi) &\sim 1 +\frac{1-w}{w}\ve-\frac{1-w}{w^{2}}\frac{\ve^{2}}{e^{\frac{1-w}{w(1+w)}\xi}-1}+\cdots\\
        T(\xi) &=\mathcal{O}\left(e^{-\frac{1-w}{2w\ve}\xi}\ve^{-\frac{1+3w}{2w}}\right)\\
        V_{x}^{2}(\xi) &\sim \left(\frac{w(1+w)}{(1-w)\ve}\right)^{2}\left(1-e^{-\frac{1-w}{w(1+w)}\xi}\right)+\cdots\,.
    \end{aligned}
\end{equation}
$T$ is consequently exponentially small in this region and does not contribute at leading algebraic order. 

This behaviour gives finite limiting values for $y$ and $V_{x}^{2}$ as $X\to\infty$, while $T$ approaches zero
\begin{equation}
    \begin{aligned}
        y(X) &\to 1+\frac{1-w}{w}\ve+\mathcal{O}(\ve^{3})\\
        T(X) &\to 0\\
        V_{x}^{2}(X) &\to \left(\frac{w(1+w)}{(1-w)\ve}\right)^{2} +\mathcal{O}(\ve^{-1})\,,
    \end{aligned}
\end{equation}
consistent with the asymptotically Minkowski Class B behaviour.

\begin{figure}[H]
    \centering
    \includegraphics[width=1\linewidth]{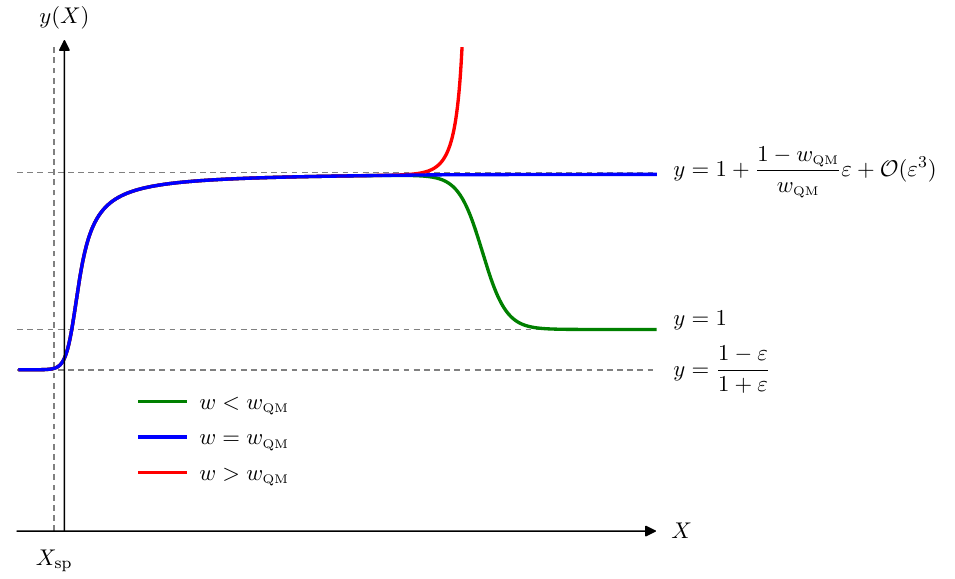}
    \caption{A sketch of example GRHA solutions near the asymptotically Minkowski Class B solution. As the transition is approached from either side, the profiles follow the Class B solution over an increasingly large coordinate range before departing towards their respective asymptotic behaviours.}
    \label{fig:ydeform}
\end{figure}

An intuitive way to think about this transition solution, is that it acts as a separating trajectory in solution space. Nearby solutions on either side follow it over a range of the self-similarity coordinate that grows as $w$ approaches $w_{\scriptscriptstyle{\text{QM}}}$, before departing towards either the Class A endpoint or decaying to the quasi-static asymptotics. We demonstrate what we mean by this in Figure \ref{fig:ydeform}. The profiles therefore deform continuously across $w=w_{\scriptscriptstyle{\text{QM}}}$ on every finite coordinate interval even though their asymptotic behaviours differ.

\vspace{1em}

With this, we have constructed and matched the leading \largeD description of all three asymptotic classes of the GRHA spacetime.
\newpage
\section{Conclusion}\label{sec:4}

We have constructed a matched leading-order description of the GRHA critical spacetime for a perfect fluid, using the inverse number of dimensions as an expansion parameter. The construction applies to all fixed equation of state parameters $0<w<1$ provided $\ve\ll w$. Depending on $w$, it involves two or three distinct scaling regions that must be matched together to describe the spacetime.

The construction begins with an inner region. This is an FLRW-like collapsing core that contains the regular centre, whose worldline ends in a naked singularity at criticality. The dimensionless central density parameter $\eta_{0}$ parametrises a family of solutions, but only a particular value can correspond to the critical solution. This inner region also contains a sonic point, where demanding analytic crossing supplies a selection condition on this otherwise free parameter.

The breakdown of analyticity at the sonic point is subtle, and beyond all orders in the perturbative expansion in $\ve$. By analysing the late terms of the inner series, we can identify the nonperturbative sector responsible for this nonanalyticity. Requiring the associated Stokes jump to vanish gives the leading selection condition for $\eta_{00}$ that ensures analyticity through the sonic point. This selects a discrete family of allowed eigenvalues, whose lowest positive member corresponds to the homogeneous FLRW solution, while the next identifies the GRHA branch.

Past the sonic point, the inner region eventually loses uniform validity as the fast and slow scales underlying its expansion become comparable. This gives rise to the connecting region which describes the part of the spacetime in which the infalling shells turn around and become outgoing. If the eigenvalue is not tuned to remove the sonic nonanalyticity, its imprint reappears in the factorial growth of the leading order connecting series coefficients. Requiring the associated Stokes jump to vanish once again removes this factorial contribution and leaves a convergent series, recovering the same leading eigenvalue $\eta_{00}$ as the inner analysis. 

The fate of the connecting region then depends on $w$. For fixed $w>w_{\scriptscriptstyle{\text{QM}},0}$, the connecting solution develops a positive endpoint pole, indicating the need for a short third outer region. Here the outgoing fluid becomes dilute as the shells approach the speed of light, giving the asymptotically Minkowski Class A GRHA solution.  

As $w$ approaches  $w_{\scriptscriptstyle{\text{QM}},0}\simeq0.1136$ from above, this pole is pushed to infinity. The separating Minkowski Class B solution occurs at the exact value $w=w_{\scriptscriptstyle{\text{QM}},0}$ at leading order. It also requires a third outer region, but this time on a long scale in the self-similarity coordinate. The outgoing fluid becomes increasingly dilute, with the Minkowski future approached only as this coordinate tends to infinity. 

Finally, for $w<w_{\scriptscriptstyle{\text{QM}},0}$ the connecting solution already describes the asymptotic future, without the need for a third scaling region. The solution is asymptotically quasi-static, where the outgoing shells approach a finite, nonzero asymptotic radial velocity.

Therefore, contrary to our working assumption based on the numerical results of Paper I, the quasi-static to Minkowski transition survives at a nonzero value of $w$ as $D\to\infty$. All three asymptotic futures are accessible within the \largeD construction.

\begin{figure}[H]
    \centering
    \includegraphics[width=\linewidth]{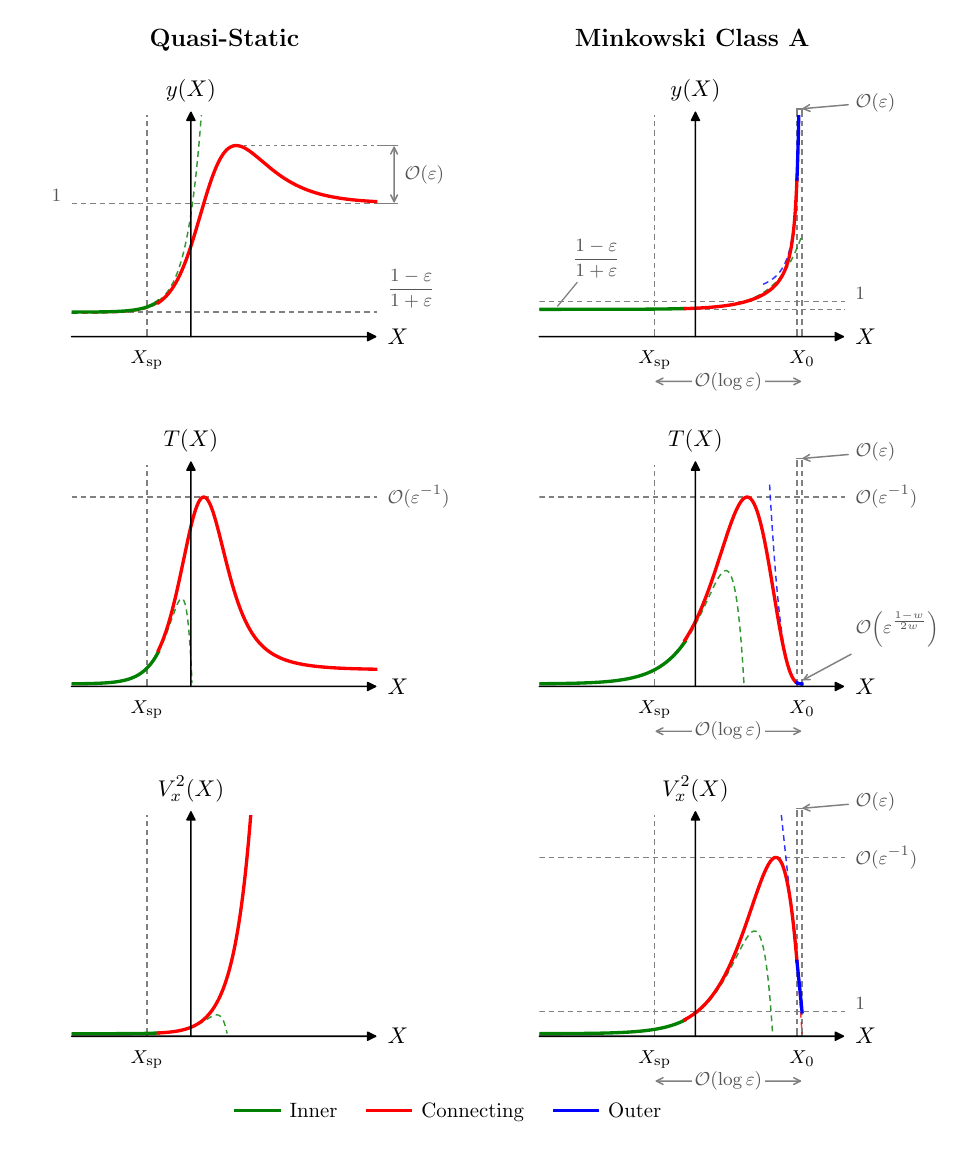}
    \caption{Schematic profiles of the GRHA spacetime in the asymptotically quasi-static (left) and asymptotically Minkowski Class A (right) cases. The rows show each of our functions, $y$, $T$ and $V_{x}^{2}$ as functions of the rescaled self-similar variable $X$. Characteristic sizes are labelled where it is relevant. Thin dashed lines indicate extrapolations of each region beyond where they are retained in the matched profile.}
    \label{fig:GRHAprofiles}
\end{figure}

Figure \ref{fig:GRHAprofiles} sketches the Class A and quasi-static GRHA profiles. The leading Class A solution is collected in the summary box below for convenience. The quasi-static solution is obtained from the same inner and connecting expressions, but with $w<w_{\scriptscriptstyle{\text{QM}},0}$ and no outer region.

\newgeometry{
top=1.2cm,
bottom=1.2cm,
left=1.5cm,
right=1.5cm
}
\begin{eBox5}  
    \vspace{0.3em}
    \textbf{The GRHA Solution at Large-$\boldsymbol{D}$, For Minkowski Class A Asymptotics}
    
    \vspace{1em}
    \noindent For fixed $w_{\scriptscriptstyle{\text{QM}},0}<w<1$, define
    \begin{equation*}
        \begin{gathered}
            \ve\equiv \frac{1}{D-2}\,,\quad \nu\equiv \frac{1-w}{1+w}\,,\quad \Gamma_{F}\equiv \frac{1-\nu\ve}{1+\ve}\,, \quad X\equiv 2\Gamma_{F}x\,,\\
            \mathcal{A}_{\ve}\equiv\Gamma_{F}^{\frac{2}{1+\ve}}\,,\quad \Lambda_{0}\equiv (1+w)^{2}\eta_{00}-2\,,
        \end{gathered}
    \end{equation*}
    where throughout we set $\eta_{00}=\eta_{*,0}^{\scriptscriptstyle{\text{GRHA}}}(w)$ as determined in Section \ref{sec:3.2}.
    \vspace{1em}

    \noindent\textbf{Inner Region:} $X=\mathcal{O}(1)$
    \begin{equation*}
        \begin{aligned}
            y(X)&= \frac{1-\ve}{1+\ve}+\frac{\Lambda_{0}}{w}\ve^{2}e^{X}+\mathcal{O}(\ve^{3})\\
            T(X) &= e^{X}\left(\mathcal{A}_{\ve}-\frac{\Lambda_{0}}{2w}\ve e^{X}+\mathcal{O}(\ve^{2})\right)\\
            V_{x}^{2}(X)&= e^{X}\left(\mathcal{A}_{\ve}-\frac{\Lambda_{0}}{1+w}\ve e^{X}+\mathcal{O}(\ve^{2})\right)
        \end{aligned}
    \end{equation*}
    
    \noindent\textbf{Connecting Region:} $u\equiv\ve e^{X}=\mathcal{O}(1)$
    \begin{equation*}
        \begin{aligned}
            y(u) &= 1+\ve\left(\sum_{n\geq0}a_{n}u^{n}-2\right)+\mathcal{O}(\ve^{2})\\
            T(u) &= \frac{u}{\ve}\sum_{n\geq0}b_{n}u^{n}+\mathcal{O}(1)\\
            V_{x}^{2}(u) &= \frac{u}{\ve}\left(\sum_{n\geq0}b_{n}u^{n}\right)^{1-\nu}+\mathcal{O}(1)
        \end{aligned}
    \end{equation*}
    The coefficients $a_{n}$ and $b_{n}$ are determined from the recursion relations \eqref{eqn:connectingrecursions}. Where analytic continuation beyond their radius of convergence is required, Padé approximants constructed from their finite truncations should be used \eqref{eqn:PadeApproxY1}.
    \vspace{1em}

    \noindent\textbf{Outer Region:} $Z\equiv\frac{X_{0}-X}{\ve}=\mathcal{O}(1)$
    \vspace{1em}
    \begin{equation*}
        X_{0}= \log\left(\frac{u_{0}}{\ve}\right)+\ve\log(\ve)+\mathcal{O}(\ve)
    \end{equation*}
    The matching constant $u_{0}$ is determined by the location of the positive endpoint pole of the connecting solution as detailed in Section \ref{sec:3.3}.
    \begin{equation*}
        \begin{aligned}
            y(Z) &= \frac{\mathcal{V}(Z)+w}{\mathcal{V}(Z)-1} +\mathcal{O}(\ve^{\frac{1}{2}})\\
            T(Z) &= \left(\frac{\ve}{u_{0}}\right)^{\frac{\nu}{1-\nu}}\mathcal{V}(Z)\left(\mathcal{V}(Z)-1\right)^{\frac{\nu}{1-\nu}}\left(1+\mathcal{O}(\ve^{\frac{1}{2}})\right)\\
            V_{x}^{2}(Z) &= \mathcal{V}(Z)+\mathcal{O}(\ve^{\frac{1}{2}})
        \end{aligned}
    \end{equation*}
    The function $\mathcal{V}(Z)$ is given in terms of the -1 branch of the Lambert-W function
    \begin{equation*}
        \mathcal{V}(Z)\equiv-w\text{W}_{-1}\left(-\frac{1}{w}e^{-\frac{1}{w}-Z}\right)\,.
    \end{equation*}
    \vspace{-0.1em}
\end{eBox5}

\restoregeometry

In assembling the final matched profile from the summary above, one does not \textit{need} to include the inner solution. The connecting solution resums the dominant exponentials of the inner series, and its small-$u$ limit recovers the corresponding leading inner behaviour exactly. For $w=1/5$, the connecting solution can be written in a remarkably simple, closed-form rational representation \eqref{eqn:conexact02}, with $\eta_{*,0}^{\scriptscriptstyle{\text{GRHA}}}=50/9$.

\vspace{1em}

There are many avenues for further investigation:

\begin{itemize}
    \item The other allowed values of $\eta_0$ determine further analytic solutions, which we have constructed and will present elsewhere. Establishing their connection to the relativistic Hunter hierarchy requires a study of their perturbation spectra. As solutions with multiple physical growing modes, they would provide candidates for higher-codimension critical behaviour, which would be very interesting to find numerically.
    
    \item It will be interesting to dive deeper into the structure of the allowed leading eigenvalues $\eta_{00}$. The mergers of complex-conjugate roots and the apparently regular spacing of the larger roots suggest further analytic structures remain to be uncovered. Understanding these features could clarify how the hierarchy changes with the equation of state.
    
    \item It would be interesting to extend this construction to higher orders in the $\ve$ expansion and use further resummation techniques to study whether the resulting approximations can reliably reproduce the four-dimensional geometries found numerically.
    
    \item Our expansion holds at fixed $w$ and breaks down when $w=\mathcal{O}(\ve)$. This regime contains the two interesting cases of dust and radiation. The case of dust can be tackled in the Newtonian limit, and should most closely resemble the analysis of Hunter, and Ori and Piran \cite{1977ApJ...218..834H,Ori:1989ps}.
    
    \item As the critical spacetime has a naked singularity, quantum effects are expected to become important near the core, where the curvature diverges \cite{BradyOttewill:1998,Zahn:2026SelfSimilar}. This setup seems to be an excellent arena in which to study semiclassical backreaction and its effect on critical scaling, as a first step towards understanding possible quantum resolutions of the singularity \cite{Tomasevic:2025clf,Wu:2026twk}.

    \item The archetypal example of critical collapse of a massless scalar field originally studied by Choptuik \cite{Choptuik:1992jv} may be accessible to the techniques developed in this paper. Imposing discrete self-similarity on the system and taking the \largeD limit has already yielded results similar to our inner region \cite{Ecker:2026akf,Ecker:2026joz,Ecker:2026zps}. At leading order, this leaves the echoing period and a periodic function undetermined. We suspect that identifying the nonperturbative sector and requiring the solution to be analytic across the past self-similarity horizon could determine this remaining freedom \cite{Gundlach:1995kd}, in analogy with the selection mechanism here.
\end{itemize}

In the last paper of this series, we will use the GRHA spacetime constructed here to calculate the spherically symmetric perturbation spectrum in the \largeD limit. We will show that there is precisely one physical growing mode,\footnote{There will be a second growing mode, which is pure gauge and thus unphysical.} while all other remaining modes decay, demonstrating that this is the codimension-one critical solution. The growing mode controls departure towards dispersion or black hole formation, and its growth rate determines the length-scaling exponent and hence the scaling of dimensionful observables such as the black hole mass. At leading order, we will obtain the length-scaling exponent $\gamma=1/2$, independent of $w$ and reminiscent of mean-field theory. This will provide an analytic derivation of critical scaling within the \largeD expansion, and establish its universality within spherical symmetry.

\vskip 10 pt
\noindent {\bf Acknowledgements} We are grateful to Luis Álvarez-Gaumé, Yilber Fabian Bautista, Diego Blas, Bruno Bucciotti, Mihalis Dafermos, Daniele Dorigoni, Will East, Florian Ecker, Roberto Emparan, Laura Engelbrecht, Miguel Escudero, Dimitrios Giataganas, Irfan Glogić, Daniel Grumiller, Carsten Gundlach, Mahir Hadžić, Tomáš Hale, David Hilditch, Diego Hofman, Shota Komatsu, Shiraz Minwalla, Donal O'Connell, Gerben Oling, Alessandro Piazza, Frans Pretorius, Tomás Reis, Jorge Miguel da Rocha, Slava Rychkov, Agustín Sabio Vera, Jorge Santos, Rajat Sharma, Pau Solé-Vilaró, Marija Tomašević, Miguel A. Vázquez-Mozo, Daniel Waldram, Tom Westerdijk, and Toby Wiseman for many useful discussions. Some  computations presented here were performed using the INFN computing cluster in Pisa. Parts of this work were presented by CC at the ``Horizons, Singularities and Censorship in Gravitational Collapse'', held at the IST in Lisbon, and in seminars at Edinburgh, Imperial College, and Vienna; and by GLP at CERN, the Amsterdam string workshop, and at the QUEST 2026 conference in Pisa. We are grateful to the participants for questions and comments. CC and GLP are supported by the ERC (NOTIMEFORCOSMO, 101126304), by Scuola Normale, and by INFN (IS GSS-Pi). GLP is also supported by the Italian Ministry of Universities and Research (MUR) under contract 20223ANFHR (PRIN2022).

\appendix
\newpage
\section{Recursion Relations For The Inner Series} \label{app:InnerRecursions}

We collect here the recursion relations that may be used to generate the inner solutions. The definitions of variables and constants are as in Section \ref{sec:2.1}.

Recall that our expansions are
\begin{equation}
    \begin{aligned}
        y(X) &\sim \frac{1-\ve}{1+\ve}+\sum_{n\geq1}\ve^{n}y_{n}(X)\\
        T(X)&\sim t_{0}(X)\left[\mathcal{A}_{\ve}+\sum_{n\geq1}\ve^{n}t_{n}(X)\right]\\
        V_{x}^{2}(X)&\sim v_{0}(X)\left[\mathcal{A}_{\ve}+\sum_{n\geq1}\ve^{n}v_{n}(X)\right]\\
        \eta_{0} &\sim \sum_{n\geq0}\ve^{n}\eta_{0n}\,,
    \end{aligned}
    \label{eqn:inneransatzaeapp}
\end{equation}
with the regular-centre boundary conditions imposing 
\begin{equation}
    \begin{aligned}
        &n=0:\,\qquad e^{-X}t_{0}(X)\to1\,,\qquad e^{-X}v_{0}(X)\to1\,,\\
        & n\geq1:\,\qquad y_{n}(X)\to0\,,\qquad t_{n}(X)\to0\,,\qquad v_{n}(X)\to0\,,\qquad \text{as} \qquad X\to-\infty\,.
    \end{aligned}
    \label{eqn:innerbcsapp}
\end{equation}

To write down the recursions, we must expand $\mathcal{A}_{\ve}$. To keep the expressions shorter, we absorb these factors into redefined coefficients for $T$ and $V_{x}^{2}$. With
\begin{equation}
    \mathcal{A}_{\ve}= \sum_{m\geq0}\mathcal{A}_{m}\ve^{m}\,,
\end{equation}
we define
\begin{equation}
    F_{m}=\mathcal{A}_{m}+t_m\,,
    \qquad
    G_{m}=\mathcal{A}_{m}+v_m
    \quad (m\geq1)\,,
\end{equation}
where $F_{0}=G_{0}=1$. Since $\mathcal{A}_{m}$ is independent of $X$, 
we have $F_{m}'=t_{m}'$ and $G_{m}'=v_{m}'$ for $m\geq1$.

For compactness, let us also define the convolutions of two or three coefficients as
\begin{equation}
    (fg)_{m}\equiv \sum_{j=0}^{m}f_{j}g_{m-j}\,,\qquad
    (fgh)_{m}\equiv \sum_{j=0}^{m}\sum_{k=0}^{m-j}f_{j}g_{k}h_{m-j-k}\,.
\end{equation}
All negative-index coefficients and convolutions are taken to vanish, as are empty sums.

After setting $y_{0}=y_{1}=0$, and collecting like powers of $\ve$ we are left with the following recursions for $n\geq2$. 

\begin{eBox5}
\vspace{1em}
\begin{equation}
    \begin{aligned}
    w(1+w)y_{n}={}&
    2e^{X}\Bigl[(1+w)(Gy')_{n-1}
        +2w(Gy')_{n-2}
        -(1-w)(Gy')_{n-3}\Bigr]\\
    &-2w\Bigl[(1+w)y_{n-1}'
        +2wy_{n-2}'-(1-w)y_{n-3}'\Bigr]\\[2pt]
    &+e^{X}\Bigl[(1+3w)(Gy)_{n-1}
        -2(1-w)(Gy)_{n-2}
        -(3+w)(Gy)_{n-3}\Bigr]\\
    &-w\Bigl[(1+3w)y_{n-1}
        +(3w-1)y_{n-2}-(1-w)y_{n-3}\Bigr]\\[2pt]
    &-w\Bigl[(yy)_{n}+3(yy)_{n-1}
        +3(yy)_{n-2}+(yy)_{n-3}\Bigr]\\
    &-e^{X}\Bigl[w(Gyy)_{n}
        +(2w-1)(Gyy)_{n-1}\\
    &\qquad\quad
        +(w-2)(Gyy)_{n-2}
        -(Gyy)_{n-3}\Bigr]\\[2pt]
    &+(1+w)^3e^{X}\Bigl[
        (\eta_0F)_{n-2}
        -(\eta_0F)_{n-4}\\
    &\qquad\qquad\quad
        +(\eta_0Fy)_{n-2}
        +2(\eta_0Fy)_{n-3}
        +(\eta_0Fy)_{n-4}\Bigr]\\
    &-2(1+w)e^{X}\Bigl[
        G_{n-2}-G_{n-3}\Bigr]\,.
    \end{aligned}
\end{equation}
\vspace{1.8em}
\begin{equation}
    \begin{aligned}
    2(1+w)(e^{X}-w)F_{n-1}'={}&
    2(1-w)e^{X}(FG)_{n-2}\\
    &+2w\Bigl[(Fy)_{n}
        +(Fy)_{n-1}\Bigr]\\
    &-(1+w)e^{X}\Bigl[(FGy)_{n}
        +(FGy)_{n-1}\Bigr]\\
    &-(1-w)(1+w)^2e^{X}\Bigl[
        (\eta_0FF)_{n-2}
        +(\eta_0FF)_{n-3}\Bigr]\\[2pt]
    &-2(1+w)e^{X}\sum_{k=1}^{n-2}
        G_kF_{n-1-k}'\\
    &+2(1-w)\Bigl[e^{X}(GF')_{n-2}
        -wF_{n-2}'\Bigr]\,,
    \end{aligned}
\end{equation}
\vspace{1.8em}
\begin{equation}
    \begin{aligned}
    (1+w)(e^{X}-w)G_{n-1}'={}&
    2(1-w)e^{X}(GG)_{n-2}\\
    &+w\Bigl[(Gy)_{n}
        +(Gy)_{n-1}\Bigr]\\
    &-we^{X}\Bigl[(GGy)_{n}
        +(GGy)_{n-1}\Bigr]\\
    &-(1-w)(1+w)^2e^{X}\Bigl[
        (\eta_0FG)_{n-2}
        +(\eta_0FG)_{n-3}\Bigr]\\[2pt]
    &-(1+w)e^{X}\sum_{k=1}^{n-2}
        G_kG_{n-1-k}'\\
    &+(1-w)\Bigl[e^{X}(GG')_{n-2}
        -wG_{n-2}'\Bigr]\,.
    \end{aligned}
\end{equation}
\vspace{1em}
\end{eBox5}
\newpage
\section{WKB Details} \label{app:WKBDetails}

This appendix gives the details of the WKB calculation that was summarised in Section \ref{sec:2.2}. We first determine the nonanalytic mode in the inner region and identify it with the local sonic Frobenius mode. We then explain how this picture matches with the numerical backwards-shooting of Paper I. Finally, we follow the analytic continuation of the inner WKB mode into the connecting region.

\subsection{Inner Region}

Let us take the WKB ansatz
\begin{equation}
	\vec{\psi}(X)\sim \vec{\psi}_{\text{in}}(X)+\sigma_{\scriptscriptstyle{\text{I}}}e^{-\frac{\chi(X)}{\ve}}\phi(X)\left(\vec{A}_{0}(X)+\ve \vec{A}_{1}(X)+\cdots\right)+\cdots\,.
\end{equation}
Here, $\vec{\psi}_{\text{in}}$ is the formal inner power series, $\chi$ is the singulant and $\phi$ is the scalar WKB amplitude function. In this appendix we initially leave the boundary conditions unspecified, so $\sigma_{\scriptscriptstyle{\text{I}}}$ simply measures the coefficient of the nonanalytic mode for an arbitrary trajectory that differs from the analytic sonic one.

Substituting this ansatz into the differential equations, with the leading vector normalised with respect to the $y$ component
\begin{equation}
	\vec{A}_{0}(X)=\left(1,A_{T,0}(X),A_{V,0}(X)\right)^{T}\,,
\end{equation} 
and linearising about the perturbative inner series gives a single mode with nonconstant singulant once the perturbative background data are fixed by the inner series. The leading equation and next order solvability condition become
\begin{equation}
	\chi'=\frac{w}{2(w-e^{X})}\,,\qquad \frac{\phi'}{\phi}=-\frac{1}{2}+\frac{\tilde{p}_{0} e^{X}}{e^{X}-w}+\frac{w X_{\text{sp},1}e^{X}}{2(e^{X}-w)^{2}}\,,
    \label{eqn:singulanteqapp}
\end{equation}
where
\begin{equation}
	\tilde{p}_{0}\equiv \frac{w(\Lambda_{0}-2)}{2(1+w)}\,.
\end{equation}
Choosing this mode to be real on the subsonic side, we obtain
\begin{equation}
	\begin{aligned}
		\chi_{\scriptscriptstyle{\text{L}}}(X) &= -\frac{1}{2}\log\left(we^{-X}-1\right)\\
		\phi_{\scriptscriptstyle{\text{L}}}(X)&=e^{-\frac{X}{2}}(w-e^{X})^{\tilde{p}_{0}} \exp\left[-\frac{wX_{\text{sp},1}}{2(e^{X}-w)}\right]\\
		\vec{A}_{0}(X)&= \left(1,e^{X}\left(\frac{2}{1+w}-\frac{e^{X}}{w}\right),\frac{2e^{X}}{1+w}(1-e^{X})\right)^{T}\,,
	\end{aligned}
    \label{eqn:InnerWKBsols}
\end{equation}
where constants of integration have been absorbed into $\sigma_{\scriptscriptstyle{\text{I}}}$ as part of our normalisation of the mode and the subscript L keeps track of the choice to write this mode as real on the subsonic side. Collecting all of the factors together gives us exactly the solution given in Section \ref{sec:2.2}
\begin{equation}
	\begin{aligned}
		\vec{H}_{\scriptscriptstyle{\text{L}}}(X) &=e^{-\frac{1+\ve}{2\ve}X}(w-e^{X})^{\tilde{p}}\exp\left[-\frac{wX_{\text{sp},1}}{2(e^{X}-w)}\right]\left(\vec{A}_{0}(X)+\mathcal{O}(\ve)\right)\\
		\tilde{p} &= \frac{1}{2\ve}+\tilde{p}_{0}\,,\qquad \tilde{p}_{0}=\frac{w(\Lambda_{0}-2)}{2(1+w)}\,.
	\end{aligned}
\end{equation}

The principal logarithm in the singulant places a real-axis cut at $X\geq\log(w)$, in agreement with the leading order location of the sonic point. At finite $\ve$, however, the sonic point is displaced as given in \eqref{eqn:sonicvalues}
\begin{equation}
    X_{\text{sp}}=\log(w)+\ve X_{\text{sp},1}+\mathcal{O}(\ve^{2})\,.
\end{equation}
The exponential factor in $\phi_{\scriptscriptstyle{\text{L}}}$ is produced by expanding the displaced sonic branch factor at fixed $X$. Near the leading sonic position, this gives
\begin{equation}
    \frac{1}{2\ve}\log\left\lvert e^{X}-e^{X_{\text{sp}}}\right\rvert =\frac{1}{2\ve}\log\left\lvert e^{X}-w\right\rvert-\frac{w X_{\text{sp},1}}{2(e^{X}-w)}+\mathcal{O}\left(\frac{\ve}{(e^{X}-w)^{2}}\right)\,.
\end{equation}
This apparent exponential singularity of the WKB expression at $X=\log(w)$ should therefore not be interpreted as an essential singularity at the sonic point. It instead signals a loss of uniformity when $\abs{e^{X}-w}=\mathcal{O}(\sqrt{\ve})$. A recentred or locally uniform expansion would therefore be needed to take its sonic limit. We do not perform this procedure here as we can use the known Frobenius structure \eqref{eqn:sonicFrob} to determine the sonic connection instead.

The first thing to notice is that this reproduces, up to corrections in $\ve$, the Frobenius expansion's direction and exponent. Substituting our computed $\ysp$ from \eqref{eqn:sonicvalues} into the Frobenius exponent \eqref{eqn:pscaling} gives
\begin{equation}
	p = \frac{1}{2\ve}-\frac{2w}{1+w}+\frac{1}{2}w(1+w)\eta_{00}+\mathcal{O}(\ve) = \tilde{p}+\mathcal{O}(\ve)\,.
\end{equation}
Taking the $y$-normalised Frobenius vector, we can also see that it matches the WKB vector
\begin{equation}
	\vec{r}_{\text{sp}} = \left(1, \frac{w(1-w)}{1+w}, \frac{2w(1-w)}{1+w}\right)^{T} +\mathcal{O}(\ve)= \vec{A}_{0}(\log(w))+\mathcal{O}(\ve)\,.
\end{equation}
These agreements, along with the location of the branch cut, identify the WKB mode as the \largeD representation of the nonanalytic sonic mode. Matching these modes hence tells us that their amplitudes are proportional
\begin{equation}
	\sigma_{\scriptscriptstyle{\text{I}}}\propto\sigma_{\scriptscriptstyle{\text{L}}}\,.
\end{equation}
Sonic analyticity therefore requires the vanishing of the WKB mode through $\sigma_{\scriptscriptstyle{\text{I}}}=0$.

\subsubsection*{Boundary Conditions and Shooting}

The local WKB calculation determines the form of the nonanalytic mode, but leaves its amplitude, $\sigma_{\scriptscriptstyle{\text{I}}}$, undetermined as the free coefficient of a homogeneous solution at this order. It is fixed once the boundary conditions select a unique trajectory.

In the regular-centre case, this is fairly straightforward. The exact regular-centre boundary conditions select a specific trajectory for a given $(\eta_{0};w,\ve)$, and consequently fix its amplitude in terms of them, $\sigma_{\scriptscriptstyle{\text{I}}}(\eta_{0};w,\ve)$. 

For the same fixed parameters and sonic point data, varying the homogeneous coefficient generates a local one-parameter family of trajectories that all solve the same differential equations, but correspond to different boundary conditions. This generates the ``fan'' of trajectories shown in Figure \ref{fig:slowfastgeomWKBmodes}. These trajectories all share the same perturbative expansion $\vec{\psi}_{\text{in}}$, and since $p>1$, all approach the sonic point with the same limiting tangent along the primary direction of the node. 

The analytic trajectory amongst these is special as it has no nonanalytic contribution $\sigma_{\scriptscriptstyle{\text{I}}}=0$. For generic choices of $\eta_{0}$, the regular-centre and the analytic trajectories are distinct. However, for special values of $\eta_{0}=\eta_{*}$, these trajectories coincide and the regular-centre trajectory is analytic through the sonic point with
\begin{equation}
    \sigma_{\scriptscriptstyle{\text{I}}}(\eta_{*}\,;w,\ve)=0\,.
    \label{eqn:anconapp}
\end{equation}
Away from these special values, the analytic local trajectory still exists, but does not satisfy the regular-centre boundary conditions.

We can relate this picture directly to the numerical backwards-shooting construction of Paper I. There, the trajectory integrated forwards from the regular centre was compared with the analytic trajectory reconstructed from the same sonic point data and parameters $(\eta_{0};w,\ve)$ by integrating backwards. 

When the backwards-shot trajectory did not return to the regular centre, the two trajectories were distinct and $\sigma_{\scriptscriptstyle{\text{I}}}(\eta_{0};w,\ve)\neq0$. The separatrix solution was instead the one for which the regular-centre and analytic trajectories coincided, satisfying \eqref{eqn:anconapp}. 

Across this separatrix, the backwards-shot analytic trajectory changes from being drawn above the regular-centre trajectory to being drawn below it, or vice versa. This behaviour is consistent with the regular-centre nonanalytic amplitude changing sign through a simple zero, for which
\begin{equation}
    \sigma_{\scriptscriptstyle{\text{I}}}(\eta_{0};w,\ve)=\mathcal{B}(w,\ve)(\eta_{0}-\eta_{*})+\mathcal{O}((\eta_{0}-\eta_{*})^{2})\,,\qquad \mathcal{B}(w,\ve)\neq0\,.
\end{equation}

The WKB calculation cannot determine $\sigma_{\scriptscriptstyle{\text{I}}}(\eta_{0};w,\ve)$ and hence the values of $\eta_{0}$ that give these zeroes, but this is precisely what the resurgence computation of Section \ref{sec:3} determines.

\subsubsection*{Analytic Continuation and The Sonic Discontinuity}

When the nonanalytic amplitude is nonzero, continuation beyond the sonic point is ambiguous, depending on whether the path passes above or below the branch cut. We choose the exact sonic cut along $X\geq X_{\text{sp}}$, as is consistent with the leading-order cut of the WKB expansion. Given the non-uniformity of the WKB expansion near the sonic point, we fix the continuation phases first through the Frobenius exponent
\begin{equation}
    (X_{\text{sp}}-X)^{p}\mapsto e^{\mp i\pi p}(X-X_{\text{sp}})^{p}\,,
\end{equation}
where the upper sign corresponds to the upper path in Figure \ref{fig:AnalyticContInner}.

After this continuation, and away from the nonuniform sonic neighbourhood, the continued mode can be represented using the common real right-hand WKB function
\begin{equation}
    \vec{H}_{\scriptscriptstyle{\text{R}}}(X) =e^{-\frac{1+\ve}{2\ve}X}(e^{X}-w)^{\tilde{p}}\exp\left[-\frac{wX_{\text{sp},1}}{2(e^{X}-w)}\right]\left(\vec{A}_{0}(X)+\mathcal{O}(\ve) \right)\,.
    \label{eqn:WKBmodeinnerright}
\end{equation}

Denoting the upper and lower analytic continuations of the same regular-centre solution by $\vec{\psi}_{\scriptscriptstyle{+}}$ and $\vec{\psi}_{\scriptscriptstyle{-}}$ respectively, we therefore obtain
\begin{equation}
    \vec{\psi}_{\pm}(X)\sim \vec{\psi}_{\text{in}}(X)+\sigma_{\scriptscriptstyle{\text{I}}}e^{\mp i\pi p}\vec{H}_{\scriptscriptstyle{\text{R}}}(X)+\cdots\,,
\end{equation}
where we have retained the exact local phase $p$.

These continuations are complex conjugates. Their difference cancels the common analytic contribution and isolates the nonanalytic sector giving
\begin{equation}
	\begin{aligned}
	    \operatorname{Disc}_{\text{sp}} \left(\vec{\psi}\right) &\equiv \vec{\psi}_{\scriptscriptstyle{+}}-\vec{\psi}_{\scriptscriptstyle{-}}\\
        &\sim-2i\sigma_{\scriptscriptstyle{\text{I}}}\sin(\pi p)\vec{H}_{\scriptscriptstyle{\text{R}}}(X)+\cdots\,.
	\end{aligned}
\end{equation}
\subsection{Connecting Region}

When present, this nonanalyticity also persists into the connecting region, where we should therefore be able to identify the same mode.

At finite $\ve$, the position of the sonic point in the scaling coordinate $u$ is
\begin{equation}
	u_{\text{sp}}\equiv \ve e^{X_{\text{sp}}} = \ve w +\mathcal{O}(\ve^{2})\,.
\end{equation}
Therefore, at the leading order, this collapses to the endpoint $u=0$ in the connecting region. The branch cut chosen in the inner region therefore maps to $u\geq u_{\text{sp}}$, with its endpoint tending to zero as $\ve\to0$. The upper and lower continuations therefore retain their labels under this change of variable.

For convenience, let us group the connecting variables and their formal small-$u$ series as
\begin{equation}
    \vec{U}(u)\equiv
    \begin{pmatrix}
        Y_{1}(u)\\
        T_{0}(u)\\
        V_{0}(u)
    \end{pmatrix}\,,
    \qquad
    \vec{U}_{\text{con}}(u)\sim
    \begin{pmatrix}
        \displaystyle\sum_{n\geq1}a_{n}u^{n}\\
        \displaystyle\sum_{n\geq0}b_{n}u^{n}\\
        \displaystyle\sum_{n\geq0}d_{n}u^{n}
    \end{pmatrix}\,.
\end{equation}
We now linearise the leading connecting equations \eqref{eqn:connectingeqnsLO} about this small-$u$ series by taking
\begin{equation}
    \vec{U}_{\pm}(u) \sim \vec{U}_{\text{con}}(u)+\sigma_{\scriptscriptstyle{\text{C}},\pm}\vec{h}_{\scriptscriptstyle{\text{R}}}(u)+\cdots\,,
\end{equation}
where \footnote{The relative factor of $u$ in these components follows from balancing their linearised equations.}
\begin{equation}
    \begin{aligned}
        \vec{h}_{\scriptscriptstyle{\text{R}}}(u) &=e^{-\frac{\tilde{\chi}}{u}}u^{\kappa}\begin{pmatrix}
            1+\mathcal{O}(u)\\u B_{T,0}+\mathcal{O}(u^{2})\\u B_{V,0}+\mathcal{O}(u^{2})
        \end{pmatrix}\,.
    \end{aligned}
    \label{eqn:WKBconmodeapp}
\end{equation}
The mode is normalised in the $Y_{1}$ component and is chosen to be real for $u>0$. The coefficients $\sigma_{\scriptscriptstyle{\text{C}},\pm}$ carry the inherited continuation phases and must be fixed by matching to the inner WKB mode. 

At leading order we find
\begin{equation}
	\begin{aligned}
		\tilde{\chi}&=\frac{w}{2}\,,\qquad B_{T,0} =-\frac{1}{w}\,,\qquad B_{V,0}=-\frac{2}{1+w}\,.
	\end{aligned}
\end{equation}
Then at the next order,
\begin{equation}
	\begin{aligned}
	       \kappa=\frac{w\Lambda_{0}-1-3w}{2(1+w)}=\tilde{p}_{0}-\frac{1}{2}\,.
	\end{aligned}
\end{equation}

\subsubsection*{Matching The Inner and Connecting Modes}

First, let us rewrite the scalar prefactor of $\vec{H}_{\scriptscriptstyle{\text{R}}}$ in terms of the connecting coordinate $u$. The exponent becomes
\begin{equation}
    -\frac{1+\ve}{2\ve}\log\left(\frac{u}{\ve}\right)+\tilde{p}\log\left(\frac{u}{\ve}-w\right)-\frac{w\ve X_{\text{sp},1}}{2(u-w\ve)}=\kappa \log\left(\frac{u}{\ve}\right)-\frac{w}{2u}+\mathcal{O}\left(\frac{\ve}{u^{2}}\right)\,,
\end{equation}
where we have expanded assuming $\ve\ll u\ll1$. For the correction to this exponent to be small, we need the narrower overlap
\begin{equation}
    \sqrt{\ve}\ll u\ll1\,.
\end{equation}

The inner WKB mode therefore takes the form at leading order in $\ve$ and $u$ of
\begin{equation}
    \vec{H}_{\scriptscriptstyle{\text{R}}}\left(\log\left(\frac{u}{\ve}\right)\right)\sim \ve^{-\kappa}u^{\kappa}e^{-\frac{w}{2u}}\begin{pmatrix}
        1+\cdots\\
        -\frac{u^{2}}{w\ve^{2}}+\cdots\\
        -\frac{2u^{2}}{(1+w)\ve^{2}}+\cdots
    \end{pmatrix}\,.
\end{equation}
This is still expressed in the original dependent variables $(y,T,V_{x}^{2})$. Therefore, in order to compare it with the connecting mode, we must use the rescalings in \eqref{eqn:ConnectingAnsatzae}. Applying these rescalings to the leading inner vector and factoring out its new $Y_{1}$ component gives
\begin{equation}
    \begin{pmatrix}
        \ve^{-1} & 0 & 0\\ 0 & \frac{\ve}{u} & 0\\ 0 & 0 & \frac{\ve}{u}
    \end{pmatrix} \vec{A_{0}}\left(\log\left(\frac{u}{\ve}\right)\right)= \frac{1}{\ve}\begin{pmatrix}
        1 \\ -\frac{u}{w}+\mathcal{O}(\ve)\\ -\frac{2u}{1+w}+\mathcal{O}(\ve)
    \end{pmatrix}\,.
\end{equation}
Combining the scalar prefactor, continuation phase and dependent variable rescaling, the analytically continued solutions therefore have the leading connecting representation
\begin{equation}
	\vec{U}_{\pm}(u)\sim\vec{U}_{\text{con}}(u)+\sigma_{\scriptscriptstyle{\text{I}}}e^{\mp i\pi p}\ve^{-\tilde{p}_{0}-\frac{1}{2}}u^{\tilde{p}_{0}-\frac{1}{2}}e^{-\frac{w}{2u}}\begin{pmatrix}
        1\\
        -\frac{u}{w}+\cdots\\
        -\frac{2u}{1+w}+\cdots
    \end{pmatrix}+\cdots\,.
\end{equation}
This agrees with the leading small-$u$ form of $\vec{h}_{\scriptscriptstyle{\text{R}}}$. Matching the amplitudes gives the relations
\begin{equation}
    \sigma_{\scriptscriptstyle{\text{C}},\pm} \sim \sigma_{\scriptscriptstyle{\text{I}}}e^{\mp i\pi p}\ve^{-\tilde{p}_{0}-\frac{1}{2}}\,.
    \label{eqn:coninnerWKBampsapp}
\end{equation}
It also immediately gives us the discontinuity between the two connecting solutions as
\begin{equation}
    \begin{aligned}
        \operatorname{Disc}_{\text{sp}}\left(\vec{U}\right) &\equiv \vec{U}_{\scriptscriptstyle{+}} -\vec{U}_{\scriptscriptstyle{-}}\\
        &\sim -2i\sigma_{\scriptscriptstyle{\text{I}}}\ve^{-\tilde{p}_{0}-\frac{1}{2}}\sin(\pi p)\vec{h}_{\scriptscriptstyle{\text{R}}}(u)+\cdots\,.
    \end{aligned}
\end{equation}

\newpage
\section{The Structure and Convergence of The Eigenvalues} \label{app:RootDetails}

In this appendix, we briefly discuss some of our observations about the structure of the roots. These observations include the number of roots resolved at a finite order in $n$, their motion in the complex plane, their convergence once resolved and the observed spacing between the larger roots.

\subsubsection*{The Number Of Stable Real Roots Resolved}

\begin{figure}[H]
	\centering
	\includegraphics[width=\linewidth]{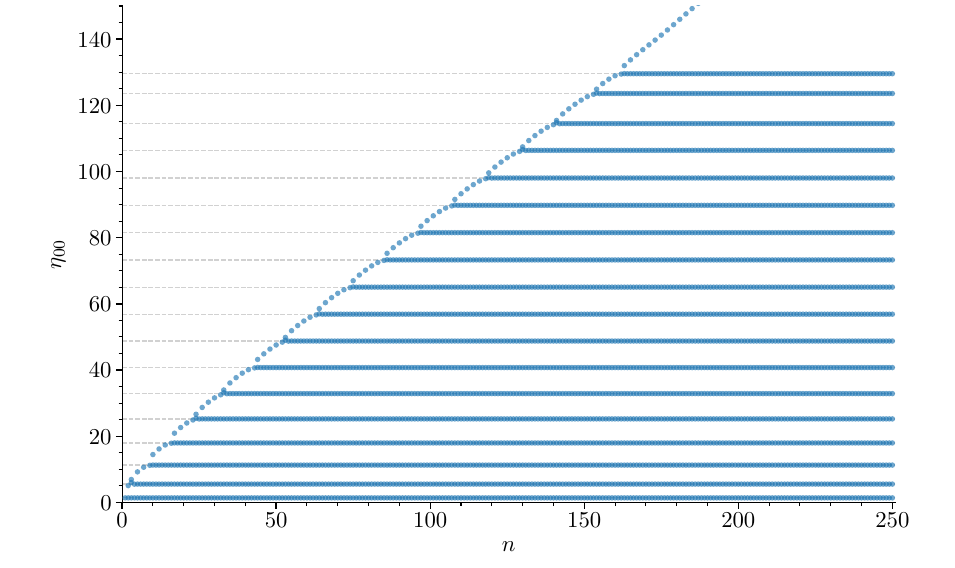}
	\caption{The real positive roots of $a_{n}(w,\eta_{00})=0$ as the truncation order $n$ increases, for $w=0.2$.}
	\label{fig:RealRootsPlot3}
\end{figure}

\begin{figure}[H]
	\centering
	\includegraphics[width=\linewidth]{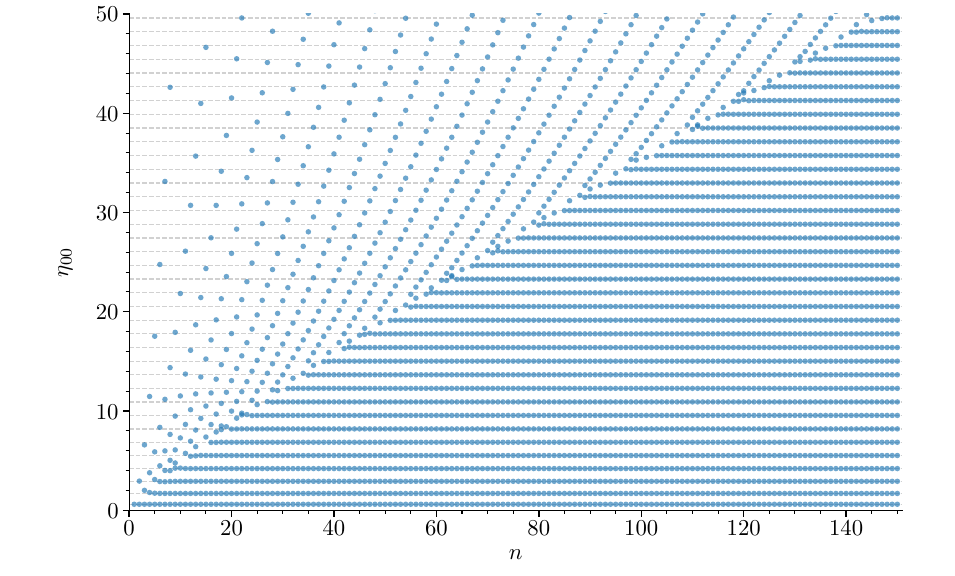}
	\caption{The real positive roots of $a_{n}(w,\eta_{00})=0$ as the truncation order $n$ increases, for $w=0.8$.}
	\label{fig:RealRootsPlot4}
\end{figure}

The number of resolved stable roots depends both on the value of $w$ and on the truncation order $n$. We discuss each of these effects below. In Figures \ref{fig:RealRootsPlot3} and \ref{fig:RealRootsPlot4}, we show two more examples of the results for solving $a_{n}(w,\eta_{00})=0$ for $w=0.2$ and $w=0.8$ respectively.

In these plots, the boundary between the moving roots and those that have stabilised follows an approximately linear trend. The observed slope decreases as $w$ increases, giving a rough guide to the truncation order needed to explore a given range of $\eta_{00}$ for stable roots --- in order to resolve a large $\eta_{*,0}$ one needs a correspondingly large truncation order $n$.

\begin{figure}[H]
	\centering
	\includegraphics[width=\linewidth]{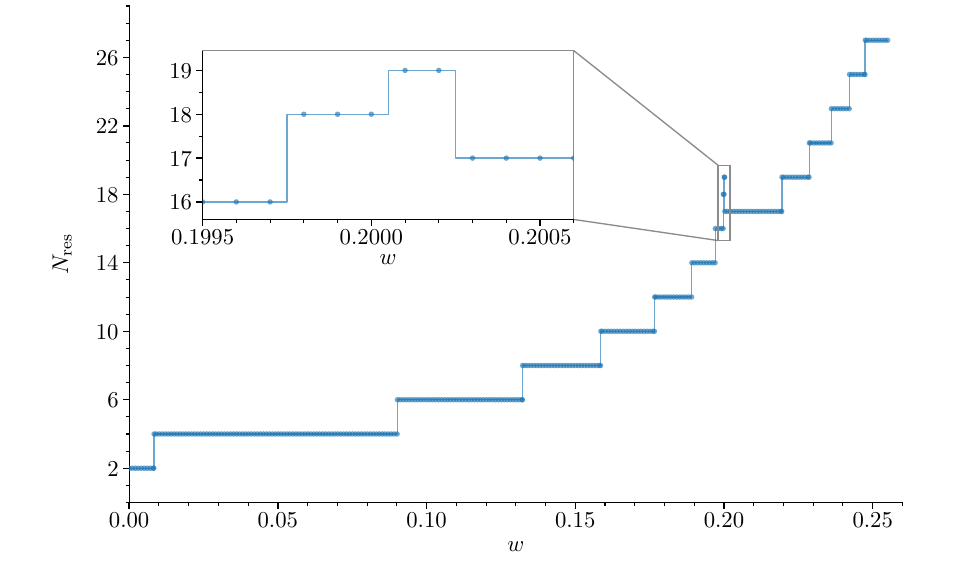}
	\caption{The number of resolved stable positive roots, $N_{\text{res}}$, at each value of $w$, using a truncation order of $n=250$ and scanning in steps of $\Delta w=0.0001$. We stop at $w=0.255$, as beyond this point our truncation order becomes insufficient to resolve and distinguish further stable roots reliably.}
	\label{fig:numberrealstable}
\end{figure}

This makes it difficult to determine the total number of stable real roots from finite-order results alone, since additional roots may remain unresolved at much higher values of $\eta_{00}$. However, the plots strongly suggest that the number of stable real roots of the \textit{full problem} depends on $w$ and that this is not a finite truncation artefact. We plot the observed trend in Figure \ref{fig:numberrealstable}.

At the smallest values of $w$ tested, only the lowest two real roots are resolved. As $w$ is increased, new roots emerge in pairs, up until $w\simeq0.2$ where, within the scanned range, the number of resolved stable positive roots changes from even to odd. 

To gain insight into this dependence on $w$, we now look at the roots in the complex plane.

\subsubsection*{Complex Stable Roots and Mergers}

\begin{figure}[H]
    \centering
    \includegraphics[width=1\linewidth]{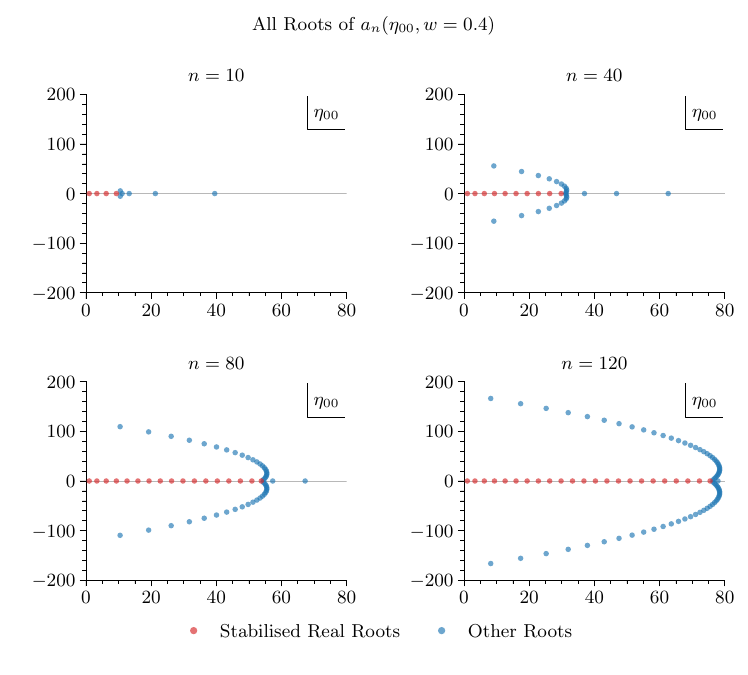}
    \caption{The complex roots at different $n$ for $w=0.4$. The outward-moving roots as $n$ increases form a ``wave'' that leaves stabilised roots behind in its wake.}
    \label{fig:ComplexRootsPlot}
\end{figure}

\begin{figure}[H]
    \centering
    \includegraphics[width=1\linewidth]{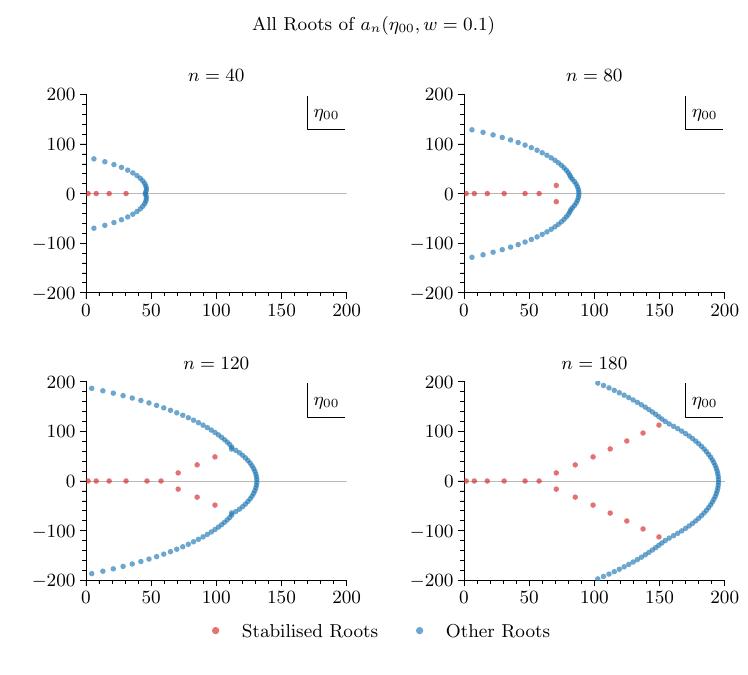}
    \caption{The complex roots at different $n$ for $w=0.1$. The outward-moving roots as $n$ increases form a ``wave'' that leaves stabilised roots behind in its wake. This time, we additionally see stable roots left behind away from the real axis.}
    \label{fig:ComplexRootsPlot01}
\end{figure}

At a fixed $w$, the motion of the full complex root set of $a_{n}(w,\eta_{00})=0$ as $n$ increases resembles a ``wave'' propagating outwards and leaving stabilised roots behind. Figures \ref{fig:ComplexRootsPlot} and \ref{fig:ComplexRootsPlot01} illustrate this behaviour for $w=0.4$ and $w=0.1$ respectively. 


In Figure \ref{fig:ComplexRootsPlot01}, we can see that when the real root sequence stops, further roots begin to stabilise in the complex plane. The sequence of stable roots therefore does not stop, but instead continues into the complex plane beyond the last resolved real root.

Although these complex roots do not select physical solutions, their existence and movement as $w$ changes help to explain why the number of real roots changes as we increase $w$. To see this, let us focus on the first complex pair in Figure \ref{fig:ComplexRootsPlot01}. As $w$ increases, the magnitude of their imaginary parts decreases until eventually they meet on the real axis at $w=w_{c}$, consistent with a double zero of the large-order coefficient $\mathcal{C}_{\scriptscriptstyle{\text{C}}}$. As $w$ is increased further, they then split along the real axis, giving rise to the two additional real roots that we observe.

Denoting the double root position by $\eta_{c}$, a generic merger that produces two real stable roots as $w$ increases from a complex conjugate pair has the local form
\begin{equation}
    \eta_{\pm}(w)\sim \eta_{c}\pm c_{c}\sqrt{w-w_{c}}+\cdots\,.
\end{equation}

A different mechanism, however, is needed to explain the observed behaviour around $w\simeq0.2$. Here, the number of resolved stable real roots increased to 18 at $w\simeq0.1998$, then to 19 at $w\simeq0.2001$ before falling down to 17 at $w\simeq0.2003$. This jump by one cannot be explained by the complex pair merger that we just described.

Instead, it appears that an additional stable real branch enters from infinity as $w$ is increased above approximately $w\simeq0.2$. It falls rapidly into the resolvable range and collides with the upper root of the pair just created at $w\simeq0.1998$, after which they leave the real axis together as a complex-conjugate pair. This explains the observed changes in the count of resolved roots, but we do not yet have an analytic explanation of this particular transition.

\subsubsection*{The Convergence of Resolved Roots}

We noted in Section \ref{sec:3.2} that once a given root has been resolved, it converges extremely quickly, and suggested that it does so with an inverse-factorial envelope. Here we give a justification for this observation.

We fix $w$, and denote by $\eta_{00}^{(n)}$ a root of the finite-order condition
\begin{equation}
    a_{n}(w,\eta_{00}^{(n)})=0\,,
\end{equation}
that is approaching the limiting eigenvalue $\eta_{*,0}$. We further assume that this limiting eigenvalue is a simple zero of the selection coefficient such that
\begin{equation}
    \mathcal{C}_{\scriptscriptstyle{\text{C}}}(w,\eta_{*,0})=0\,,\qquad \partial_{\eta_{00}}\mathcal{C}_{\scriptscriptstyle{\text{C}}}(w,\eta_{00})\big\rvert_{\eta_{00}=\eta_{*,0}}\neq0\,.
    \label{eqn:simprootass}
\end{equation}
Expanding the polynomial about that limiting value gives
\begin{equation}
    0=a_{n}(w,\eta_{00}^{(n)})=a_{n}(w,\eta_{*,0})+\partial_{\eta_{00}}a_{n}(w,\eta_{00})\big\rvert_{\eta_{00}=\eta_{*,0}}\left(\eta_{00}^{(n)}-\eta_{*,0}\right)+\cdots\,.
\end{equation}
Consequently, we have an estimate of the error of this finite-order approximation for the root as
\begin{equation}
    \eta_{00}^{(n)}-\eta_{*,0}\sim-\frac{a_{n}(w,\eta_{*,0})}{\partial_{\eta_{00}}a_{n}(w,\eta_{00})\big\rvert_{\eta_{00}=\eta_{*,0}}}\,.
\end{equation}
The numerator is evaluated at the exact eigenvalue, where the sonic factorial contribution has been entirely removed. In Section \ref{sec:3.3}, we saw that the nearest singularity for the GRHA solution was then a simple pole, giving the Darboux estimate of
\begin{equation}
    a_{n}(w,\eta_{*,0})\sim A_{R}R^{-n}\,,
\end{equation}
which gives purely geometric growth.

The denominator, however, retains a factorial contribution because the derivative of the selection coefficient is nonzero at a simple root \eqref{eqn:simprootass}. Differentiating the late-order form gives
\begin{equation}
    \partial_{\eta_{00}}a_{n}(w,\eta_{00})\rvert_{\eta_{00}=\eta_{*,0}}\sim\partial_{\eta_{00}}\mathcal{C}_{\scriptscriptstyle{\text{C}}}(w,\eta_{00})\big\rvert_{\eta_{00}=\eta_{*,0}}\frac{\Gamma(n-\kappa_{*})}{\tilde{\chi}^{n-\kappa_{*}}}\,,\qquad \kappa_{*}\equiv\kappa(w,\eta_{*,0})\,.
\end{equation}
Therefore, for the GRHA root, the error may be estimated as
\begin{equation}
	\eta_{00}^{(n)}-\eta_{*,0}=\mathcal{O}\left(\left(\frac{\tilde{\chi}}{\abs{R}}\right)^{n}\frac{1}{\Gamma(n-\kappa_{*})}\right)\,,
\end{equation}
giving precisely the factorial suppression that we observe once a root is resolved. A similar argument will hold for the other simple roots, although depending on the type of nearest singularity for $Y_{1}$, the exact form may look slightly different. This makes the determination of the lowest roots extraordinarily efficient. Once a root is resolved, relatively few additional orders can give a large increase in precision. 

\subsubsection*{The Spacing Between Consecutive Roots}

\begin{figure}[H]
    \centering
    \includegraphics[width=0.9\linewidth]{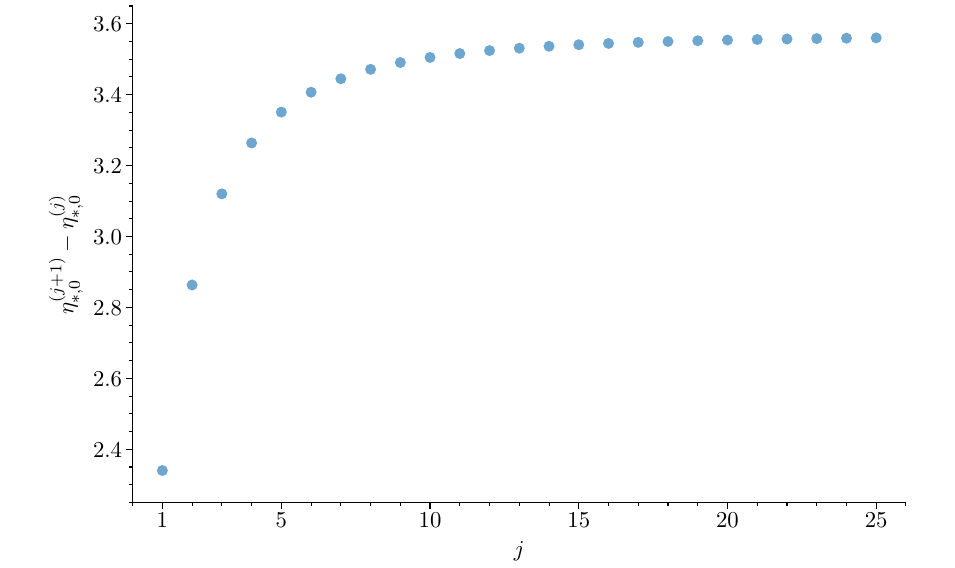}
    \caption{The difference between consecutive resolved stable roots at $w=0.4$. The spacings level off over the range shown, suggesting an asymptotically constant spacing.}
    \label{fig:EtaSpacing}
\end{figure}

The final feature of these roots that we will discuss is their spacing. For this discussion, let $\eta_{*,0}^{(j)}$ denote the $j$-th stable positive limiting root, ordered by increasing magnitude. In Figure \ref{fig:EtaSpacing}, we show the differences between consecutive resolved stable roots for $w=0.4$.

Over the larger resolved real roots, the spacings are consistent with the form
\begin{equation}
    \eta_{*,0}^{(j+1)}-\eta_{*,0}^{(j)} \sim \frac{2}{w(1+w)}-\frac{\Delta_{1}(w)}{j^{\alpha}}+\cdots\,,\qquad \alpha>0\,.
\end{equation}

\begin{figure}[H]
    \centering
    \includegraphics[width=0.9\linewidth]{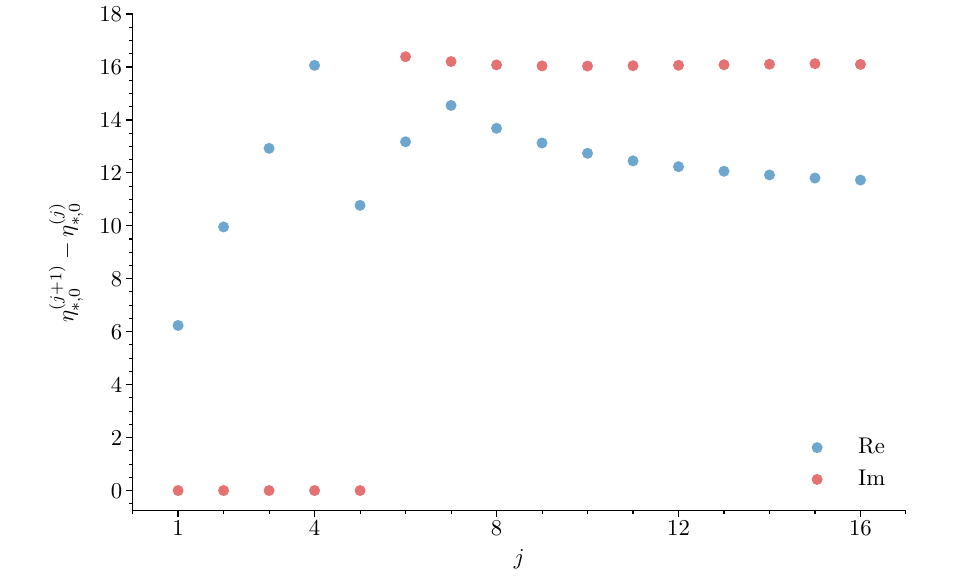}
    \caption{The real and imaginary parts of the differences between consecutive resolved stable roots along the upper-half-plane sequence at $w=0.1$. The real parts are plotted in blue, while the imaginary parts are in red.}
    \label{fig:EtaSpacingComplex}
\end{figure}

The resolved complex roots also suggest regular spacing along their sequences, although a closed formula for their limiting behaviour is less clear. Choosing the sequence in the upper-half plane, we plot the real and imaginary parts of the differences between consecutive roots in Figure \ref{fig:EtaSpacingComplex} for $w=0.1$.

We do not have an analytic understanding of this spacing at present, but the observed behaviour suggests studying the large-order coefficient $\mathcal{C}_{\scriptscriptstyle{\text{C}}}$ at large $\abs{\eta_{00}}$. This could help to explain both the regular real-root spacing and the sequences that continue into the complex plane. 
\newpage
\section{The Minkowski Class B GRHA Solution} \label{app:MinkowskiClassB}

In this appendix, we provide further details on the derivation of the GRHA asymptotically Minkowski Class B solution.

A nearly tuned Padé approximant of $Y_{1}$ can probe this behaviour over a large finite range of $u$, but its eventual behaviour is ultimately sensitive to the residual detuning from $w=w_{\scriptscriptstyle{\text{QM}}}$. We will therefore construct the large-$u$ balance directly from the connecting equations instead. 

Guided by the finite limiting value of $y$ in the Class B spacetime, let us look for a consistent expansion with $Y_{1}$ approaching a constant that differs from $2$. The equations determine this value and the corrections that describe its approach. The leading balance is\footnote{Matching this expansion at sufficiently high orders to the regular-centre GRHA branch may provide an alternative determination of $w_{\scriptscriptstyle{\text{QM}},0}$.}
\begin{equation}
    \begin{aligned}
        Y_{1}(u) &\sim \frac{1+w}{w}\left(1-\frac{1}{\log{u}}+\cdots\right)\\
        T_{0}(u) &\sim \left(\frac{w(1+w)}{1-w}\frac{\log(u)}{u}\right)^{\frac{1+w}{2w}}(1+\cdots)\\
        V_{0}(u) &\sim \frac{w(1+w)}{1-w}\frac{\log(u)}{u}(1+\cdots)\,.
    \end{aligned}
\end{equation}

Reconstructing the original variables, we find
\begin{equation}
    \begin{aligned}
        y(u) &\sim1+\ve\left(\frac{1+w}{w}\left(1-\frac{1}{\log{u}}\right)-2\right)+\cdots\\
        T(u) &\sim \frac{u}{\ve}\left(\frac{w(1+w)}{1-w}\frac{\log(u)}{u}\right)^{\frac{1+w}{2w}}+\cdots\\
        V_{x}^{2}(u) &\sim \frac{w(1+w)}{\ve(1-w)}\log(u)+\cdots\,.
    \end{aligned}
    \label{eqn:originalvariablesB}
\end{equation}
Now, in order to see where the loss of uniformity occurs, we could derive and solve the NLO connecting equations, and then investigate when their corrections become comparable to the leading terms. However, we can avoid doing this by taking the exact differential equation for $y$ and looking at when a term will ``jump'' up in order.

The exact differential equation for $y$ in terms of $u$ is
\begin{equation}
    2\ve\Gamma_{F}\, u\frac{y'}{y}=-\frac{y-1}{1+w}\left(1+\ve+\frac{w(1-\ve)}{y}\right) + \frac{2w\ve +V_{x}^{2}(y-1)-(1+w)^2\ve^{2}\eta_{0} T}{V_{x}^{2}-w}\,.
\end{equation}
For this ordering test, we let $y=1+\ve(Y_{1}-2)$, keeping $Y_{1}$ unevaluated so that we do not lose its leading balance. We then substitute the asymptotic expression for $V_{x}^{2}$ from \eqref{eqn:originalvariablesB}, and neglect the contribution from $T$ as it is suppressed relative to all of the other terms at large $u$. Expanding this substituted equation in $\ve$ gives
\begin{equation}
    \begin{aligned}
        2uY'_{1}=& \frac{(Y_{1}-2)(wY_{1}-1-w)}{1+w} + \frac{(1-w)Y_{1}}{(1+w)\log(u)}\\
        &-\frac{(1-w)Y_{1}}{(1+w)^2}\left[Y_{1}-2 - \frac{(1+w)Y_{1}-2w}{\log(u)} -\frac{1-w}{(\log(u))^2}\right]\ve +\mathcal O(\ve^2)\,.
    \end{aligned}
\end{equation}

Using \eqref{eqn:originalvariablesB}, the two terms that support the leading $\mathcal{O}(1)$ balance are
\begin{equation}
    \begin{aligned}
        \frac{(Y_{1}-2)(wY_{1}-1-w)}{1+w}&\sim -\frac{1-w}{w\log(u)}+\cdots\\
        \frac{(1-w)Y_{1}}{(1+w)\log(u)}&\sim \frac{1-w}{w\log(u)}+\cdots\,.
    \end{aligned}
\end{equation}
These cancel at leading order as $u\to\infty$, as expected given that they solve the leading connecting equations. The explicit correction proportional to $\ve$, however, approaches a nonzero constant
\begin{equation}
    -\frac{(1-w)Y_{1}}{(1+w)^2}\left[Y_{1}-2 - \frac{(1+w)Y_{1}-2w}{\log(u)} -\frac{1-w}{(\log(u))^2}\right]\ve\sim -\frac{(1-w)^{2}}{w^{2}(1+w)}\ve
\end{equation}
Its size relative to either of the terms supporting the leading balance therefore grows as $u$ increases, becoming comparable when
\begin{equation}
    \ve \log(u)=\mathcal{O}(1)\,,\qquad X=\mathcal{O}(\ve^{-1})\,.
\end{equation}
At this scale, the $\ve$ corrections must be retained alongside the leading ones. This changes the dominant balance that we must find and hence supplies a new outer coordinate
\begin{equation}
    \xi \equiv\ve \log(u)=\mathcal{O}(1)\,.
\end{equation}
The overlap with the connecting region is when
\begin{equation}
    \ve\ll\xi\ll1\,.
\end{equation}
Hence the matching is performed as $\xi\to0^{+}$, with the connecting asymptotics giving
\begin{equation}
    \begin{aligned}
        y(\xi) &\sim 1 +\frac{1-w}{w}\ve-\frac{1+w}{w\xi}\ve^{2}+\cdots\\
        T(\xi) &\sim e^{-\frac{1-w}{2w\ve}\xi}\left(\frac{w(1+w)}{1-w}\xi\right)^{\frac{1+w}{2w}}\ve^{-\frac{1+3w}{2w}}+\cdots\\
        V_{x}^{2}(\xi) &\sim \frac{w(1+w)}{1-w}\frac{\xi}{\ve^{2}}+\cdots\,.
    \end{aligned}
\end{equation}
For fixed $\xi>0$, $T$ is exponentially small in $1/\ve$. It therefore does not contribute to any algebraic balances in this new outer region.

We therefore take the new outer ansatz
\begin{equation}
    \begin{aligned}
        y(\xi) &\sim 1 +\frac{1-w}{w}\ve-\frac{1+w}{w\xi}\ve^{2}\bar{y}_{2}(\xi)+\cdots\\
        V_{x}^{2}(\xi) &\sim \frac{w(1+w)}{1-w}\frac{\xi}{\ve^{2}}\bar{v}_{0}(\xi)+\cdots\,,
    \end{aligned}
\end{equation}
with the matching conditions that
\begin{equation}
    \bar{y}_{2}(\xi)\to1\,,\qquad \bar{v}_{0}(\xi)\to1\,,\qquad \text{as} \qquad \xi\to0^{+}\,.
\end{equation}
Substituting them into the full differential equations, treating $T$ as exponentially small yields at leading algebraic order
\begin{equation}
    \begin{aligned}
        \bar{y}_{2} &=\frac{1}{\bar{v}_{0}}-\frac{1-w}{w(1+w)}\xi\\
        \bar{v}_{0}'&=\frac{1}{\xi}-\left(\frac{1-w}{w(1+w)}+\frac{1}{\xi}\right)\bar{v}_{0}\,.
    \end{aligned}
\end{equation}
Solving and imposing our matching conditions gives
\begin{equation}
    \begin{aligned}
        \bar{y}_{2}(\xi)&= \frac{(1-w)\xi}{w(1+w)}\frac{1}{e^{\frac{1-w}{w(1+w)}\xi}-1}\\
        \bar{v}_{0}(\xi)&= \frac{w(1+w)}{(1-w)\xi}\left(1-e^{-\frac{1-w}{w(1+w)}\xi}\right)\,.
    \end{aligned}
\end{equation}
Reconstructing the original variables then gives the outer solution given in Section \ref{sec:3.4}.
%%%%%%%%%%%%%%%%%%%%%%%%%%

\clearpage
%\setlength{\textheight}{655pt}
%\newpage
\phantomsection
\enlargethispage{\baselineskip}
\addtocontents{toc}{\protect\enlargethispage{\baselineskip}}
\addcontentsline{toc}{section}{References}
\bibliographystyle{utphys}
{\linespread{1.075}
\bibliography{Refs}
}

\end{document}